\documentclass[11pt]{article}

\usepackage[utf8]{inputenc}
\usepackage[T1]{fontenc}
\usepackage{lmodern}
\usepackage{microtype}

\usepackage[margin=1in]{geometry}
\usepackage{needspace}

\usepackage{setspace}

\usepackage{mathtools}
\usepackage{amsthm, amssymb, mathrsfs, bbm}
\usepackage{thmtools}
\usepackage{thm-restate}

\usepackage{url}
\usepackage{booktabs}
\usepackage{amsfonts}
\usepackage{nicefrac}
\usepackage[dvipsnames]{xcolor}
\usepackage[normalem]{ulem}

\usepackage{graphicx, wrapfig, subcaption}
\usepackage{tikz}
\usetikzlibrary{arrows.meta}
\usepackage{pgfplots}
\pgfplotsset{compat=1.18}
\usepackage{afterpage}
\usepackage{enumerate}
\usepackage{comment}

\usepackage{todonotes}
\usepackage{algorithm}
\usepackage[noend]{algpseudocode}
\usepackage[numbers]{natbib}
\usepackage{dsfont}
\usepackage{soul}
\usepackage{cancel}
\usepackage{caption}
\usepackage{capt-of}
\usepackage{newfloat}
\DeclareFloatingEnvironment[name=]{eqfloat}
\usepackage{xparse}
\usepackage{xspace}

\usepackage[
  colorlinks=true,
  hypertexnames=false,
  linkcolor=blue,
  citecolor=blue,
  urlcolor=magenta
]{hyperref}

\usepackage[capitalize]{cleveref}

\input{t1lmr.fd}
\DeclareFontShape{T1}{lmr}{m}{scit}{<->ssub*lmr/m/scsl}{}
\DeclareFontFamily{U}{rsfs}{\skewchar\font127}
\DeclareFontShape{U}{rsfs}{m}{n}{<-6.5> rsfs5 <6.5-8> rsfs7 <8-> rsfs10}{}

\algrenewcommand\algorithmicrequire{\textbf{Input:}}
\algrenewcommand\algorithmicensure{\textbf{Output:}}

\newcommand{\floor}[1]{\left\lfloor #1 \right\rfloor}

\newcommand{\alg}{\textsc{Alg}\xspace}

\newcommand{\pospred}{\textsc{PosPred}}
\newcommand{\lcm}{\text{lcm}}
\newcommand{\ord}{\textsc{Ord}\xspace}

\newcommand{\nc}{\newcommand}
\nc{\nt}{\newtheorem}
\nc{\on}{\operatorname}

\makeatletter
\@ifundefined{newcounteralias}{}{%
  \renewcommand\thmt@autorefsetup{\@xa\def\csname\thmt@envname autorefname\@xa\endcsname\@xa{\thmt@thmname}}%
}
\makeatother
\declaretheorem[name=Theorem]{theorem}
\declaretheorem[name=Lemma, sibling=theorem]{lemma}

\declaretheorem[name=Definition, sibling=theorem]{definition}

\nc{\V}{\mathcal{V}}
\nc{\C}{\mathbb{C}}
\nc{\F}{\mathbb{F}}
\nc{\Q}{\mathbb{Q}}
\nc{\Z}{\mathbb{Z}}
\nc{\R}{\mathbb{R}}
\nc{\N}{\mathbb{N}}
\nc{\bP}{\mathbb{P}}
\nc{\CP}{\mathbb{C}\mathbb{P}}

\nc{\la}{\langle}
\nc{\ra}{\rangle}

\nc{\Hom}{\on{Hom}}
\nc{\End}{\on{End}}
\nc{\ch}{\on{char}}
\nc{\gim}{\on{gim}}
\nc{\Ima}{\on{im}}
\nc{\kernel}{\on{ker}}
\nc{\gker}{\on{gker}}
\nc{\rank}{\on{rank}}
\nc{\spn}{\on{span}}
\nc{\sym}{\on{Sym}}
\nc{\tr}{\on{tr}}
\nc{\Stab}{\on{Stab}}
\nc{\Cov}{\on{Cov}}
\nc{\Tr}{\on{Tr}}

\nc{\ot}{\otimes}
\nc{\op}{\oplus}

\newcommand{\I}{\mathcal{I}}

\renewcommand{\P}{\mathcal{P}}
\renewcommand{\Q}{\mathcal{Q}}

\renewcommand{\H}{\mathcal{H}}
\newcommand{\M}{\mathcal{M}}
\renewcommand{\R}{\mathcal{R}}
\renewcommand{\V}{\mathcal{V}}

\nc{\CO}{\mathcal{O}}
\nc{\CC}{\mathcal{C}}
\nc{\stwo}[2]{\genfrac{\{}{\}}{0pt}{}{#1}{#2}}

\newcommand{\x}{\mathbf{x}}

\newcommand{\cD}{\mathcal{D}}

\newcommand{\cF}{\mathcal{F}}

\newcommand{\cQ}{\mathcal{Q}}
\newcommand{\cR}{\mathcal{R}}

\newcommand{\cT}{\mathcal{T}}

\DeclareMathOperator*{\E}{\mathbb{E}}

\usepackage{array}
\usepackage{booktabs}
\usepackage{longtable}
\usepackage{pdflscape}

\title{A Unifying LP Framework for Secretaries with Predictions\thanks{Eric Balkanski, Jason Chatzitheodorou, and David Yang were supported in part by NSF grants CCF-2210501 and IIS-2147361. Vasilis Gkatzelis was supported by NSF CAREER award CCF-2047907 and NSF grant CCF-2210502.}}
\date{}

\author{
   \begin{tabular}{c@{\hspace{1.5cm}}c}
       \begin{tabular}{c}
           Eric Balkanski\\
           Columbia University\\
           \texttt{eb3224@columbia.edu}
       \end{tabular}
       &
       \begin{tabular}{c}
           Jason Chatzitheodorou\\
           Columbia University\\
           \texttt{ic2621@columbia.edu}
       \end{tabular}
       \\ \\
       \begin{tabular}{c}
           Vasilis Gkatzelis\\
           Drexel University\\
           \texttt{gkatz@drexel.edu}
       \end{tabular}  
       &
       \begin{tabular}{c}
           David Yang\\
           Columbia University\\
           \texttt{dy2507@columbia.edu}
       \end{tabular}  
   \end{tabular}
}
\begin{document}

\maketitle

\begin{abstract}
    In the classic secretary problem, a decision-maker evaluates candidates arriving in a uniformly random order and makes irrevocable
    selection decisions without any information about future candidates. The recent literature on \emph{secretaries with predictions} augments the decision-maker with potentially unreliable predictions about the instance{~\cite{Antoniadis_LearnedAdvice_2020,Benomar_QueryBudget_2023,FujiiYoshida_2024,BraunSarkar_AdditiveGap_2024,Choo_Ling_Hardness_2024,balkanski2024fair,onlineauctions,Nourmohammadi_ValueOblivious_2026,Karisani_COSP_2026,Yiming_Ordering_2026,Yuan_MultipleChoice_2026,Beyhaghi_ConstrainedSelection_2026}}, with the goal of achieving improved guarantees when the predictions are accurate (\emph{consistency}) while maintaining good guarantees even when they are arbitrarily inaccurate (\emph{robustness}). Existing approaches, however, are largely tailored to the particular prediction model under consideration. 

    We develop a unifying linear programming framework for secretary problems with predictions that characterizes the space of algorithms and provides a systematic approach to both algorithm design and analysis. We demonstrate the framework on three prediction models. 
    
    \begin{itemize}
    \setlength{\itemsep}{0.25em}
    \setlength{\parsep}{0pt}
    \item[\textbullet] For the instance-prediction model of \citet{FujiiYoshida_2024}, we improve the robustness of $1$-consistent algorithms from $0.221${~\cite{Karisani_COSP_2026}} to $0.306$ and provide a near-matching upper bound of $0.307$, improving over the previous upper bound of $1/3+o(1)${~\cite{Choo_Ling_Hardness_2024}}. 
    
    \item[\textbullet] For the max-value prediction model of {\citet{Antoniadis_LearnedAdvice_2020}}, we characterize and achieve the asymptotically optimal consistency–robustness tradeoff for robustness below $0.249$ and improve the best-known tradeoff for all robustness levels.

    \item[\textbullet] For the position-prediction model of \citet{Nourmohammadi_ValueOblivious_2026}, we characterize and achieve the optimal consistency–robustness tradeoff for all robustness levels.
    \end{itemize}
\end{abstract}

\thispagestyle{empty} 

\clearpage
\setcounter{page}{1}

\section{Introduction}

\afterpage{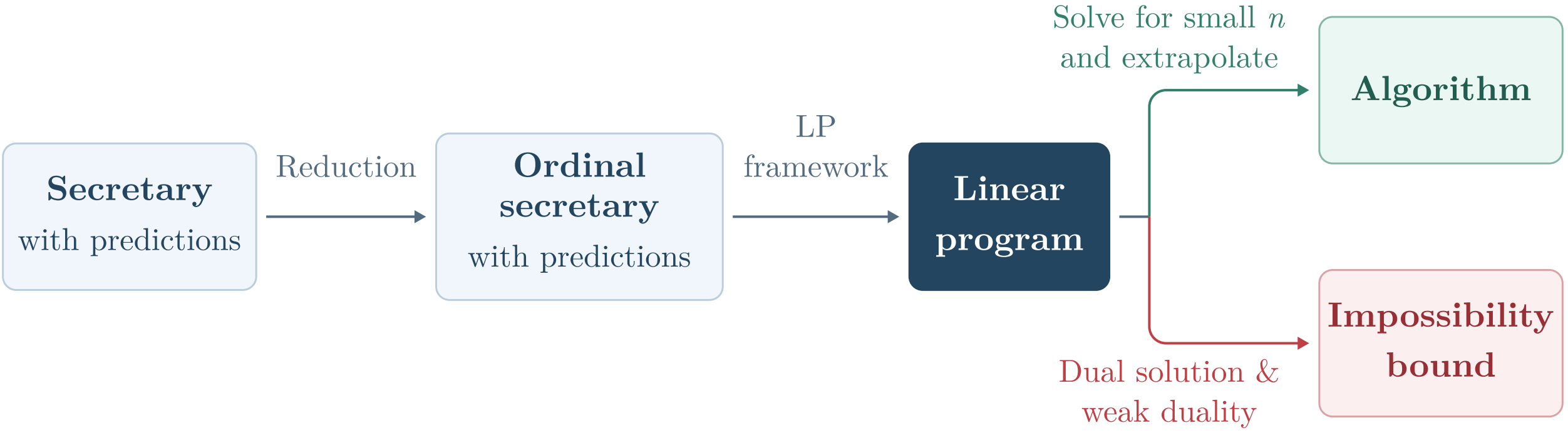
\begin{figure}[H]
    \centering
    \captionsetup{skip=6pt}
    \definecolor{lpNavy}{HTML}{23455F}
    \definecolor{lpBlueFill}{HTML}{F1F6FC}
    \definecolor{lpBlueBorder}{HTML}{BACDDF}
    \definecolor{lpArrow}{HTML}{526B80}
    \definecolor{lpGreen}{HTML}{327F6B}
    \definecolor{lpGreenText}{HTML}{225E4F}
    \definecolor{lpGreenFill}{HTML}{EBF7F2}
    \definecolor{lpGreenBorder}{HTML}{86B5A7}
    \definecolor{lpRed}{HTML}{BF3F45}
    \definecolor{lpRedText}{HTML}{982F35}
    \definecolor{lpRedFill}{HTML}{FBEFF0}
    \definecolor{lpRedBorder}{HTML}{DBA2A5}
    \resizebox{\linewidth}{!}{\begin{tikzpicture}[
            x=1pt, y=1pt,
            font=\normalfont\fontsize{9.5}{11.5}\selectfont,
            every node/.style={anchor=base, inner sep=0pt, outer sep=0pt},
            box/.style={rounded corners=4pt, line width=.55pt},
            arrow/.style={-{Triangle[length=3.5pt,width=3.7pt]},
                line width=.75pt},
            main label/.style={font=\normalfont\fontsize{10.5}{12.5}\selectfont\bfseries},
            sub label/.style={font=\normalfont\fontsize{9.5}{11.5}\selectfont}
        ]
            \path[use as bounding box] (-.5,-63) rectangle (468.5,88);

            \draw[arrow, lpArrow] (79,0) -- (127,0);
            \draw[arrow, lpArrow] (219,0) -- (269,0);
            \draw[lpArrow, line width=.75pt] (335,0) -- (344,0);
            \draw[arrow, lpGreen, rounded corners=5pt]
                (344,0) -- (344,38) -- (392,38);
            \draw[arrow, lpRed, rounded corners=5pt]
                (344,0) -- (344,-38) -- (392,-38);

            \path[box, fill=lpBlueFill, draw=lpBlueBorder]
                (0,-22) rectangle (76,22);
            \path[box, fill=lpBlueFill, draw=lpBlueBorder]
                (130,-25) rectangle (216,25);
            \path[box, fill=lpNavy, draw=lpNavy]
                (272,-22) rectangle (332,22);
            \path[box, fill=lpGreenFill, draw=lpGreenBorder]
                (395,16) rectangle (468,60);
            \path[box, fill=lpRedFill, draw=lpRedBorder]
                (395,-60) rectangle (468,-16);

            \node[main label, text=lpNavy] at (38,5) {Secretary};
            \node[sub label, text=lpNavy] at (38,-10) {with predictions};
            \node[main label, text=lpNavy] at (173,12) {Ordinal};
            \node[main label, text=lpNavy] at (173,0) {secretary};
            \node[sub label, text=lpNavy] at (173,-15) {with predictions};
            \node[main label, text=white] at (302,5) {Linear};
            \node[main label, text=white] at (302,-10) {program};
            \node[main label, text=lpGreenText] at (431.5,35) {Algorithm};
            \node[main label, text=lpRedText] at (431.5,-33) {Impossibility};
            \node[main label, text=lpRedText] at (431.5,-48) {bound};

            \node[text=lpArrow] at (103,12) {Reduction};
            \node[text=lpArrow] at (244,24) {LP};
            \node[text=lpArrow] at (244,12) {framework};
            \node[text=lpGreen, anchor=south, align=center]
            at (350,43)
            {Solve for small \textit{n}\\[.5pt]and extrapolate};
            \node[text=lpRed, anchor=north, align=center]
            at (350,-43)
            {Dual solution \&\\[.5pt]weak duality};
        \end{tikzpicture}}
    \caption{The LP framework for secretaries with predictions.}
    \label{fig: lp-framework-pipeline}
\end{figure}
\afterpage{\begin{figure}[H]
    \centering
    \definecolor{introBlue}{HTML}{0072B2}
    \definecolor{introOrange}{HTML}{CC6500}
    \definecolor{introBound}{HTML}{202020}
    \definecolor{introPreviousBound}{HTML}{BF3F45}
    \pgfplotsset{
        intro tradeoff/.style={
            scale only axis, width=\IntroPlotWidth, height=120pt,
            at={(36pt,38pt)}, anchor=south west,
            xmin=0, xmax=.3798794411714423, ymin=.34, ymax=1.015,
            axis x line*=bottom, axis y line*=left,
            axis line style={line width=.45pt},
            tick align=outside, tick style={line width=.4pt},
            major tick length=2.5pt,
            xtick={0,.1,.2,.3,.3678794411714423},
            xticklabels={0,0.1,0.2,0.3,$1/e$},
            ytick={.3678794411714423,.5,.7357588823428847,1},
            yticklabels={$1/e$,0.5,$2/e$,1.0},
            tick label style={font=\normalfont\fontsize{9}{11}\selectfont},
            scaled ticks=false, grid=major,
            grid style={draw=black!14,line width=.3pt},
            clip=false,
        },
        intro algorithm/.style={no marks, line width=1.1pt},
        intro impossibility/.style={no marks, draw=introBound, line width=2pt,
            dash pattern=on 7pt off 6pt, line cap=butt,
            preaction={draw=white,line width=3pt,
                dash pattern=on 7pt off 6pt,line cap=butt}},
        intro endpoint/.style={only marks,mark=*,mark size=1.8pt,
            mark options={fill=introBlue,draw=introOrange,line width=.5pt}},
    }
    {\small
    \begin{tabular}{@{}l@{\quad}l@{\quad}l@{\quad}l@{}}
    \textcolor[HTML]{CC6500}{\rule[0.4ex]{1.3em}{1.1pt}}\ Previous algorithm &
    \textcolor[HTML]{0072B2}{\rule[0.4ex]{1.3em}{1.1pt}}\ Our algorithm &
    \tikz[baseline=-.5ex]{\draw[introBound,line width=2pt,dash pattern=on 7pt off 6pt]
        (0,0) -- (20pt,0);}\ Our impossibility &
    \textcolor[HTML]{BF3F45}{\rule[0.4ex]{0.3em}{1.8pt}\kern0.15em\rule[0.4ex]{0.3em}{1.8pt}\kern0.15em\rule[0.4ex]{0.3em}{1.8pt}}\ Previous impossibility
    \end{tabular}}
    \par\smallskip
    \captionsetup[subfigure]{font=small,skip=3pt}
    \begin{subfigure}[t]{0.32\linewidth}
        \centering
        \pgfmathsetlengthmacro{\IntroInstanceUnit}{(\linewidth-24pt)/.154}
        \begin{tikzpicture}[font=\normalfont\fontsize{9}{11}\selectfont]
            \path[use as bounding box] (0,0) rectangle (\linewidth,175pt);
            \begin{scope}[shift={(12pt,38pt)},x=\IntroInstanceUnit,y=120pt]
                \draw[black!60,line width=.45pt] (0,.42) -- (.154,.42);
                \foreach \tick/\value in {.002/0.20,.052/0.25,.102/0.30,.152/0.35} {
                    \draw[line width=.4pt] (\tick,.42) -- ++(0,-3pt);
                    \node[anchor=north,inner sep=0pt,yshift=-11pt]
                        at (\tick,.42) {\value};
                }
                \node[font=\normalfont\fontsize{9.5}{11.5}\selectfont]
                    at (.077,.98) {Consistency $=1$};
                \draw[introOrange,opacity=.17,line width=4pt]
                    (.023,.42) -- (.1353333333333333,.42);
                \fill[introOrange] (.023,.42) circle[radius=1.8pt];
                \draw[introPreviousBound,line width=1.1pt,dash pattern=on 2pt off 1.5pt]
                    (.1353333333333333,.35) -- (.1353333333333333,.49);
                \node[text=introOrange,anchor=south,inner sep=0pt]
                    at (.023,.52) {0.221~\cite{Karisani_COSP_2026}};
                \node[text=introPreviousBound,anchor=south,inner sep=0pt]
                    at (.1353333333333333,.52) {$1/3$~\cite{Choo_Ling_Hardness_2024}};
                \draw[introBlue,line width=4pt] (.108,.42) -- (.109,.42);
                \draw[introBound,line width=1.1pt,dash pattern=on 2pt off 1.5pt]
                    (.109,.35) -- (.109,.49);
                \fill[introBlue] (.108,.42) circle[radius=1.8pt];
                \draw[introBlue,line width=.5pt] (.075,.73) -- (.1085,.45);
                \node[inner sep=0pt] at (.075,.78)
                    {\textcolor{introBlue}{[0.306, }\textcolor{introBound}{0.307]}};
            \end{scope}
            \node[anchor=base,font=\normalfont\fontsize{9.5}{11.5}\selectfont]
                at (.5\linewidth,10pt) {Robustness};
        \end{tikzpicture}
        \caption{Instance predictions}
        \label{fig: instance-prediction-bounds}
    \end{subfigure}\hfill
    \begin{subfigure}[t]{0.32\linewidth}
        \centering
        \pgfmathsetlengthmacro{\IntroPlotWidth}{\linewidth-43pt}
        \begin{tikzpicture}
            \path[use as bounding box] (0,0) rectangle (\linewidth,175pt);
            \begin{axis}[intro tradeoff]
                \addplot[black!17,line width=.4pt,dashed]
                    coordinates {(0,.3678794411714423) (.3798794411714423,.3678794411714423)};
                \addplot[intro algorithm,introOrange]
                    table[x=beta,y=previous] {images/intro-max-value-predictions.dat};
                \addplot[intro algorithm,introBlue]
                    table[x=beta,y=ours] {images/intro-max-value-predictions.dat};
                \addplot[intro impossibility]
                    table[x=beta,y=upper] {images/intro-max-value-predictions.dat};
                \addplot[intro endpoint]
                    coordinates {(.3678794411714423,.3678794411714423)};
                \node[anchor=north east,xshift=-2pt,yshift=-2pt,
                    font=\normalfont\fontsize{9}{11}\selectfont]
                    at (axis cs:.1600275569,.7680969269)
                    {\cite{Antoniadis_LearnedAdvice_2020}};
            \end{axis}
            \node[anchor=base,font=\normalfont\fontsize{9.5}{11.5}\selectfont]
                at ({36pt+.5*\IntroPlotWidth},10pt) {Robustness};
            \node[rotate=90,font=\normalfont\fontsize{9.5}{11.5}\selectfont]
                at (5pt,98pt) {Consistency};
        \end{tikzpicture}
        \caption{Max-value predictions}
        \label{fig: max-value-intro-tradeoff}
    \end{subfigure}\hfill
    \begin{subfigure}[t]{0.32\linewidth}
        \centering
        \pgfmathsetlengthmacro{\IntroPlotWidth}{\linewidth-43pt}
        \begin{tikzpicture}
            \path[use as bounding box] (0,0) rectangle (\linewidth,175pt);
            \begin{axis}[intro tradeoff]
                \addplot[black!17,line width=.4pt,dashed]
                    coordinates {(0,.3678794411714423) (.3798794411714423,.3678794411714423)};
                \addplot[intro algorithm,introOrange]
                    table[x=beta,y=previous] {images/intro-position-predictions.dat};
                \addplot[intro algorithm,introBlue]
                    table[x=beta,y=ours] {images/intro-position-predictions.dat};
                \addplot[intro algorithm,introBlue]
                    coordinates {(.3678794411714423,.3678794411714423)
                                 (.3678794411714423,.7357588823428847)};
                \addplot[intro impossibility]
                    table[x=beta,y=upper] {images/intro-position-predictions.dat};
                \addplot[intro impossibility]
                    coordinates {(.3678794411714423,.3678794411714423)
                                 (.3678794411714423,.7357588823428847)};
                \addplot[intro endpoint]
                    coordinates {(.3678794411714423,.3678794411714423)};
                \node[anchor=north east,xshift=-2pt,yshift=-3pt,
                    font=\normalfont\fontsize{9}{11}\selectfont]
                    at (axis cs:.1999729143,.9488290443)
                    {\cite{Nourmohammadi_ValueOblivious_2026}};
            \end{axis}
            \node[anchor=base,font=\normalfont\fontsize{9.5}{11.5}\selectfont]
                at ({36pt+.5*\IntroPlotWidth},10pt) {Robustness};
            \node[rotate=90,font=\normalfont\fontsize{9.5}{11.5}\selectfont]
                at (5pt,98pt) {Consistency};
        \end{tikzpicture}
        \caption{Position predictions}
        \label{fig: position-prediction-tradeoff2}
    \end{subfigure}
    \captionsetup{justification=justified,singlelinecheck=false}
    \caption[Our results.]{An overview of our results. Previous algorithms in (\subref{fig: max-value-intro-tradeoff}) and (\subref{fig: position-prediction-tradeoff2}) correspond to i) the best guarantee obtained by randomizing between the two endpoint algorithms and the guarantee stated in~\cite{Antoniadis_LearnedAdvice_2020} for their Algorithm~1, and ii) the R-WNA algorithm in~\cite{Nourmohammadi_ValueOblivious_2026}, respectively (asymptotic tradeoffs). Note that for (b) and (c) there were no general impossibility results prior to this work beyond $1$-consistency.}
    \label{fig: three-model-overview}
\end{figure}
}}

The secretary problem is a fundamental model of online decision-making. In its classical formulation, $n$ candidates arrive in uniformly random order and a decision-maker must irrevocably select one without any information regarding future candidates. In the ordinal version, only relative ranks are observed and the objective is to maximize the probability of selecting the best candidate; in the cardinal version, candidate values are observed and the objective is to maximize expected value. The classic threshold policy achieves the asymptotically optimal $1/e$ guarantee in both settings. The secretary problem has since inspired a rich literature on sequential decision-making under uncertainty, including numerous variants and extensions of the original problem.

In many applications, however, the decision-maker may have access to some information about candidates who have not yet arrived. For example, historical data can be used to generate predictions about the quality or arrival order of future candidates. Such predictions can potentially lead to substantially improved outcomes, but they may also be unreliable, so relying too heavily on them can compromise worst-case performance. The framework of \emph{algorithms with predictions}~\cite{mahdian2007allocating,lykouris2021competitive,mitzenmacher_vassilvitskii_2021} formalizes this tradeoff: the goal is to achieve improved guarantees when the predictions are accurate, known as \emph{consistency}, while maintaining  desirable guarantees even when they are arbitrarily inaccurate, known as \emph{robustness}.

The literature on \emph{secretaries with predictions} has studied the secretary problem in the algorithms with predictions framework,
based on a wide variety of different types of predictions, such as predictions regarding the values of all the candidates~\cite{FujiiYoshida_2024,Choo_Ling_Hardness_2024,balkanski2024fair,Karisani_COSP_2026,Yiming_Ordering_2026,Yuan_MultipleChoice_2026,Beyhaghi_ConstrainedSelection_2026}, the maximum value~\cite{Antoniadis_LearnedAdvice_2020, onlineauctions}, and the arrival time of the best candidate~\cite{Nourmohammadi_ValueOblivious_2026}.
Despite substantial progress, the resulting approaches for algorithm design and analysis have largely been tailored to the particular prediction model under consideration. This leaves open whether these models admit a common algorithmic framework and, more ambitiously, whether one can systematically characterize the optimal consistency–robustness tradeoff rather than designing and analyzing algorithms on a model-by-model basis.

\begin{center}
\emph{Can we characterize the space of algorithms for secretary problems with predictions\\ in a way that systematically reveals optimal consistency–robustness tradeoffs?}
 \end{center}

\subsection{Our Results}

\paragraph{A unifying LP framework.} Our main conceptual contribution is a linear programming framework that characterizes the space of algorithms for the ordinal secretary problem under an \emph{arbitrary} prediction model. For any consistency target $\alpha$, the LP maximizes robustness $\beta$.  Crucially, the formulation is exact: every feasible LP solution induces an online algorithm with the corresponding robustness and consistency guarantees, and every online algorithm induces a feasible LP solution. Consequently, solving the LP characterizes the optimal consistency–robustness tradeoff for the prediction model under consideration. The key idea is to associate a variable with every observable history, consisting of the prediction and the candidate information revealed so far. This variable represents the probability of selecting the current candidate; online feasibility, consistency, and robustness can then all be expressed through linear constraints.

Beyond serving as a characterization, the LP also serves as an algorithm-discovery tool. We solve it computationally for small $n$, inspect the structure of its optimal solutions, and extrapolate this structure to conjecture explicit algorithms for general $n$. To demonstrate the potential of this approach, we revisit the instance-prediction model of \citet{FujiiYoshida_2024}, the max-value prediction model of \citet{Antoniadis_LearnedAdvice_2020}, and the position-prediction model of \citet{Nourmohammadi_ValueOblivious_2026}. For each model, we also derive impossibility results by exhibiting feasible dual solutions and applying weak duality. In several cases, these bounds match our positive results, yielding the optimal consistency–robustness tradeoff. Thus, the LP can play both a prescriptive role in discovering algorithms and a certifying role in proving their optimality. \Cref{fig: lp-framework-pipeline} illustrates the general approach.

\paragraph{Instance-Prediction Model.}
In the instance-prediction model of \citet{FujiiYoshida_2024} for the cardinal secretary problem, the algorithm receives a prediction of the entire input instance, i.e., of each candidate's value. In this model, they showed that they can achieve a consistency of $1$  (i.e., ensuring they always select the optimal candidate whenever the prediction is accurate), while maintaining a robustness of $0.215$. They also showed that no $1$-consistent algorithm can be better than $0.348$-robust.
The positive result for the robustness of perfectly consistent algorithms was subsequently improved to $0.221$~\citep{Karisani_COSP_2026},  and the impossibility bound on the robustness of such algorithms was also improved to $1/3+o(1)$~\citep{Choo_Ling_Hardness_2024}.

Our results nearly resolve this line of work by determining, up to a small gap, the optimal robustness achievable under $1$-consistency: we give an algorithm with a robustness guarantee of $0.306$ and prove an upper bound of $0.307$. \Cref{fig: instance-prediction-bounds} compares our bounds with the previous guarantees.

\begin{restatable}{theorem}{InstancePredictionTheorem}\label{thm:instance-prediction-summary}
    For instance predictions, there is a $0.306$-robust algorithm that is perfectly consistent. Moreover, no perfectly consistent algorithm can be better than $0.307$-robust.
\end{restatable}

In the chosen-order variant of the instance-prediction model, the algorithm can use the predicted values to choose the candidates' arrival order. Even with this additional control, the previous robustness guarantees under perfect consistency were $0.229$~\citep{Yiming_Ordering_2026} and $0.262$~\citep{Karisani_COSP_2026}, both below our guarantee of $0.306$ for  random arrivals.

Although the instance-prediction model provides a predicted value for every candidate, our algorithm, \textsc{TopTwo}, uses only the identities of the two best candidates according to the prediction and ordinal comparisons. These comparisons are between arriving candidates' values and between those values and the predicted maximum. To apply our LP framework, we introduce an ordinal analogue of instance predictions that retains the predicted ordering and comparisons between observed and predicted values while discarding numerical values. We then restrict the LP to the information used by \textsc{TopTwo}. Computational experiments on this restricted LP for small $n$ helped guide its design.\footnote{The robustness analysis is analytic except for a numerical check of a single inequality in finitely many cases.}

For the impossibility result, we specialize the LP for the full ordinal model to instances in which some candidates exceed every predicted value while the remaining candidates match their predictions, and exhibit a feasible dual solution.\footnote{The construction and feasibility proof are analytical,
and we check computationally that the dual objective value is below $0.307$, giving the impossibility result.} We give a reduction to extend this result to the cardinal model up to an arbitrarily small loss in robustness. Thus, our impossibility result applies to all $1$-consistent cardinal algorithms, including those using the full predicted value vector and the numerical values observed on arrival.

\paragraph{MaxValue-Prediction Model.}
In the max-value prediction model of \citet{Antoniadis_LearnedAdvice_2020} for the cardinal secretary problem, the algorithm receives a prediction of the maximum value among the candidates. The candidate values are assumed to be distinct. For any robustness target $\beta\in(0,1/e)$, their guarantees yield asymptotic consistency $\max\left\{e^{W_0(-\beta)}-e^{W_{-1}(-\beta)},\,1-(e-1)\beta\right\}$, where $W_0$ and $W_{-1}$ denote the principal and lower real branches of the Lambert $W$ function, respectively.\footnote{For $x\in[-1/e,\infty)$, $W_0(x)$ is the unique $w\geq -1$ satisfying $we^w=x$. For $x\in[-1/e,0)$, $W_{-1}(x)$ is the unique $w\leq -1$ satisfying $we^w=x$.}

We determine the asymptotically optimal consistency--robustness tradeoff for every fixed robustness target $\beta\in[0,0.249]$, with positive and impossibility results that match up to a vanishing term. For higher robustness targets $\beta\in(0.249,1/e)$, we improve the previous asymptotic tradeoff.

\begin{restatable}{theorem}{MaxValueTheorem}
\label{thm: max value theorem}
    For max-value predictions,
    \vspace{-1pt}
    \begin{itemize}
    \item for all $\beta \in (0, 1/e)$, any $\beta$-robust algorithm is at most $\left(\beta + e^{W_0(-\beta)} + o(1) \right)$-consistent,
    \item for all $\beta \in [0, 0.249]$, there is a $\beta$-robust algorithm with consistency $\beta + e^{W_0(-\beta)}$, and
    \item for all $\beta \in (0.249, 1/e]$, there is a $\beta$-robust algorithm with consistency $\beta + \allowbreak\frac{1/e - \beta}{1/e - 0.249} e^{W_0(-0.249)}$.
    \end{itemize}
    \vspace{-1pt}
\end{restatable}

Our algorithm uses the predicted maximum only as a comparison threshold: it relies on relative ranks and whether each arriving candidate's value is below, equal to, or above that threshold. We formulate an ordinal analogue based on these comparisons. For robustness targets above $0.249$, we simply randomize between the algorithm at $0.249$ and the classical secretary algorithm. \Cref{fig: max-value-intro-tradeoff} compares our tradeoff with the previous guarantees.

For the impossibility result, we instantiate our LP framework for this ordinal model and specialize it to paired instances with the same prediction: in one the prediction is correct, while in the other it overestimates the maximum. We exhibit a feasible dual solution and extend the resulting bound to the cardinal model with vanishing loss, using a reduction similar to that for instance predictions. 

\paragraph{Position-Prediction Model.} In the position-prediction model of \citet{Nourmohammadi_ValueOblivious_2026} for the ordinal secretary problem, the algorithm receives a prediction $\hat t$ of the arrival position of the best candidate. Their R-WNA algorithm achieves the asymptotic consistency--robustness tradeoff shown in \Cref{fig: position-prediction-tradeoff2}. They also show that this tradeoff is optimal within a restricted class of algorithms called randomized wait-and-accept algorithms.

We completely characterize the optimal consistency--robustness tradeoff for every $n$: our algorithm, \textsc{PosPred}, achieves the optimal consistency at every robustness target.

\begin{restatable}{theorem}{PositionPredictionTheorem}\label{thm:position-prediction-summary}
In the position-prediction model, for any fixed $n$ and any robustness target $\beta\in [0, 1/e]$, the $\textsc{PosPred}$ algorithm with parameter $\beta$ is $\beta$-robust and achieves the optimal consistency among all $\beta$-robust algorithms. Moreover, for any fixed $\beta \in [0, 1/e)$, this consistency converges to $\beta + e^{W_0(-\beta)} > 2/e$ as $n \to \infty$.
\end{restatable}

In particular, we obtain consistency approaching $2/e$ at robustness $1/e-o(1)$, twice the corresponding asymptotic guarantee of R-WNA. The optimal tradeoff is achieved using only the predicted position and whether each arriving candidate is best so far. Since this model is already ordinal, our LP framework applies directly. Solving the LP for small $n$ revealed optimal policies beyond mixtures of threshold algorithms; the structure of these solutions helped guide the design of \textsc{PosPred}. As in the other two models, we exhibit a feasible dual solution;  its objective matches that of the primal solution induced by \textsc{PosPred}, proving optimality.

\subsection{Additional Related Work}

\citet{Buchbinder_LP_2010} introduced a linear programming approach for the classical secretary problem that recovers the tight $1/e$ guarantee by characterizing the space of all secretary algorithms as a linear program. They also used this approach to characterize optimal algorithms for several variants, including the generalized $(j,k)$-secretary problem. Building on this work, LP-based approaches have been used for welfare maximization in online $k$-item auctions and bipartite $k$-matching in random order~\citep{chan2014revealing}, a broad family of advice models including samples, known distributions, and noisy binary advice~\citep{Duetting_Advice_2021}, the knapsack secretary problem~\citep{abels2022knapsack,balkanski2026knapsack}, secretary-type optimal stopping with samples~\citep{correa2024sample}, the secretary problem with predictions~\citep{FujiiYoshida_2024}, and revenue maximization in single-item online auctions~\citep{onlineauctions}. These LPs are closely related to factor-revealing LPs, but play a stronger role in secretary problems by characterizing the space of feasible algorithms, thereby revealing both the optimal competitive ratio and an algorithm achieving it. The LP of~\citet{FujiiYoshida_2024}, which considers the same instance-prediction model as we do, is constructed specifically for a hard family of instances to prove an impossibility result, whereas our LP applies to arbitrary instances and prediction models. Conceptually, secretaries with predictions is closely related to the secretaries with advice framework of~\citet{Duetting_Advice_2021}. The key difference is that their framework assumes that the joint distribution of the advice and candidate ranks is known, whereas algorithms with predictions make no stochastic assumptions on the accuracy of the predictions.

\section{Preliminaries}

In the \textbf{cardinal secretary problem,} there is a set $[n] = \{1, \ldots, n\}$ of $n$ candidates, and each candidate $i$ has a value $v_i \geq 0$.\footnote{Without loss of generality, we assume that $v_i>0$ for at least one candidate $i$, ensuring that $\max_i v_i>0$.} The candidates arrive in a uniformly random order $\pi \in \Pi$, where $\Pi$ is the set of all permutations $\pi : [n] \rightarrow [n]$, and $\pi(t)$ denotes the candidate arriving at time $t \in [n]$ according to $\pi$. At each time $t$, an algorithm \alg observes the current candidate's identity $\pi(t)$  and its value $v_{\pi(t)}$, and must irrevocably decide whether to accept or reject this candidate. It can accept at most one candidate and we let  $\alg(\pi, v)$ denote the candidate that is (potentially randomly) selected by \alg over instance $v = (v_1, \ldots, v_n)$ and arrival order $\pi$. We abuse notation and write $\alg(\pi)$ when $v$ is clear from context. For a given instance $v$, the goal is to maximize the ratio $\mathbb{E}_{\alg, \pi}[v_{\alg(\pi)}] / \max_{i \in [n]} v_{i}$ of the value of the selected candidate to the value of the best candidate.  We let $\mathcal V$ denote the set of non-negative value vectors
$v = (v_1,\ldots,v_n)$.

In the \textbf{ordinal secretary problem,} the candidates do not have values $v_i$, but there is  a ranking $r$ over the $n$ candidates. We let $i \succ_r j$ denote that candidate $i$ is a better candidate than $j$ according to $r$, $r(1)$  the best candidate, and $\R = \{r : r \text{ is a total ranking of } [n]\}$ the set of all ordinal instances.\footnote{We assume that the ranking is strict, which we can ensure using a consistent tie-breaking rule.} At each time $t$, an algorithm \alg observes the current candidate's identity $\pi(t)$  and its rank relative to previously observed candidates, i.e., $1+|\{t' \in [t-1]: \pi(t') \succ_r \pi(t)\}|$. For a given instance $r$, the goal is to maximize the probability $\Pr_{\alg, \pi}[\alg(\pi) = r(1)]$ that the selected candidate is the best candidate.

\subsection{Unified definitions of prediction models, consistency, and robustness}

In a secretary problem with predictions, the algorithm is also provided with an unreliable prediction $p$ regarding the instance at hand. Different variants have been studied, in which $p$ may correspond to different quantities. We propose a flexible definition of a prediction model  that applies to both the cardinal and ordinal settings and captures previously studied models.  Let $\I$ denote the set of instances, with $\I=\V$ in the cardinal setting and $\I=\R$ in the ordinal setting. A prediction model specifies a prediction space $\P(I)$ for each instance $I \in \I$ and a mapping that identifies, for each instance $I \in \I$ and arrival order $\pi$, the correct prediction $p \in \P(I)$.\footnote{We assume that there is a unique correct prediction $p\in\P(I)$ for each instance $I\in\I$ and arrival order $\pi\in\Pi$. To the best of our knowledge, this is the case in all prediction models studied for the secretary problem. Our consistency definition in Definition~\ref{def:consrob} and LP framework in Section~\ref{sec:LP} extend straightforwardly to settings with multiple correct predictions by requiring the consistency constraint to hold for every correct prediction. We therefore make the uniqueness assumption  for simplicity of exposition.}

\begin{definition}
    A prediction model $(\P,\rho)$ consists of a prediction space $\P(I)$ for each instance $I\in\I$ and a mapping $\rho$ such that $\rho(I,\pi)\in\P(I)$ for every instance $I\in\I$ and arrival order $\pi\in\Pi$. 
\end{definition}

This definition allows parts of $p$ to be revealed online, as candidates arrive. The same definition applies to the cardinal setting with $\mathcal I=\mathcal V$ and to the ordinal setting with $\mathcal I=\mathcal R$.

The candidate that is (potentially randomly) selected by an algorithm with predictions \alg is denoted by $\alg(\pi, p, I)$, or $\alg(\pi, p)$ when $I$ is clear from context.
We also let $\Gamma(\alg, \pi, p, I) \in [0,1]$ denote the performance of algorithm $\alg(\pi, p)$ over instance $I$, i.e., for a cardinal instance $I = v$,  $\Gamma(\alg, \pi, p, v) = \mathbb{E}_\alg[v_{\alg(\pi, p)}] / \max_{i \in [n]} v_i$ and for an ordinal instance $I = r$, $\Gamma(\alg, \pi, p, r) = \Pr_\alg[\alg(\pi, p) = r(1)]$. The two standard performance criteria in algorithms with predictions are consistency, which is the performance guarantee when the prediction is correct, and robustness, which is the performance guarantee when the prediction may be arbitrarily inaccurate. We next give unified definitions of consistency and robustness that apply to any prediction model $(\P,\rho)$ for either the cardinal or the ordinal version of the problem.

\begin{definition}
\label{def:consrob}
An algorithm \alg for a prediction model $(\P, \rho)$ is $\alpha$-consistent and  $\beta$-robust if
$$\inf_{I \in \I} \mathbb{E}_\pi[\Gamma(\alg, \pi, \rho(I, \pi), I)] \geq  \alpha \qquad \text{ and } \qquad \inf_{I \in \I, p \in \P(I)} \mathbb{E}_\pi[\Gamma(\alg, \pi, p, I)] \geq  \beta.$$
\end{definition}

In the consistency guarantee, the prediction supplied to the algorithm is the correct prediction $\rho(I,\pi)$ associated with the realized instance $I$ and arrival order $\pi$. In contrast, the robustness guarantee must hold for every prediction  $p\in\P(I)$. In both cases, performance is measured in expectation over the uniformly random arrival order, with the algorithm's internal randomness already incorporated into  $\Gamma $. Unless explicitly specified,  probabilities and expectations are, throughout this paper, over the random order $\pi$ and the randomness of the algorithm.

\paragraph{Specific prediction models.}
We focus on three prediction models: the instance-prediction model of \citet{FujiiYoshida_2024}, the max-value prediction model of \citet{Antoniadis_LearnedAdvice_2020} for the cardinal secretary problem, and the position-prediction model of \citet{Nourmohammadi_ValueOblivious_2026} for the ordinal secretary problem.
In the instance-prediction model, the prediction space is $\P(v)=\mathbb{R}_{\geq 0}^n$ for all $v \in \V$ and the correct prediction is the true value vector of the candidates, i.e., $\rho(v,\pi)=v$.
In the max-value prediction model, the prediction space is $\P(v)=\mathbb{R}_{\geq 0}$ for all $v \in \V$ and the correct prediction is the maximum value among the candidates, i.e., $\rho(v,\pi)=\max_{i\in[n]}v_i$. For this model, we assume that the candidate values are distinct, as in \citet{Antoniadis_LearnedAdvice_2020}.
In the position-prediction model, the prediction space is $\P(r)=[n]$ for all $r \in \R$ and the correct prediction is the arrival time of the best candidate, i.e., $\rho(r,\pi)=\pi^{-1}(r(1))$.

\section{The Linear Programming Framework}
\label{sec:LP}

In this section, we present the LP framework that characterizes the optimal consistency-robustness tradeoff for the ordinal secretary problem under an arbitrary prediction model $(\P, \rho)$. We begin by highlighting the main obstacle to extending the LP framework of~\citet{Buchbinder_LP_2010} to the setting with predictions. In~\citep{Buchbinder_LP_2010}, the variable $p_t$ denotes the probability that a mechanism accepts the candidate arriving at time $t$, where the mechanism is, without loss of generality, restricted to accept a candidate only if it is best-so-far. Their formulation crucially relies on the fact that rejecting the first $t-1$ candidates is independent of the candidate at time $t$ being the best-so-far candidate. In settings with predictions, however, this independence generally fails, since the prediction may be correlated with the ranking and, thus, conditioning on the prediction can make the algorithm's earlier accept/reject decisions dependent on whether the candidate at time  $t$ is the best-so-far. To accommodate this, we introduce an LP with different variables that  are indexed by the full history available to the algorithm, rather than by position alone.

Formally, given an ordinal instance $r\in \I$, an ordering $\pi\in \Pi$, and some prediction $p\in \P(r)$, we denote the induced \emph{history at time $t$} as $H(r, \pi, p, t)$, which captures all information on which the algorithm's decision at time $t$ may depend on. Also, for a given history $h=H(r, \pi, p, t)$ and any time $t' \leq t$, we let $h_{t'}=H(r, \pi, p, t')$ denote the information of history $h$ that is observable at time $t'$. We let $\H$ denote the set of all histories and $t(h)$ the time $t$ corresponding to history $h$. 

To define the choices of an algorithm $\alg$ for each history $h$, we introduce a variable $x_h \in [0,1]$ that corresponds to the probability of \textsc{Alg} rejecting every candidate before time $t(h)$ and accepting the candidate at time $t(h)$ under history $h$. Formally, if we let $A_{h}$ (resp.\ $R_h$) denote the event that the algorithm accepts (resp.\ rejects) the current candidate when observing history $h$, then 
\begin{equation*}
x_h = \Pr_{\textsc{Alg}} [A_{h} \text{ and } R_{h_{t'}} \text{ for all } t' < t(h)].    
\end{equation*}
We denote the vector of variables $x_h$, for all $h \in \H$, by $\x$. Note that the randomness in $x_h$ is just w.r.t.\ the algorithm, since $h$ already fixes all information observed up to time $t(h)$, including the partial arrival order up to that time. For deterministic algorithms, $x_h\in \{0,1\}$.

\begin{equation*}
    \begin{aligned}
    \max \quad & 
     \beta \\
    \text{s.t.}\quad
        & \frac{1}{n!}\sum_{\pi \in \Pi} x_{H(r, \pi, \rho(r, \pi), \pi^{-1}(r(1)))} \geq \alpha 
    &&  \hspace{.8cm} \forall r \in \R\\
        & \frac{1}{n!}\sum_{\pi \in \Pi} x_{H(r, \pi, p, \pi^{-1}(r(1)))} \geq \beta 
    &&   \forall r \in \R, p \in \P(r) \\
    & \sum_{t=1}^n x_{H(r,  \pi, p, t) }  \leq 1 
    &&   \forall r \in \R, \pi \in \Pi, p \in \P(r)\\
    & x_{h}\geq 0
    &&   \forall h \in \H\\
    & \beta\geq 0.
    \end{aligned}
\end{equation*}

 Given a prediction model $\P$ and consistency target $\alpha$, the general linear program is the LP defined above as $LP(\P, \alpha)$.  The first family of constraints enforces consistency: the average (over arrival orders $\pi$) success probability is at least $\alpha$ when the prediction is accurate. The second family of constraints enforces robustness: the success probability is at least $\beta$ for every prediction, giving the LP a min-max structure in which the algorithm's worst case over predictions is maximized. Finally, the third family of constraints enforces feasibility via a pathwise bound along a fixed $(r,\pi,p)$, unlike the corresponding constraint $p_t \le \tfrac{1}{t}\big(1-\sum_{t'<t}p_{t'}\big)$ for all $t \in [n]$ in~\cite{Buchbinder_LP_2010}, which is a recursive bound relating aggregate probabilities across positions using their previously discussed independence property. We show that every feasible solution $\x$  to $LP(\P,  \alpha)$ induces a well-defined algorithm and conversely that every algorithm induces a feasible vector $\x$. 

\begin{restatable}{lemma}{FrameworkFeasibleToAlg}\label{lem:feasible-to-alg}
For any prediction model $\mathcal P$ and $\alpha \in [0,1]$, if $(\x, \beta)$ is a feasible solution to $LP(\P,  \alpha)$, it induces an algorithm that is $\alpha$-consistent and $\beta$-robust for prediction model $\mathcal P$. Conversely, for any prediction model $\mathcal P$, $\alpha, \beta \in [0,1]$, and $\alpha$-consistent and $\beta$-robust algorithm for prediction model $\mathcal P$, there exists a feasible solution $(\x, \beta)$ to $LP(\P,  \alpha)$.
\end{restatable}

\section{Instance Predictions}
\label{sec: instance predictions}

We now consider the instance prediction model for the cardinal secretary problem, where the prediction, denoted $\hat v\in\mathbb{R}_{\geq 0}^n$, is a predicted value for each candidate and the correct prediction for instance $v$ is $\rho(v,\pi)=v$. 

To apply our LP framework to instance predictions, we introduce an ordinal analogue of the model, called the ordinal-top$n$-instance prediction model, in \cref{subsec: ordinal topn model}. This model retains the predicted ordering and comparisons between arriving candidates and predicted qualities while discarding their numerical values. We show how to implement any algorithm for this model in the cardinal setting
while preserving its consistency and robustness guarantees.

In \cref{subsec: instance predictions algorithm}, we use our LP framework to guide the design of our algorithm, $\textsc{TopTwo}$. In \Cref{subsec: instance predictions analysis}, we show that $\textsc{TopTwo}$ is $1$-consistent and $0.306$-robust in the ordinal model. In \cref{subsec: instance predictions impossibility}, we then establish a nearly matching upper bound of $0.307$ on the robustness of $1$-consistent ordinal algorithms. Finally, in \cref{sec:cardinal-to-ordinal-reduction}, we prove a reduction that transfers our ordinal upper bound to the cardinal setting. We combine these results in \cref{subsec:instance-theorem-proof} to prove our main result for this model, \cref{thm:instance-prediction-summary}.

\subsection{Ordinal analogue of instance-prediction model}\label{subsec: ordinal topn model}

The ordinal-top$n$-instance prediction model is an ordinal analogue of the instance prediction model that provides strictly less information. We introduce this model to apply our LP framework and guide the design of an algorithm for cardinal instance predictions.

In the ordinal-top$n$-instance model, the algorithm receives offline a permutation $(\hat{\imath}_1, \hat{\imath}_2, \dots \hat{\imath}_n)$ of the candidate identities, ordered from predicted best to predicted worst. When a candidate $i$ arrives, in addition to its relative rank
among the candidates seen so far, the algorithm also observes a predicted comparison $\hat q(i, j) \in \{\prec,=,\succ\}$ regarding whether the quality of candidate $i$ is below, equal to, or above the predicted quality of $\hat{\imath}_j$ for each $j \in [n]$. The prediction space $\P(r)$ consists of all predictions $p = (\hat{\imath}_1, \dots, \hat{\imath}_n, \hat{q})$ for which there exists an assignment of numerical values to the actual and predicted qualities that realizes both strict rankings and every comparison $\hat{q}(i, j)$. This restriction rules out inconsistent comparisons that could not arise from any cardinal instance and prediction. For an ordinal instance $r$, the correct prediction is $\rho(r,\pi)=(r(1), r(2), \dots, r(n), \hat{q})$ where $\hat{q}(i, j)$ is $\succ$ for all $r^{-1}(i) < j$, $=$ for $r^{-1}(i) = j$, and $\prec$ for all $r^{-1}(i) > j$.

We first show that consistency and robustness guarantees for ordinal-top$n$-instance predictions extend directly to instance predictions in the cardinal secretary problem. 
\begin{restatable}{lemma}{LemInstanceReduction}
\label{lem:instancereduction}
    If there exists an $\alpha$-consistent and $\beta$-robust algorithm for ordinal-top$n$-instance predictions, then there exists an $\alpha$-consistent and $\beta$-robust algorithm for instance predictions in the cardinal secretary problem.
\end{restatable}

The proof of \Cref{lem:instancereduction} handles ties in cardinal inputs by using the same tie-breaking order for both rankings and for comparisons between actual and predicted values. It also relies on a more general reduction showing that guarantees for instance predictions in ordinal secretary problems carry over to instance predictions in cardinal secretary problems whenever the former predictions can be generated from the latter (\Cref{lem:generalreduction}). This general reduction will also be used in the max-value prediction model in \Cref{sec: max value}, so we present it here and defer its proof to \cref{subsec: omitted proofs from ordinal topn model}.

\begin{restatable}{lemma}{LemGeneralReduction}
\label{lem:generalreduction}
Let $(\P^{\mathrm{card}},\rho^{\mathrm{card}})$ be a prediction model for the cardinal secretary problem and let $(\P^{\mathrm{ord}},\rho^{\mathrm{ord}})$ be a prediction model for the ordinal secretary problem. Suppose there exists a mapping
$\phi$ such that, for every $v\in\mathcal V$
and every $p\in\P^{\mathrm{card}}(v)$, $\phi(p,v)\in\P^{\mathrm{ord}}(r_v)$ where $r_v$ is the ranking induced by $v$, and the following conditions hold.

\begin{enumerate}
\item For every $v \in \mathcal V$ and $\pi \in \Pi$, if
$p=\rho^{\mathrm{card}}(v,\pi)$, then $\phi(p,v)=\rho^{\mathrm{ord}}(r_v,\pi)$.
\item For every $v \in \mathcal V$ and $p \in \P^{\mathrm{card}}(v)$, the information from $\phi(p,v)$ available to the ordinal algorithm at time $t$ can be constructed using only $p$ and the identities and values of the candidates observed up to time $t$.
\end{enumerate}

Then, if there exists an $\alpha$-consistent and $\beta$-robust algorithm for $(\P^{\mathrm{ord}},\rho^{\mathrm{ord}})$, there exists an $\alpha$-consistent and $\beta$-robust algorithm for $(\P^{\mathrm{card}},\rho^{\mathrm{card}})$.
\end{restatable}

\subsection{Algorithm Description}\label{subsec: instance predictions algorithm}
\newcommand{\TT}{\textsc{TopTwo}}

We now give our $\TT$ algorithm (\Cref{alg: newtoptwo}) in the ordinal-top$n$-instance model. $\TT$ uses only a subset of information (all other prediction information is ignored) provided by this model: $\hat{\imath}_1$ and $\hat{\imath}_2$, the predicted identities of the top two candidates, and $\hat{q}(i, 1)$, the comparison of each candidate $i$ to the predicted quality of $\hat{\imath}_1$.

\paragraph{From the LP to the algorithm.} We instantiated the general history-based LP with prediction information restricted to these two identities and comparisons with the predicted best candidate's quality. This restriction reduces the number of observable histories, making the LP more compact than the full top-$n$ formulation. Since the instantiated LP follows directly from specializing the general history-based LP, we omit its full statement and instead summarize the insight from its solutions. We solved this smaller LP for $1$-consistent algorithms at small values of $n$, and used the structure of its solutions to develop the algorithm below. 

\paragraph{Continuous-time model.} In the continuous-time secretary model, each candidate $i \in [n]$ is assigned an independent arrival time $t(i) \in [0, 1]$ drawn from the uniform distribution on $[0, 1]$. When candidate $i$ arrives at time $t(i)$, the algorithm must make an irrevocable decision about accepting candidate $i$ or not. The random-order and continuous-time models are known to be equivalent.\footnote{Reduction from the continuous-time to the random-order model: if $t(i)$ is the $k$-th smallest among the $n$ times, then candidate $i \in [n]$ is the $k$-th arrival; the resulting order is a uniformly random permutation of the candidates. For the opposite direction, sampling $n$ i.i.d. samples from the uniform distribution on $[0, 1]$, sorting them, and assigning them in order to the arriving candidates reduces the random-order to the continuous-time model.}  We present our algorithms in the continuous-time model to simplify the analysis.

\paragraph{Algorithm structure.} $\TT$ uses a variable called $\text{mode}$ that takes values from the set $\{\textsc{Consistency, High-Branch, Ordinal-Branch}\}$.  Initially, $\text{mode} = \textsc{Consistency}$. $\TT$ updates it to either \textsc{High-Branch} or \textsc{Ordinal-Branch} if it observes an error in the prediction. 

While the value of $\text{mode}$ is $\textsc{Consistency}$, $\TT$ accepts $\hat{\imath}_1$ when it arrives if it is best-so-far and if its predicted comparison is $=$. There are two types of errors in the prediction that the algorithm might observe.  The first corresponds to a candidate arriving with predicted comparison $\succ$, which indicates that there is a candidate with higher quality than the predicted quality of $\hat{\imath}_1$.  In this case, $\text{mode}$ is updated to $\textsc{High-Branch}$, regardless of its current mode, and $\TT$ accepts the first best-so-far candidate that arrives after $\tau_H(j)$, where $j$ is the number of candidates with comparison $\succ$ observed by that time. The second corresponds to an inconsistency with the predicted top-two information while $\TT$ is still in \textsc{Consistency} mode. This occurs when $\hat{\imath}_1$ arrives and is either not the best-so-far or does not have comparison $=$, when $\hat{\imath}_2$ arrives (before $\hat{\imath}_1$) and is not the best-so-far, or when a candidate other than $\hat{\imath}_1$ and $\hat{\imath}_2$ is best-so-far after $\hat{\imath}_2$ has arrived. In these cases, $\text{mode}$ is updated to \textsc{Ordinal-Branch} and $\TT$ accepts the first best-so-far candidate arriving at or after $\tau_O$, with an earlier threshold $\tau_{\gamma}$ for candidate $\hat{\imath}_2$. By handling the two types of prediction error differently, $\TT$ balances the risk of accepting a suboptimal best-so-far candidate early on and the risk of waiting too long and rejecting the best candidate.

We define $\tau_H: [n] \rightarrow [0, 1]$, where $\tau_H(j)$ is the threshold used in the \textsc{High-Branch} when the $j$th candidate with comparison $\succ$ arrives. Its values for $j \leq 14$ are given in
\Cref{tab: high-thresholds}; for all $j \geq 15$, we set
$\tau_H(j) = 1/4$.

\begin{table}[H]
\centering\small
\caption{\textsc{High-Branch} thresholds $\tau_H(j)$ for $\TT$
for $1 \leq j \leq 14$.}
\label{tab: high-thresholds}
\begin{tabular}{rrrr}
\toprule
$j$ & $\tau_H(j)$ & $j$ & $\tau_H(j)$\\
\midrule
1 & .21759801 & 8  & .21290227\\
2 & .22283098 & 9  & .20089357\\
3 & .16962946 & 10 & .15284718\\
4 & .23107101 & 11 & .15611480\\
5 & .19195329 & 12 & .17143672\\
6 & .16999554 & 13 & .19171331\\
7 & .18886903 & 14 & .21432903\\
\bottomrule
\end{tabular}
\end{table}

\begin{algorithm}[H]
\caption{\textsc{TopTwo}}
\label{alg: newtoptwo}
\begin{algorithmic}[1]
\Statex \hspace*{-\algorithmicindent} \textbf{Offline Input Used}: Predicted top-two best candidates $\hat{\imath}_1$, $\hat{\imath}_2$
\Statex \hspace*{-\algorithmicindent} \textbf{Online Input Used}: Relative ranks and predicted comparison $\hat{q}(\cdot, 1)$

\State $\tau_{H}$ defined above, $\tau_O \gets \frac{1}{2}$, $\tau_{\gamma} \gets \frac{1}{4}$, $j \gets 0$

\State mode $\gets$ \textsc{Consistency}

\For{$t \in [0,1]$}
    \If{a candidate $i$ arrives at time $t = t(i)$}
        \If{$\hat{q}(i, 1)$ is $\succ$}
            \State mode $\gets$ \textsc{High-Branch}
            \State $j \gets j + 1$
        \EndIf
        \If{mode $=$ \textsc{High-Branch} and $i$ is best-so-far}
            \If{$t \geq \tau_H(j)$}
                \State Accept $i$        
            \EndIf
        \ElsIf{mode $=$ \textsc{Consistency}}
            \If{$i = \hat{\imath}_1$}
                \If{$i$ is best-so-far and $\hat{q}(i, 1)$ is $=$}
                    \State Accept $i$
                \Else
                    \State mode $\gets$ \textsc{Ordinal-Branch}
                \EndIf
            \ElsIf{$i = \hat{\imath}_2$}
                \If{$i$ is not best-so-far}
                    \State mode $\gets$ \textsc{Ordinal-Branch}
                \EndIf
            \ElsIf{$i$ is best-so-far and $\hat{\imath}_2$ arrived before $t$}
                \State mode $\gets$ \textsc{Ordinal-Branch}
            \EndIf
        \EndIf
        \If{mode $=$ \textsc{Ordinal-Branch} and $i$ is best-so-far}
            \If{$t \geq \tau_O$}
                \State Accept $i$
            \ElsIf{$i = \hat{\imath}_2$ and $t \geq \tau_\gamma$}  
                \State Accept $i$
            \EndIf
        \EndIf
    \EndIf
\EndFor
\end{algorithmic}
\end{algorithm}

\subsection{Analysis of the Algorithm}
\label{subsec: instance predictions analysis} 

The following lemma proves the robustness guarantee used in the positive part of \Cref{thm:instance-prediction-summary}.

\begin{lemma}\label{thm: main-robustness-IPM}
For all $n \geq 3$, $\TT$ is $1$-consistent and $0.306$-robust in the ordinal-top$n$-instance model.
\end{lemma}

The proof of $1$-consistency is immediate: when the prediction is correct, $\TT$ remains in \textsc{Consistency} mode until it accepts $\hat{\imath}_1 = r(1)$. To prove robustness, fix an instance consisting of a ranking $r$ and prediction $p = (\hat{\imath}_1, \dots, \hat{\imath}_n, \hat{q}) \in \P(r)$. We denote by $\TT(t, p, r)$ the candidate that is accepted by $\TT$. Let $\M(r, p) := \{i \in [n]: \hat{q}(i, 1) \text{ is } \succ \}$ denote the set of candidates in this instance that arrive with a $\succ$ comparison; we abuse notation and abbreviate this set by $\M$ when the instance is understood. We analyze the following two cases, which exhaust all possible predictions. In each case, we give an overview of the approach here and defer the specific proofs to \Cref{subsec: omitted proofs from instance predictions analysis}.

\paragraph{Case 1 (\Cref{lem: no-high-candidate-robustness}): $\M = \emptyset$.} Since $\M = \emptyset$, $\TT$ never enters \textsc{High-Branch}. We analyze its behavior under \textsc{Consistency} and \textsc{Ordinal-Branch} by considering the four exhaustive cases according to the true ranks of the two predicted candidates under $\M = \emptyset$: (i) $\hat{\imath}_1 = r(1)$, (ii) $\hat{\imath}_2 = r(1)$, (iii) $1 < r^{-1}(\hat{\imath}_1) < r^{-1}(\hat{\imath}_2)$, (iv) $1 < r^{-1}(\hat{\imath}_2) < r^{-1}(\hat{\imath}_1)$ (\Cref{predicted-1-best}, \Cref{predicted-2-best}, \Cref{neither-predicted-best-1}, and \Cref{neither-predicted-best-2}, respectively) and bound the probability $\TT$ accepts $r(1)$ in each case.

\begin{restatable}{lemma}{NoHighCandidateRobustness}\label{lem: no-high-candidate-robustness}
For all $r$, $p \in \P(r)$ such that $\M = \emptyset$, $\Pr\left[ \TT(t, p, r) = r(1) \right] \geq \frac{59}{192} > 0.306$.
\end{restatable}

\paragraph{Case 2 (\Cref{lem: high-candidate-robustness}): $\M \neq \emptyset$.} By definition of the predicted comparisons, every candidate in $\M$ is better than every candidate not in $\M$. This implies that both $r(1) \in \M$ and that after the first candidate from $\M$ arrives, no candidate outside $\M$ can be accepted, since it cannot be best-so-far. 

Thus, for TopTwo to select $r(1)$, it must accept no candidate before the first arrival from $\M$ and then select $r(1)$ in \textsc{High-Branch}. In \Cref{lem: pre-high-candidate-survival}, we first bound the probability $\TT$ accepts an early candidate. We then analyze $\TT$'s selection made in \textsc{High-Branch} by lower bounding the probability of selecting $r(1)$ by a term that depends only on the number of high candidates $|\M|$ in an instance and the chosen thresholds $\tau_H$ of $\TT$. \Cref{S-term-bound} proves the required bound through separate arguments for when $|\M|$ is large (\Cref{many-high-candidate-helper}) and small (\Cref{low-high-candidate-helper}). 

\begin{restatable}{lemma}{HighCandidateRobustness}\label{lem: high-candidate-robustness}
For all $n \geq 3$, $r$, and $p \in \P(r)$ such that $\M \neq \emptyset$, $\Pr\left[ \TT(t, p, r) = r(1) \right] \geq 0.306$.
\end{restatable}

\begin{proof}[Proof of \Cref{thm: main-robustness-IPM}]
When the predictions are correct, i.e. $p = \rho(r, \pi)$, $\TT$ remains in \textsc{Consistency} until it accepts $\hat{\imath}_1 = r(1)$, and so it is $1$-consistent. For the robustness, \Cref{lem: no-high-candidate-robustness} and \Cref{lem: high-candidate-robustness} show that $\TT$ is $0.306$-robust.
\end{proof}

\subsection{Impossibility for Ordinal-top\texorpdfstring{$n$}{n}-instance model.}
\label{subsec: instance predictions impossibility}

The following lemma gives the ordinal upper bound used in the impossibility part of \Cref{thm:instance-prediction-summary}.

\begin{restatable}{lemma}{OrdinalUpperBoundIPM}\label{thm: ordinal-upper-bound-IPM}
In the ordinal-top$n$-instance model, no $1$-consistent algorithm can be $0.307$-robust.
\end{restatable}

We prove \Cref{thm: ordinal-upper-bound-IPM} by upper-bounding the robustness of perfectly consistent algorithms on a family of hard instances. We first outline the construction and explain what makes these instances hard. We then sketch the main proof ideas when restricting to this family. The full details are given in \Cref{subsec: omitted proofs from instance predictions impossibility}.

\paragraph{Family of hard instances.} All hard instances have the same predicted order. For each $k \in \{0, \dots, 25\}$, we choose a uniformly random set of $k$ high candidates whose true qualities exceed every predicted quality. Their true relative order is uniformly random, and all other candidates match their predicted qualities. Perfect consistency forces the algorithm to accept the predicted best candidate if it arrives while the observed history is still compatible with a correct prediction. Our hard instances exploit this: a prediction error is revealed only when the first high candidate arrives.

\begin{proof}[Proof Sketch for \cref{thm: ordinal-upper-bound-IPM}]
We specialize the general history LP from \cref{sec:LP} to this family of hard instances, obtaining the compact LP in \cref{tab:instance-primal-dual}. This LP groups histories into states, which capture the arrival of a best-so-far high candidate by its arrival position and the number of earlier high arrivals.

In \cref{lem:history-lp-specialization}, we show that averaging the acceptance probabilities within each state maps any feasible solution of the general LP at consistency $1$ to a feasible solution of the compact LP with the same robustness
objective. This implies that we can use the compact LP to bound the robustness of every perfectly consistent algorithm, including those that use the full observable history.

Finally, we analytically construct a dual feasible solution to the compact LP and computationally evaluate its objective, which is less than $0.307$. We apply weak duality to obtain the claimed upper bound.
\end{proof}

\subsection{Extending our upper bound to the cardinal instance prediction model}\label{sec:cardinal-to-ordinal-reduction}

The following lemma extends the ordinal upper bound to the cardinal model and proves the impossibility part of \Cref{thm:instance-prediction-summary}.

\begin{lemma}\label{thm: main-upper-bound-IPM}
In the cardinal instance prediction model, no $1$-consistent algorithm can be $0.307$-robust.
\end{lemma}

To prove \Cref{thm: main-upper-bound-IPM}, we require the following reduction lemma, which converts a guarantee for the cardinal instance model to one for the ordinal-top$n$-instance model.

\begin{lemma}\label{lem: reduction-cardinal-to-ordinal}
Let $\alg_c$ be a $1$-consistent, $\beta$-robust algorithm for the cardinal instance model. For every $\epsilon > 0$, there exists a $1$-consistent algorithm $\alg_o$ in the ordinal-top$n$-instance model satisfying
\[
    \Pr_{\pi, \alg_o}[\alg_o(\pi, p, r) = r(1)] \geq \beta - \epsilon
\]
for every $r$ and $p \in \P(r)$. 
\end{lemma}

This reduction has two main steps: translating the cardinal competitive ratio into a guarantee on the probability of selecting the best candidate and transferring the guarantee by simulating the cardinal algorithm from ordinal observations.

We first relate these objectives by assigning numerical values and predictions to each ordinal instance, preserving its rankings and comparisons. We choose the values sufficiently far apart so that the expected competitive ratio of the cardinal algorithm is close to its probability of selecting the best candidate. 

We then construct an ordinal simulator whose probability of selecting the best candidate is close to that of $\alg_c$ on these numerical instances. Our reduction is similar in spirit to that of \citet{balkanski2026knapsack}, which uses widely spaced order-statistics-indistinguishable (OSI) values, introduced in \citet{gravin2023online}, to simulate a cardinal algorithm online. However, the presence of predictions imposes an additional constraint on our simulation. The simulator (\cref{alg: instance prediction ordinal simulation}) must commit to a numerical prediction vector before any candidate arrives. It then assigns values online that preserve both the observed relative ranks and the comparisons with those fixed predictions, including equalities. In particular, a correct ordinal prediction must yield a correct numerical prediction for every candidate, so that we can invoke the cardinal algorithm's guarantee of $1$-consistency. The OSI property keeps the simulated inputs close in distribution to the numerical realization, which bounds the loss in robustness (\cref{lem: stored-value-total-variation,lem: cardinal-to-ordinal-sim}). 

We give further details of both steps and the full proof of \cref{lem: reduction-cardinal-to-ordinal} in \cref{subsec: omitted proofs from instance predictions cardinal impossibility}.

\begin{proof}[Proof of \Cref{thm: main-upper-bound-IPM}]
Let $\alg_c$ be a $1$-consistent, $\beta$-robust cardinal instance-prediction algorithm. By \Cref{lem: reduction-cardinal-to-ordinal}, this gives a $1$-consistent ordinal-top$n$-instance algorithm with robustness $\beta-\epsilon$ for every $\epsilon > 0$. Let $U$ be the objective value of the feasible dual solution constructed in the proof of \Cref{thm: ordinal-upper-bound-IPM}. By weak duality, $\beta-\epsilon\leq U$ for every $\epsilon>0$. Taking $\epsilon\to 0$ gives $\beta\leq U<0.307$.
\end{proof}

\subsection{Proof of Theorem~\ref{thm:instance-prediction-summary}}
\label{subsec:instance-theorem-proof}

We are now ready to prove the main result for instance predictions.

\InstancePredictionTheorem*

\begin{proof}
For $n\geq3$, by \Cref{thm: main-robustness-IPM}, $\TT$ is perfectly consistent and $0.306$-robust in the ordinal-top$n$-instance model. \Cref{lem:instancereduction} extends both guarantees to the cardinal instance-prediction model. For $n=1$, accept the only candidate. For $n=2$, accept the first candidate if its value is at least the predicted maximum, and otherwise accept the second. This rule is perfectly consistent and selects the best candidate with probability at least $1/2$ for every prediction. The impossibility part follows from \Cref{thm: main-upper-bound-IPM}.
\end{proof}

\section{Max-Value Predictions}
\label{sec: max value}

We next consider the max-value prediction model of \citet{Antoniadis_LearnedAdvice_2020} for the cardinal secretary problem, in which an algorithm receives a prediction $\hat{v} \in \mathbb{R}_{\geq 0}$ of the maximum candidate value before any candidate arrives. As in their analysis, we assume that the true candidate values $v_1, \dots, v_n$ are distinct. For each instance $v$, the correct prediction is the maximum value, $\rho(v,\pi)=\max_{i\in[n]}v_i$. 

In \cref{subsec: max value ordinal predictions}, we introduce an ordinal analogue of the max-value prediction model which retains each arriving candidate’s relative rank and whether its value is below, equal to, or above the predicted maximum. We show that any algorithm for this ordinal model can be implemented in the cardinal setting while preserving its consistency and robustness guarantees. In \cref{subsec: max value algorithm}, we give an algorithm for the max-value prediction model and analyze its consistency-robustness guarantees. In \cref{subsec: max value impossibility result}, we prove our impossibility result: we define two hard instances (\cref{subsec: max value hard instances}), reduce the cardinal problem to the ordinal version (\cref{subsec: max value reduction}), and use an LP to bound the achievable consistency-robustness guarantees on these instances (\cref{subsec: max value linear program}). In \cref{subsec:max-value-theorem-proof}, we combine the results of \cref{subsec: max value algorithm} and \cref{subsec: max value impossibility result} to prove \cref{thm: max value theorem}. Many of the proofs of the results of this section are deferred to \cref{sec: omitted proofs max value predictions}.

\subsection{Secretary with Ordinal Max-Value Predictions}
\label{subsec: max value ordinal predictions}

We first give an ordinal analogue of the max-value prediction model, which we call the ordinal max-value prediction model. In this model, a prediction is a vector $\hat c\in\{-1,0,1\}^n$, where $\hat c_i$ says whether candidate $i$ is below, equal to, or above the predicted maximum. The prediction space $\mathcal P(r)$ consists of the vectors consistent with $r$: $\hat c_i\ge\hat c_j$ whenever $i\succ_r j$, and at most one $i$ has $\hat c_i=0$. The correct prediction is $\rho(r,\pi)=\hat c$ with $\hat c_{r(1)}=0$ and $\hat c_i=-1$ for $i\neq r(1)$. At the arrival of a candidate at time $t$, the algorithm observes the identity $\pi(t)$, the relative rank of $\pi(t)$ to the previous arrivals, and the comparison $\hat c_{\pi(t)}$. This model is the max-value counterpart of the ordinal-top$n$-instance model of \cref{subsec: ordinal topn model}: there, each arriving candidate is compared with $n$ predicted values, whereas here it is compared with the single predicted maximum.

We first show that any algorithm for the ordinal max-value prediction model can be run in the cardinal max-value prediction model with the same guarantees.
\begin{restatable}{lemma}{MaxValueOrdinalToCardinal}
    \label{lem: max value ordinal to cardinal}
    Let $\alpha, \beta \in [0,1]$.
    If there is an algorithm for secretary with ordinal max-value predictions that is $\alpha$-consistent and $\beta$-robust, then there is an algorithm for secretary with max-value predictions that is $\alpha$-consistent and $\beta$-robust.
\end{restatable}

\subsection{Algorithm Description and Analysis}
\label{subsec: max value algorithm}

We now give an algorithm for max-value predictions that achieves an improved consistency-robustness tradeoff compared to the previous work of \cite{Antoniadis_LearnedAdvice_2020}. We note that for any desired robustness $\beta \in [0, 0.249]$, our algorithm achieves consistency $\beta + e^{W_0(-\beta)}$, which is asymptotically optimal. \Cref{fig: max-value-intro-tradeoff} compares our asymptotic tradeoff with that of \citet{Antoniadis_LearnedAdvice_2020}, allowing randomization with the classical secretary algorithm. The next lemma gives our main positive result of this section.

\begin{restatable}{lemma}{MaxValueFullRangeAlgorithm}
    \label{lem: max value algorithm for whole range}
    There is an algorithm for secretary with max-value predictions that is $\beta$-robust with consistency $\left( \beta + e^{W_0(-\beta)} \right)$ for $\beta \in [0, 0.249]$ and $\left( \beta + \frac{1/e - \beta}{1/e - 0.249} e^{W_0(-0.249)} \right)$ for $\beta \in (0.249, 1/e]$.
\end{restatable}

We show \cref{lem: max value algorithm for whole range} in two steps. 
First, we define an algorithm (\cref{alg: max value}) that matches the performance of the algorithm in \cref{lem: max value algorithm for whole range} for robustness $[0, 0.249]$ (\cref{lem: max value algorithm analysis}).
For the remaining range of robustness $(0.249, 1/e]$, we randomly choose between our algorithm for $\beta = 0.249$ with probability $p$ and Dynkin's classic $1/e$-threshold algorithm \cite{dynkin} with probability $1-p$.
By tuning $p$, we ensure that the algorithm is $\beta$-robust in the entire range $\beta \in [0, 1/e]$ (\cref{lem: max value alg extension}).
Both steps are shown for secretary with ordinal max-value predictions, and \cref{lem: max value ordinal to cardinal} extends their guarantees to secretary with max-value predictions.

\paragraph{Algorithm Description.} For $\beta\in[0,0.249]$, \cref{alg: max value} uses the arriving candidate's comparison $\hat c_i$ with the predicted maximum to choose a time threshold. It uses $0$ if the current candidate matches the prediction, $e^{W_0(-\beta)}$ if the current candidate is below the prediction, and $1/5$ if the current candidate is better than the prediction. It only accepts the current candidate if it is best-so-far and arrives at or after the respective threshold. We present this algorithm in the continuous-time description (first described in \cref{subsec: instance predictions algorithm}) of the ordinal max-value prediction model.

\begin{algorithm}[ht]
    \caption{Algorithm for Max-Value Prediction}
    \label{alg: max value}
    \begin{algorithmic}[1]
        \Require Robustness parameter $\beta$; comparison $\hat{c}_i$ of each candidate $i$ observed on arrival
        \For{$t \in [0,1]$}
            \If{candidate $i$ arrives at $t(i) = t$ and $i$ is best so far}
                \If{$\hat{c}_i = 0$}
                    \State Accept $i$
                \ElsIf{$\hat{c}_i = -1$ and $t \ge e^{W_0(-\beta)}$}
                    \State Accept $i$
                \ElsIf{$\hat{c}_i = 1$ and $t \ge 1/5$}
                    \State Accept $i$
                \EndIf
            \EndIf
        \EndFor
    \end{algorithmic}
\end{algorithm}

For $\beta\in(0.249,1/e]$, before any arrival we choose between two rules. With probability $(1/e-\beta)/(1/e-0.249)$ we run \cref{alg: max value} at $\beta=0.249$. Otherwise we use the classical $1/e$-threshold algorithm \citep{dynkin}.

\paragraph{Algorithm Analysis.} We start by analyzing the robustness and consistency achieved by \cref{alg: max value} for $\beta \in [0, 0.249]$.
\begin{restatable}{lemma}{MaxValueAlgorithmAnalysis}
    \label{lem: max value algorithm analysis}
    \cref{alg: max value} is $\beta$-robust and $(\beta + e^{W_0(- \beta)})$-consistent for secretary with ordinal max-value predictions for all $\beta \in [0, 0.249]$.
\end{restatable}
We prove the consistency guarantee in \Cref{lem: max value algorithm consistency} and the robustness guarantee in \Cref{lem: max value algorithm robustness}, which covers three cases according to whether the prediction of the best candidate is too high, correct, or too low.

Next, we extend \cref{alg: max value} to the whole range of robustness $\beta \in [0, 1/e]$ by randomizing between \cref{alg: max value} and the $1/e$-threshold algorithm of \cite{dynkin}.

\begin{restatable}{lemma}{MaxValueAlgorithmExtension}
    \label{lem: max value alg extension}
    Let $\beta^* \in [0, 1/e]$ be a constant and $f$ be a nonnegative function. 
    Let $\alg$ be an algorithm for secretary with ordinal max-value predictions that is $\beta$-robust and $f(\beta)$-consistent for all $\beta \in [0, \beta^*]$.
    Then there is an algorithm $\alg'$ for secretary with ordinal max-value predictions that is $\beta$-robust for all $\beta \in [0, 1/e]$, with consistency $f(\beta)$ for $\beta \in [0, \beta^*]$ and $\frac{1/e - \beta}{1/e - \beta^*} \cdot f(\beta^*) + \frac{\beta - \beta^*}{1/e - \beta^*} \cdot \frac{1}{e}$ for $\beta \in (\beta^*, 1/e]$.
\end{restatable}

We are now ready to prove \cref{lem: max value algorithm for whole range}.
\begin{proof}[Proof of \cref{lem: max value algorithm for whole range}]
    Let $\beta^* = 0.249$ and $f(\beta) = \beta + e^{W_0(-\beta)}$.
    By \cref{lem: max value algorithm analysis}, \cref{alg: max value} is $\beta$-robust and $f(\beta)$-consistent for secretary with ordinal max-value predictions for all $\beta \in [0, \beta^*]$.
    So by \cref{lem: max value alg extension}, there is an algorithm for secretary with ordinal max-value predictions that is $\beta$-robust for all $\beta \in [0, 1/e]$, with consistency $f(\beta)$ for $\beta \in [0, \beta^*]$, which is the consistency of the statement, and, for $\beta \in (\beta^*, 1/e]$,
    \begin{align*}
        \frac{1/e - \beta}{1/e - \beta^*} \cdot f(\beta^*) + \frac{\beta - \beta^*}{1/e - \beta^*} \cdot \frac{1}{e}
        &= \frac{(1/e - \beta)\beta^* + (\beta - \beta^*)/e}{1/e - \beta^*} + \frac{1/e - \beta}{1/e - \beta^*} e^{W_0(-\beta^*)} \\
        &= \beta + \frac{1/e - \beta}{1/e - 0.249} e^{W_0(-0.249)},
    \end{align*}
    where the first line uses $f(\beta^*) = \beta^* + e^{W_0(-\beta^*)}$ and puts the remaining two terms over a common denominator,
    and the second line is because $(1/e - \beta)\beta^* + (\beta - \beta^*)/e = \beta(1/e - \beta^*)$ and $\beta^* = 0.249$.
    The statement then follows by applying \cref{lem: max value ordinal to cardinal} for each $\beta \in [0, 1/e]$.
\end{proof}

\subsection{Impossibility Result}
\label{subsec: max value impossibility result}

We now show an impossibility result for the consistency-robustness tradeoff secretary with max-value predictions.
\begin{restatable}{lemma}{MaxValueImpossibility}
\label{lem: max value impossibility result}
    For all $\beta \in \left( 0, \frac{1}{e} - \frac{1}{\sqrt{n}} \right)$, any $\beta$-robust algorithm for secretary with max-value predictions is at most $\left( \beta + e^{W_0(-\beta)} + \frac{6}{\sqrt{n}} \right)$-consistent.
\end{restatable}
To prove \cref{lem: max value impossibility result}, we first show that we can, without loss, restrict our attention to anonymous algorithms. An algorithm is anonymous if its decisions do not depend on the candidates' identities, i.e., relabeling the candidates does not change the algorithm’s decisions (a formal definition is provided in Definition~\ref{def:anonymous} in~\cref{sec:appAnonymous}). The following lemma shows that random relabeling yields an anonymous cardinal algorithm with the same consistency and robustness guarantees.

\begin{restatable}{lemma}{MaxValueAnonymous}
\label{lem: max value anonymous algorithms}
    For any algorithm $\alg$ that is $\beta$-robust and $\alpha$-consistent for secretary with max-value predictions, there is an anonymous algorithm $\alg'$ that is $\beta$-robust and $\alpha$-consistent.
\end{restatable} 

After reducing to anonymous algorithms, we construct two hard instances with the same prediction in \cref{subsec: max value hard instances}; these instances illustrate the tradeoff an algorithm must make to balance its consistency and robustness. We will upper-bound consistency on the second instance subject to a robustness requirement on the first. To do so, we return to the ordinal max-value prediction model, which we introduced in \cref{subsec: max value ordinal predictions}. The reduction in \cref{lem: max value reduction} shows that this specialization has vanishing loss. Finally, in \cref{subsec: max value linear program}, we use a linear program to prove the ordinal upper bound in \cref{lem: max value ordinal upper bound}. The proof of \cref{lem: max value impossibility result} is given in \cref{subsec: max value impossibility proof}.

\subsubsection{Hard Instances}
\label{subsec: max value hard instances}

We now give our two hard instances. By the above reduction, we can label the candidates in increasing order of value in both hard instances; our ordinal analysis will focus on the relative ranks and comparisons revealed at each arrival.

\paragraph{Hard instances.} Let $V=\{v_1 < \dots < v_{n+1}\}$ be a set of nonnegative values. Both instances use $v_{n+1}$ as the predicted maximum and assign value $v_i$ to candidate $i$ for each $i\in[n-1]$. The best candidate, $n$, has value $v_n$ in Instance $1$ and $v_{n+1}$ in Instance $2$. Thus, the prediction overestimates the maximum in Instance $1$ and is correct in Instance $2$.
Both instances have the same ranking $r$, and their induced ordinal predictions $\hat c^1$ and $\hat c^2$ differ only at the best candidate, whose comparison is $-1$ in Instance $1$ and $0$ in Instance $2$ (all other candidates have comparison $-1$).

Under the same arrival order, the algorithm sees identical ordinal histories until the best candidate arrives. Accepting a candidate earlier to obtain robustness in Instance $1$ can therefore prevent it from selecting the best candidate in Instance $2$. The full construction is given in \cref{subsec: max value hard instances appendix}.

\subsubsection{Reduction to Secretary with Ordinal Max-Value Predictions}
\label{subsec: max value reduction}

We proceed to show that for the hard instances defined in \cref{subsec: max value hard instances}, we can reduce to secretary with ordinal max-value predictions. 
Specifically, the highest consistency that can be achieved by $\beta$-robust algorithms for secretary with max-value predictions is at most $\frac{2}{n}$ larger than the highest consistency that can be achieved by algorithms for secretary with ordinal max-value predictions that are $\left(\beta - \frac{2}{n}\right)$-robust in the hard instances. We write $\ord(\pi, \hat{c}, r)$ for the candidate accepted by $\ord$ ($\emptyset$ if none), and $\alg(\pi, \hat{v}, v)$ for the candidate accepted by an algorithm $\alg$ for secretary with max-value predictions.

\begin{restatable}{lemma}{MaxValueReduction}
\label{lem: max value reduction}
    Let $\alg$ be an anonymous $\beta$-robust algorithm for secretary with max-value predictions.
    There exists an anonymous algorithm $\ord$ for secretary with ordinal max-value predictions such that:
    \begin{enumerate}
        \item $\Pr\left[ \ord(\pi, \hat{c}^1, r) = r(1) \right] \geq \beta - \frac{2}{n}$,
        \item $\inf_V \E\big[\Gamma(\textsc{Alg},\pi,v_{n+1},V\setminus\{v_n\})\big]\le\Pr\big[\textsc{Ord}(\pi,\hat c^2,r)=r(1)\big]+\frac{2}{n}$.
    \end{enumerate}
\end{restatable}

The reduction has two steps. First, we choose widely spaced candidate values so that the expected cardinal ratio is at most the probability of selecting the best candidate plus $1/n$ (\cref{lem: max value ordinal objective}). Then we use an order-statistics-indistinguishable distribution (introduced by \citet{gravin2023online}) to simulate the cardinal algorithm from ordinal observations, losing at most another $1/n$ in success probability (\cref{lem: max value reduction to ordinal algorithms}). The construction and proof are in \cref{subsec: max value cardinal reduction appendix}.

\subsubsection{Upper Bound via Linear Programming}
\label{subsec: max value linear program}

We now focus on the consistency/robustness tradeoff of algorithms for secretary with ordinal max-value predictions.
Specifically, we upper bound the consistency of any algorithm that is $\left( \beta - \frac{2}{n} \right)$-robust on the hard instances.
The $\frac{2}{n}$ term is the loss of robustness of the algorithm due to the reduction in \cref{lem: max value reduction}, compared to a $\beta$-robust algorithm for secretary with max-value predictions.
\begin{lemma}
\label{lem: max value ordinal upper bound}
    For $\beta \in \left( 0, \frac{1}{e} - \frac{1}{\sqrt{n}} \right)$,
    any anonymous algorithm for secretary with ordinal max-value predictions that is $\left( \beta - \frac{2}{n} \right)$-robust on the hard instances is at most $\left(\beta + e^{W_0(-\beta)} + \frac{4}{\sqrt{n}} \right)$-consistent.
\end{lemma}

\begin{proof}[Proof Sketch of \Cref{lem: max value ordinal upper bound}]
We first define a linear program (Primal LP of \cref{tab:max-value-primal-dual}) whose optimal objective value upper-bounds the consistency of any anonymous algorithm for secretary with ordinal max-value predictions that is $\left( \beta - \frac{2}{n} \right)$-robust. We view this LP as a specialization of the framework in \cref{sec:LP} to the two hard instances, with a swap of the roles of consistency and robustness in the objective and constraint, respectively.

In \Cref{lem: max value algorithm feasible}, we show that every anonymous algorithm meeting the robustness requirement induces a feasible primal solution whose objective equals its success probability in Instance $2$. The primal optimum thus upper-bounds consistency. In \Cref{lem: max value dual feasible objective}, we construct a feasible dual solution whose value gives the claimed bound by weak duality. The LP and full proof are given in \cref{subsec: max value linear program appendix}.
\end{proof}

\subsubsection{Putting Everything Together}
\label{subsec: max value impossibility proof}

\begin{proof}[Proof of \cref{lem: max value impossibility result}]
Let $\alg$ be a $\beta$-robust and $\alpha$-consistent algorithm for
max-value predictions. By \cref{lem: max value anonymous algorithms},
there is an anonymous algorithm $\alg'$ with the same guarantees.
Let $\ord$ be the anonymous ordinal algorithm obtained by applying
\cref{lem: max value reduction} to $\alg'$. The first part of
\cref{lem: max value reduction} gives 
\begin{equation}
    \label{eq:max-value-ordinal-robustness}
    \Pr\bigl[\ord(\pi,\hat c^1,r)=r(1)\bigr]
    \geq \beta-\frac{2}{n}.
\end{equation}

We now bound consistency using Instance $2$:
\begin{align*}
    \alpha
    &\leq \inf_V \mathbb E_\pi
        \bigl[\Gamma(\alg',\pi,v_{n+1},V\setminus\{v_n\})\bigr]\\
    &\leq \Pr\bigl[\ord(\pi,\hat c^2,r)=r(1)\bigr]+\frac{2}{n}\\
    &\leq \beta+e^{W_0(-\beta)}+\frac{4}{\sqrt n}+\frac{2}{n}\\
    &\leq \beta+e^{W_0(-\beta)}+\frac{6}{\sqrt n}.
\end{align*}
The first line follows from the $\alpha$-consistency of $\alg'$ and the fact that $v_{n+1}$ is the correct prediction for $V\setminus\{v_n\}$ for every $V$. The second line follows from the second part of \cref{lem: max value reduction}. The third line applies \cref{lem: max value ordinal upper bound}, whose robustness hypothesis is satisfied by \Cref{eq:max-value-ordinal-robustness}. The final line follows by upper bounding $\frac{1}{n} \leq \frac{1}{\sqrt{n}}$.
\end{proof}

\subsection{Proof of Theorem~\ref{thm: max value theorem}}
\label{subsec:max-value-theorem-proof}

We are now ready to prove the main result for max-value predictions.

\MaxValueTheorem*
\begin{proof}
    The algorithmic guarantees follow from \cref{lem: max value algorithm for whole range}, including the endpoints $\beta=0$, $\beta=0.249$, and $\beta=1/e$.
    For the impossibility guarantee, fix $\beta\in(0,1/e)$. For all sufficiently large $n$, we have $\beta<1/e-1/\sqrt n$, so \cref{lem: max value impossibility result} bounds the consistency of every $\beta$-robust algorithm by
    $\beta+e^{W_0(-\beta)}+6/\sqrt n$.
    Since $6/\sqrt n=o(1)$ as $n\to\infty$, this proves the asymptotic impossibility clause and completes the proof.
\end{proof}
\section{Position Predictions}
\label{sec: position predictions}

Our final model is the position-prediction model introduced by~\citet{Nourmohammadi_ValueOblivious_2026}. This is a variant of the ordinal secretary problem (so an instance is a ranking $r$ of the candidates) which receives at time $t=0$ a prediction $\hat{t}\in [n]$ regarding the ``time'' (or, relative order) of the optimal candidate's arrival. The prediction space is thus $\mathcal{P} = [n]$ and the correct prediction for a ranking $r$ and arrival order $\pi$ is the arrival time $\rho(r, \pi) = \pi^{-1}(r(1))$ of the best candidate. The instantiation of our general LP for this model is provided in \cref{sec:instantiation}.

\citet{Nourmohammadi_ValueOblivious_2026} give optimal policies within the class of wait-and-accept (i.e. threshold) policies. Although threshold policies have proven to be optimal in a wide variety of optimal stopping problems, after solving our LP for small values of $n$, we observed that the induced solutions did not correspond to a distribution over threshold policies. Based on the observed structure and extrapolating for larger values of $n$, we converged to the \textsc{PosPred} algorithm (\cref{subsec: position predictions algorithm}), which goes beyond threshold algorithms and strictly improves their guarantees (\cref{sec: position predictions analysis}). In fact, using our LP framework, we prove that \textsc{PosPred} achieves the optimal consistency--robustness tradeoff among all policies for every finite $n \geq 3$ (\cref{subsec: position predictions optimality}). \Cref{fig: position-prediction-tradeoff2} compares the asymptotic tradeoff achieved by \textsc{PosPred} with that of R-WNA-$\psi$, the randomized wait-and-accept algorithm of \citet{Nourmohammadi_ValueOblivious_2026}. We combine these results in \cref{subsec:position-theorem-proof} to prove \cref{thm:position-prediction-summary}. We defer our full proofs to \cref{sec: omitted proofs position predictions}.

\subsection{The \textnormal{\textsc{PosPred}} Algorithm}\label{subsec: position predictions algorithm}

Before we define how \textsc{PosPred} works, we need to introduce some notation from the original secretary problem (without predictions).

\begin{definition}
In the secretary problem with $n \geq 3$ candidates, let $q_n(\tau)$ be the probability that the threshold policy that rejects the first $\tau$ candidates and accepts the next best-so-far candidate succeeds. Let $\tau_n^{\star}$ be the largest threshold maximizing $q_n(\tau)$, and let $q_n^{\star}$ be the optimal success probability, i.e.,: 
\[
    \tau_n^{\star} \in \arg\max_{\tau \in [n - 1]} q_n(\tau) \qquad \text{and} \qquad q_n^{\star} := q_n(\tau_n^{\star}).
\]
As $n\to \infty$, the threshold $\tau_n^*$ is such that $\tau_n^{\star}/n$ converges to $1/e$ and the success probability $q_n^*$ converges to $1/e$.
\end{definition}

The \textsc{PosPred} algorithm (Algorithm~\ref{alg:PosPred}) takes as input the number of agents, $n$, a position prediction $\hat{t}$, and a target robustness $\beta$ and it achieves the optimal consistency $\alpha$ that is achievable by any $\beta$-robust algorithm. This algorithm partitions time into three intervals: $[1, \tau_n^*], [\tau_n^*+1, \tau_\beta+1]$, and $[\tau_\beta+2, n]$, and its selection depends on which of these intervals the prediction $\hat{t}$ belongs to. If it is in the second or third, the algorithm is a distribution over threshold policies. However, if it is in the first interval, then it behaves differently: it sets a threshold at $\tau_n^*$, but if the candidate at $\hat{t}\leq \tau_n^*$ is best-so-far, the algorithm accepts them with some probability.

\begin{algorithm}\caption{$\textsc{PosPred}$ algorithm for position predictions}
\label{alg:PosPred}
\begin{algorithmic}[1]
\Statex \hspace*{-\algorithmicindent} \textbf{Offline Input}: Number of candidates $n\geq 3$, position prediction $\hat t\in[n]$, and target robustness $\beta\in[0,q_n^\star]$
    \State $\tau_{\beta} \gets \max\left\{ \tau \in \{\tau_n^{\star}, \dots, n-1\}: \beta \leq q_n(\tau) \right\}$ 
    \For{$t=1,\ldots,n$}
        \If{$\pi(t)$ is best-so-far}
        \If{$\hat{t} \leq \tau_n^{\star}$} \Comment{$\hat t \in \{1, \dots, \tau_n^{\star}$\}}
            \If{$t = \hat{t}$}
                \State Accept $\pi(t)$ with probability $\min\left\{1,\,\frac{q^{\star}_n - \beta}{q^{\star}_n / \hat t - 1/n}\right\}$\label{line:pospred-early-accept}
            \ElsIf{$t > \tau_n^{\star}$}
                \State Accept $\pi(t)$
            \EndIf
        \ElsIf{$\hat{t} \leq \tau_{\beta} + 1$} \Comment{$\hat t \in \{\tau_n^{\star} + 1, \dots, \tau_{\beta} + 1$\}}
            \If{$t \geq \hat{t}$}
                \State Accept $\pi(t)$
            \EndIf 
        \Else \Comment{$\hat t \in \{\tau_{\beta} + 2, \dots, n\}$}
            \If{$t = \tau_{\beta} + 1$} 
                \State Accept $\pi(t)$ with probability $\frac{\beta-q_n(\tau_{\beta} + 1)}{q_n(\tau_{\beta})-q_n(\tau_{\beta} + 1)}$\label{line:pospred-late-accept}
            \ElsIf{$t > \tau_{\beta} + 1$}
                \State Accept $\pi(t)$
            \EndIf
        \EndIf
        \EndIf
    \EndFor
\end{algorithmic}
\end{algorithm}

\subsection{Consistency and Robustness Tradeoff of \texorpdfstring{\textnormal{\pospred}}{PosPred}}
\label{sec: position predictions analysis}

We first give the robustness guarantee of $\pospred$. 

\begin{restatable}{lemma}{ConsistencyRobustnessPosPred}
\label{lem: consistency robustness of PosPred}
    For any $n \geq 3$ and $\beta \in [0, q_n^{\star}]$,
    \textsc{PosPred} with parameter $\beta$ is $\beta$-robust.
\end{restatable}

We now prove tight upper and lower bounds on the consistency $\alpha_n(\beta)$ achieved by $\textsc{PosPred}$ given target robustness $\beta$. While we can give an exact expression for $\alpha_n(\beta)$ (\cref{lem: fixed prediction consistency for pospred}), it does not admit a closed-form expression. In the following lemmas, we provide simpler lower (\cref{thm: position predictions consistency lower bound}) and upper (\cref{thm: position predictions upper bound on consistency}) bounds. We defer the proofs of these results to \cref{subsec: upper and lower bounds for consistency}. For both bounds, the challenge lies in bounding the threshold $\tau_{\beta}$, which appears directly in the expression for $\alpha_n(\beta)$ in \cref{lem: fixed prediction consistency for pospred}. In \cref{lem: technical lemma for tau_beta}, we do so by deriving explicit lower and upper bounds using the principal branch $W_0$ of the Lambert function, which is formally defined in \cref{def: lambert function}.

\begin{restatable}{lemma}{ThmPositionRobustnessConsistency}  
\label{thm: position predictions consistency lower bound}
    For all $n \geq 3$ and $\beta \in [0, q_n^{\star}]$, $\pospred$ with $\beta$ is $\beta$-robust and $\alpha$-consistent, with
    \begin{align*}
    \alpha \geq
        \begin{cases}
            e^{W_0\left(-\beta - \frac{1}{n} \right)} + \beta - \frac{\log{n}}{n} &\text{ if } \beta \in \left[0, \frac{1}{e} - \frac{1}{\log{n}}\right] \\
            \frac{1}{e} &\text{ if } \beta \in \left(\frac{1}{e} - \frac{1}{\log{n}}, q_n^{\star}\right].
        \end{cases}
    \end{align*}
\end{restatable}

\begin{restatable}{lemma}{ThmPositionTightness}
\label{thm: position predictions upper bound on consistency}
    For all $n \geq 3$ and $\beta \in \left[0, q_n^{\star}\right]$, $\pospred$ with $\beta$ is $\beta$-robust and $\alpha$-consistent, with\
    \[\alpha \leq 
        \begin{cases}
            1 & \beta \leq \frac{1}{n} \\
            e^{W_0\left( -\beta + \frac{2}{n} \right)} + \beta  + \frac{1}{n} & \beta \in \left(\frac{1}{n}, \frac{1}{e} \right] \\
            e^{W_0\left(-\frac{1}{e} + \frac{2}{n}\right)} + \frac{1}{e} + \frac{1}{n} & \beta \in \left(\frac{1}{e}, q_n^{\star}\right) \\           
            q_n^{\star} & \beta = q_n^{\star}.
        \end{cases}    
    \]
\end{restatable}

For every fixed $\beta \in \left[0, \frac{1}{e}\right)$, the lower and upper bounds of \cref{thm: position predictions consistency lower bound} and \cref{thm: position predictions upper bound on consistency} both converge as $n \rightarrow \infty$, to $\lim_{n \rightarrow \infty} \alpha_n(\beta) = \beta + e^{W_0\left(-\beta\right)}$. The $q^{\star}_n$ consistency bound at $\beta = q^{\star}_n$ in \cref{thm: position predictions upper bound on consistency} implies that any algorithm that is at least as robust as the
optimal threshold policy for the classical secretary problem (whose success
probability converges to $1/e$) cannot be more consistent than it is robust, i.e., when the prediction is correct, it cannot achieve a competitive ratio that is strictly better than the optimal competitive ratio without predictions.

\subsection{Optimality of \texorpdfstring{\textnormal{\pospred}}{PosPred}}
\label{subsec: position predictions optimality}

The main lemma of this section is that $\pospred$ achieves the optimal robustness-consistency tradeoff among all algorithms.

\begin{restatable}{lemma}{ThmPositionOptimality}
\label{thm: optimality of pospred}
    For all $n \geq 3$ and $\beta \in [0, q_n^{\star}]$, $\pospred$ with parameter $\beta$ achieves the maximum consistency among all $\beta$-robust algorithms.
\end{restatable}

We first show that we can, without loss, restrict our attention to anonymous algorithms. 

\begin{restatable}{lemma}{LemAnonymous}
\label{lem:position-anonymous}
For every $\alpha$-consistent and $\beta$-robust algorithm in the
position-prediction model, there exists an anonymous algorithm that is
also $\alpha$-consistent and $\beta$-robust.
\end{restatable}

By \Cref{lem:position-anonymous}, restricting our attention to anonymous algorithms preserves the achievable consistency--robustness tradeoff for position predictions. Crucially, this restriction allows us to simplify the general LP framework to an LP with fewer constraints, which we call the anonymous LP (see ~\cref{sec:appAnonymous} for a more general reduction applying to other ordinal secretary models and the relabeling conditions under which it applies).

In the following analysis, we use the instantiation of the anonymous LP on the position-prediction model and its dual that is described in \cref{sec:instantiation}. We give an overview of the remaining proof of \cref{thm: optimality of pospred} below and defer the precise statements and proofs to \cref{subsec: position predictions omitted proofs from optimality}. 

\begin{proof}[Proof Sketch for \cref{thm: optimality of pospred}.]
We show in \cref{lem: consistency-robustness of pospred} that for any $\alpha \in [0,1]$ there exists $\beta(\alpha)$ such that $\pospred$ with $\beta(\alpha)$ is $\alpha$-consistent and $\beta(\alpha)$-robust. 
Then, using the LP framework, we show that among $\alpha$-consistent algorithms, the optimal robustness is $\beta(\alpha)$, matching that of $\pospred$.
Based on properties proved in \cref{lem: properties of consistency for pospred}, this implies the inverse, that among $\beta$-robust algorithms, $\pospred$ achieves the maximum consistency.

Fix $\alpha$ and let $\beta(\alpha)$ be the corresponding parameter given to $\pospred$. 
By \cref{lem:feasible-to-alg}, this induces a primal feasible solution to the LP with objective value $\beta(\alpha)$. We prove that $\pospred$ achieves the optimal robustness among $\alpha$-consistent anonymous algorithms by constructing a feasible dual solution with the objective value $\beta(\alpha)$ and applying weak duality.

The key difficulty lies in constructing this dual solution that satisfies a constraint for every prediction $\hat t$ and observable history $h\in\H(\hat t)$. To do so, we first introduce auxiliary variables $a_{t,\hat t}$ indexed only by the time $t$ and prediction $\hat t$. In \cref{lem:auxiliary dual certificate}, we show that auxiliary variables satisfying constraints indexed by $t$ and $\hat t$ can be used to construct a dual feasible solution $y_{\pi,\hat t}$ of the dual LP, and reduce the dual objective to an expression involving the auxiliary variables.

In \cref{lem: position predictions dual feasible}, we use the structure of the primal solution induced by $\pospred$ to construct auxiliary variables that satisfy the conditions of \cref{lem:auxiliary dual certificate}. The resulting dual objective matches the primal objective, so weak duality proves the optimality of $\pospred$ among anonymous algorithms.

Finally, \cref{lem:position-anonymous} extends this optimality result to all algorithms.
\end{proof}

\subsection{Proof of Theorem~\ref{thm:position-prediction-summary}}
\label{subsec:position-theorem-proof}

We are now ready to prove the main result for position predictions.

\PositionPredictionTheorem*

\begin{proof}
By \Cref{lem: consistency robustness of PosPred}, $\textsc{PosPred}$ is $\beta$-robust for every $n\geq3$ and $\beta\in[0,q_n^\star]$. Since $q_n^{\star} \geq 1/e$, this covers the desired range. By \Cref{thm: optimality of pospred}, it achieves the maximum consistency among all $\beta$-robust algorithms. For $n=1,2$, define $\textsc{PosPred}$ to select the candidate at the predicted position; this rule is perfectly consistent and $1/n$-robust, so it achieves the optimal consistency for every $\beta\in[0, 1/e]$, since $1/n > 1/e$. This proves the finite-$n$ claim. 

For every fixed $\beta\in[0,1/e)$, the lower and upper bounds in \Cref{thm: position predictions consistency lower bound,thm: position predictions upper bound on consistency} converge to $\beta+e^{W_0(-\beta)}$ as $n\to\infty$; at $\beta=0$, the upper bound is $1$, which is the same limit. The limiting value is strictly greater than $2/e$ for $\beta<1/e$. This proves the asymptotic claim.
\end{proof}

\section*{AI Disclosure}

The unifying LP framework, the optimal consistency--robustness tradeoff for position predictions, and an algorithm achieving $1$-consistency and $(1 + e^{-2})/4 \approx 0.284$-robustness for instance predictions were developed by the authors without AI assistance in their discovery, all prior to June 2026.

AI (mostly GPT Astra) was used to assist in discovering improvements and new results, including the improved robustness guarantee and near-matching impossibility bound for instance predictions, as well as the optimal tradeoff for max-value predictions. For max-value predictions, before it was given access to the authors' framework and original results, AI achieved an improved but suboptimal tradeoff. 
After being provided with this framework and results, AI derived the optimal tradeoff, significantly improving its initial result.

AI (GPT Astra and Claude Opus) was also used to assist with verifying and editing arguments, and coding linear programs. The authors independently verified all results and proofs, including the AI-assisted contributions, which they rewrote substantially, and take full responsibility for the submission. 
\newpage 

\bibliographystyle{plainnat}
\bibliography{biblio}

\appendix

\newpage

\section{Omitted Proofs and Definitions from \texorpdfstring{\cref{sec:LP}}{Section \getrefnumber{sec:LP}}}
\label{sec:appLP}

\subsection{The Analysis of the General LP}

\FrameworkFeasibleToAlg*

The proof follows immediately from the next two lemmas that show the two parts of Lemma~\ref{lem:feasible-to-alg} separately.

\begin{lemma}
For any prediction model $\mathcal P$ and $\alpha \in [0,1]$, if $(\x, \beta)$ is a feasible solution to $LP(\P,  \alpha)$, it induces an algorithm that is $\alpha$-consistent and $\beta$-robust for prediction model $\mathcal P$. 
\end{lemma}
\begin{proof}
Define $\textsc{Alg}(\x)$ so that when history $h$ is observed and the algorithm is still active, $\textsc{Alg}(\x)$ selects the candidate with probability 
\begin{equation}\label{eq:alg-selection}
    \Pr_{\textsc{Alg}(\x)}[A_{h} \mid R_{h_{t'}} \text{ for all } t' < t(h)] = \frac{x_h}{1-\sum\limits_{t' < t(h)}  x_{h_{t'}}} \tag{1}
\end{equation}
when the denominator is positive and zero otherwise. This is well-defined as a probability: the feasibility constraint combined with nonnegativity of the $x$ variables gives $0 \leq x_h \leq 1 - \sum_{t' < t(h)} x_{h_{t'}}$. 

We claim that for every history $h$, 
\begin{equation}\label{eq:feasible-to-alg}
    \Pr_{\textsc{Alg}(\x)}[A_{h} \text{ and } R_{h_{t'}} \text{ for all } t' < t(h)] = x_h. \tag{2}
\end{equation}
We now prove \Cref{eq:feasible-to-alg} by induction on $t(h)$. First, if $t(h) = 1$, then $\textsc{Alg}(\x)$ accepts the candidate with probability $x_h$, so \Cref{eq:feasible-to-alg}
holds. Now, suppose that \Cref{eq:feasible-to-alg} holds for all histories $h_{t'}$ satisfying $t' < t(h)$. We have
\begin{align*}
    \Pr_{\textsc{Alg}(\x)}[R_{h_{t'}} \text{ for all } t' < t(h)] 
    &= 1 - \sum_{t' < t(h)} \Pr_{\textsc{Alg}(\x)}[A_{h_{t'}} \text{ and } R_{h_{t''}} \text{ for all } t'' < t'] \\
    &= 1 - \sum_{t' < t(h)} x_{h_{t'}}
\end{align*}
where the first line follows as accepting along the different prefix histories are mutually disjoint events and the second line follows from the inductive hypothesis. 

If the above quantity is zero, feasibility gives $x_h = 0$ and a realization probability of $0$, matching \Cref{eq:feasible-to-alg}. Otherwise, it follows that 
\begin{align*}
     \Pr_{\textsc{Alg}(\x)}[A_{h} \text{ and } R_{h_{t'}} \text{ for all } t' < t(h)] 
     &= \Pr_{\textsc{Alg}(\x)}[A_{h} \mid R_{h_{t'}} \text{ for all } t' < t(h)] \Pr_{\textsc{Alg}(\x)}[R_{h_{t'}} \text{ for all } t' < t(h)]  \\
     &= \frac{x_h}{1-\sum\limits_{t' < t(h)}  x_{h_{t'}}} \cdot \left(1 - \sum_{t' < t(h)} x_{h_{t'}}\right) \\
     &= x_h
\end{align*}
where the second line follows from substituting the results from \Cref{eq:alg-selection} and the inductive hypothesis. Thus, by induction, \Cref{eq:feasible-to-alg} holds.

We now prove the performance guarantees of \textsc{Alg}$(\x)$. For a fixed ranking $r$, the correct prediction under arrival order $\pi$ is $\rho(r, \pi)$. It follows that
\begin{align*}
    \Pr_{\pi, \textsc{Alg}(\x)}[\textsc{Alg}(\x) \text{ selects $r(1)$ under $\rho(r, \pi)$} \mid r] 
    &= \frac{1}{n!} \sum_{\pi \in \Pi} \Pr_{\textsc{Alg}(\x)}[\textsc{Alg}(\x) \text{ selects $r(1)$} \mid r, \pi, \rho(r, \pi)] \\
    &= \frac{1}{n!} \sum_{\pi \in \Pi} x_{H(r, \pi, \rho(r, \pi), \pi^{-1}(r(1)))} \\
    &\geq \alpha
\end{align*}
where the first line follows from averaging over the uniform random arrival orders $\pi \in \Pi$, the second line follows by \Cref{eq:feasible-to-alg}, the third line follows as $\x$ satisfies the consistency constraint of $LP(\P, \alpha)$. 

Similarly, for every fixed ranking $r$ and prediction $p$, 
\begin{align*}
    \Pr_{\pi, \textsc{Alg}(\x)}[\textsc{Alg}(\x) \text{ selects $r(1)$} \mid r, p] 
    &= \frac{1}{n!} \sum_{\pi \in \Pi} \Pr_{\textsc{Alg}(\x)}[\textsc{Alg}(\x) \text{ selects $r(1)$} \mid r, \pi, p] \\
    &= \frac{1}{n!} \sum_{\pi \in \Pi} x_{H(r, \pi, p, \pi^{-1}(r(1)))} \\
    &\geq \beta
\end{align*}
where the first line follows from averaging over the uniform random arrival orders $\pi \in \Pi$, the second line follows by \Cref{eq:feasible-to-alg}, the third line follows as $(\x, \beta)$ satisfies the robustness constraint of $LP(\P, \alpha)$. 

Thus, $\textsc{Alg}(\x)$ is $\alpha$-consistent and $\beta$-robust for prediction model $\mathcal P$.
\end{proof}

\begin{lemma}
For any prediction model $\mathcal P$, $\alpha, \beta \in [0,1]$, and $\alpha$-consistent and $\beta$-robust algorithm for prediction model $\mathcal P$, there exists a feasible solution $(\x, \beta)$ to $LP(\P,  \alpha)$.
\end{lemma}
\begin{proof}
Let \textsc{Alg} be an $\alpha$-consistent and $\beta$-robust algorithm for prediction model $\P$. For every history $h$, define 
\begin{equation}\label{eq:alg-to-feasible}
    x_h = \Pr_{\textsc{Alg}}[A_{h} \text{ and } R_{h_{t'}} \text{ for all } t' < t(h)];
\end{equation}
this is well-defined as the history $h$ uniquely determines all observable prefixes, and an online algorithm's decisions can only depend on the observable information $h$ and its internal randomness. Clearly, $x_h \geq 0$, and for a fixed $r$, $\pi$, and $p$, feasibility is satisfied: 
\begin{align*}
\sum_{t=1}^n x_{H(r, \pi, p, t)} 
&= \sum_{t=1}^n \Pr_{\textsc{Alg}} \left[ \textsc{Alg} \text{ accepts at time $t$} \mid r, \pi, p \right] \\
&= \Pr_{\textsc{Alg}}\left[\textsc{Alg}\text{ accepts some candidate} \mid r, \pi, p \right] \\
&\leq 1.
\end{align*}
The $\alpha$-consistency and $\beta$-robustness constraints are also satisfied. For a fixed ranking $r$, a correct prediction under arrival order $\pi$ is $\rho(r, \pi)$. It follows that
\begin{align*}
    \frac{1}{n!} \sum_{\pi \in \Pi} x_{H(r, \pi, \rho(r, \pi), \pi^{-1}(r(1)))} &= \frac{1}{n!} \sum_{\pi \in \Pi} \Pr_{\textsc{Alg}}[\textsc{Alg} \text{ selects $r(1)$} \mid r, \pi, \rho(r, \pi)] \\
    &= \Pr_{\pi, \textsc{Alg}}[\textsc{Alg} \text{ selects $r(1)$ under $\rho(r, \pi)$} \mid r] \\
    &\geq \alpha
\end{align*}
where the first line follows from \Cref{eq:alg-to-feasible} and the final line follows from the $\alpha$-consistency of \textsc{Alg}. Similarly, for a fixed ranking $r$ and prediction $p$, we have
\begin{align*}
    \frac{1}{n!} \sum_{\pi \in \Pi} x_{H(r, \pi, p, \pi^{-1}(r(1)))} &= \frac{1}{n!} \sum_{\pi \in \Pi} \Pr_{\textsc{Alg}}[\textsc{Alg} \text{ selects $r(1)$} \mid r, \pi, p] \\
    &= \Pr_{\pi, \textsc{Alg}}[\textsc{Alg} \text{ selects $r(1)$} \mid r, p] \\
    &\geq \beta
\end{align*}
where the first line follows from \Cref{eq:alg-to-feasible} and the
final line follows from the $\beta$-robustness of \textsc{Alg}. Thus, $(\x, \beta)$ is a feasible solution of $LP(\P, \alpha)$. 
\end{proof}

\subsection{The Simplified LP for Anonymous Algorithms}
\label{sec:appAnonymous}

We first formally define an anonymous algorithm. To do so, we introduce the concept of a relabeling $\tau\in\Pi$. For an instance $I\in\I$, let $\tau I$ denote the instance obtained by relabeling every candidate $i$ as $\tau(i)$. In particular, if $I=v$ is a cardinal instance, then $(\tau v)_{\tau(i)}=v_i$ for every $i\in[n]$, and if $I=r$ is an ordinal instance, then $(\tau r)(k)=\tau(r(k))$ for every $k\in[n]$. Similarly, for an arrival order $\pi\in\Pi$, let $\tau\pi$ denote the relabeled arrival order, i.e., $(\tau\pi)(t)=\tau(\pi(t))$ for every $t\in[n]$. 

We assume that candidate relabeling preserves the prediction space and the correct prediction: for every relabeling $\tau\in\Pi$, $P(\tau r) = P(r)$, $\rho(\tau r, \tau \pi) = \rho(r, \pi)$. We say that an algorithm $\alg$ is anonymous if relabeling the input by any $\tau\in\Pi$ also relabels the distribution of the selected candidate by $\tau$.

\begin{definition}
\label{def:anonymous}
  An algorithm $\alg$ is \emph{anonymous} if, for every relabeling
$\tau\in\Pi$, instance $I\in\I$, arrival order $\pi\in\Pi$, and
prediction $p\in\P(I)$, $\alg(\tau\pi,p,\tau I)
    \stackrel{d}{=}
    \tau\bigl(\alg(\pi,p,I)\bigr),$ where $\stackrel{d}{=}$ denotes equality in distribution.
\end{definition}

The linear program $LP(\P, \alpha)$ in Section~\ref{sec:LP} can be simplified for anonymous algorithms. In particular, we can fix the identity ranking $r(k)=k$, which we denote by $r_{\text{id}}$, and index the LP variables by observable histories up to relabeling: this simplifies the notation from $H(r, p, \pi, t)$ to $H(p, \pi, t)$ and adjusts the set $\H$ accordingly to include only this reduced set of histories. We give the resulting anonymous LP, which we denote $ALP(\P, \alpha)$, below:
\begin{equation*}
    \begin{aligned}
    \max \quad 
    & \beta \\
    \text{s.t.}\quad
        & \frac{1}{n!}\sum_{\pi \in \Pi} x_{H(\pi, \rho(r_{\text{id}}, \pi), \pi^{-1}(1))} \geq \alpha 
    && \\
        & \frac{1}{n!}\sum_{\pi \in \Pi} x_{H(\pi, p, \pi^{-1}(1))} \geq \beta 
    &&  \forall p \in \P(r_{\text{id}}) \\
    & \sum_{t=1}^n x_{H(\pi, p, t) } \leq 1 
    && \forall \pi \in \Pi, p \in \P(r_{\text{id}}) \\
    & x_{h} \geq 0
    &&  \forall h \in \H \\
    & \beta\geq 0.
    \end{aligned}
\end{equation*}
\section{Total Variation Distance}
\label{sec: total variation distance}

Before we define order-statistics-indistinguishable distributions, we give the definition of total variation distance and show two standard properties.
\begin{definition}
Let $X, Y$ be random objects sampled from probability mass functions $p_X, p_Y$ over a discrete domain $\mathcal{T}$.
Then the total variation distance between $X, Y$ is:
\[
d_{TV}(X, Y) := \frac{1}{2} \sum_{t \in \mathcal{T}} \lvert p_X(t) - p_Y(t) \rvert.
\]
\end{definition}

\begin{restatable}{lemma}{TotalVariationTriangle}
\label{lem: total variation triangle inequality}
    Let $X, Y, Z$ be random objects over discrete domain $\mathcal{T}$.
    Then $d_{TV}(X, Y) \le d_{TV}(X, Z) + d_{TV}(Z, Y)$.
\end{restatable}
\begin{proof}
    \begin{align*}
        d_{TV}(X, Y) 
        &= \frac{1}{2} \cdot \sum_{t \in \cT} \left| \Pr_{X}\left[ X = t \right] - \Pr_{Y}\left[ Y = t \right] \right| \\
        &= \frac{1}{2} \cdot \sum_{t \in \cT} \left| \left( \Pr_{X}\left[ X = t \right] - \Pr_{Z}\left[ Z = t \right] \right) + \left( \Pr_{Z}\left[ Z = t \right] - \Pr_{Y}\left[ Y = t \right] \right) \right| \\
        &\leq \frac{1}{2} \cdot \sum_{t \in \cT} \left| \Pr_{X}\left[ X = t \right] - \Pr_{Z}\left[ Z = t \right] \right| + \frac{1}{2} \sum_{t \in \cT} \left| \Pr_{Z}\left[ Z = t \right] - \Pr_{Y}\left[ Y = t \right] \right|\\
        &= d_{TV}(X, Z) + d_{TV}(Z, Y),
    \end{align*}
    where the first line is by definition, the second line is by adding and subtracting $\Pr_{Z}\left[ Z = t \right]$, the third line is by the triangle inequality for the absolute value, and the fourth line is by definition.
\end{proof}

\begin{restatable}{lemma}{TotalVariationMapping}
\label{lem: total variation mapping}
    Let $X, Y$ be random objects over discrete domain $\mathcal{T}$ and $f : \mathcal{T} \to \mathcal{R}$ be an arbitrary, potentially randomized, mapping whose internal randomness is independent of $X, Y$.
    Then $d_{TV}(f(X), f(Y)) \le d_{TV}(X, Y)$.
\end{restatable}
\begin{proof}
    The marginal distribution of $f(X)$ is:
    \begin{align*}
        \Pr_{X, f}\left[ f(X) = r \right]
        &= \sum_{t \in \cT} \Pr_{X, f}\left[X = t, f(t) = r \right] \\
        &= \sum_{t \in \cT} \Pr_{X}\left[X = t \right] \cdot \Pr_{f}\left[ f(t) = r \right], \tag{$\ast$}
    \end{align*}
    where the second equality is by independence of $f, X$.
    Similarly the marginal distribution of $f(Y)$ is $\Pr_{Y, f}\left[ f(Y) = r \right] = \sum_{t \in \cT} \Pr_{Y}\left[Y = t \right] \cdot \Pr_{f}\left[ f(t) = r \right]$.
    Then we have:
    \begin{align*}
        d_{TV}(f(X), f(Y))
        &= \frac{1}{2} \cdot \sum_{r \in \cR} \left| \Pr_{X, f}\left[ f(X) = r \right] - \Pr_{Y, f}\left[ f(Y) = r \right] \right| \\
        &= \frac{1}{2} \cdot \sum_{r \in \cR} \left| \sum_{t \in \cT} \Pr_{f}\left[ f(t) = r \right] \cdot \left( \Pr_{X}\left[ X = t \right] - \Pr_{Y}\left[ Y = t \right] \right) \right| \\
        &\leq \frac{1}{2} \cdot \sum_{r \in \cR} \sum_{t \in \cT} \Pr_{f}\left[ f(t) = r \right] \cdot \left| \Pr_{X}\left[ X = t \right] - \Pr_{Y}\left[ Y = t \right] \right| \\
        &\leq \frac{1}{2} \cdot \sum_{t \in \cT} \left| \Pr_{X}\left[ X = t \right] - \Pr_{Y}\left[ Y = t \right] \right| \cdot \sum_{r \in \cR} \Pr_{f}\left[ f(t) = r \right] \\
        &\leq \frac{1}{2} \cdot \sum_{t \in \cT} \left| \Pr_{X}\left[ X = t \right] - \Pr_{Y}\left[ Y = t \right] \right| \\
        &= d_{TV}(X, Y),
    \end{align*}
    where the first line is by definition, the second line is due to $(\ast)$, the third line is by the triangle inequality of the absolute value, the fourth line is by changing the order of summation, the fifth line is because $\sum_{r \in \cR}\Pr_{f}\left[ f(t) = r \right] = 1$ for all $t \in \cT$, and the sixth line is by definition.
\end{proof}

\section{Omitted Proofs from \texorpdfstring{\cref{sec: instance predictions}}{Section \getrefnumber{sec: instance predictions}}}\label{sec: omitted proofs instance predictions}

\subsection{Omitted Proofs from \texorpdfstring{\cref{subsec: ordinal topn model}}{Section \getrefnumber{subsec: ordinal topn model}}}
\label{subsec: omitted proofs from ordinal topn model}

\LemGeneralReduction*
\begin{proof}
Let $\alg^{\mathrm{ord}}$ be an $\alpha$-consistent and $\beta$-robust algorithm for $(\P^{\mathrm{ord}},\rho^{\mathrm{ord}})$. We construct an algorithm $\alg^{\mathrm{card}}$ that, given a cardinal prediction $p$, simulates $\alg^{\mathrm{ord}}$ on the ranking induced by the observed candidate values and with prediction $\phi(p,v)$. By the second assumption, this simulation is online, since at every time $t$ all information from $\phi(p,v)$ used by $\alg^{\mathrm{ord}}$ can be constructed from $p$ and the cardinal history observed up to time $t$.

We first prove robustness. Fix $v \in \mathcal V$ and $p \in P^{\mathrm{card}}(v)$. We have
\begin{align*}
\frac{
\mathbb E_{\pi,\alg^{\mathrm{card}}}
\left[
v_{\alg^{\mathrm{card}}(\pi,p,v)}
\right]
}{
\max_{i\in[n]} v_i
}
 & \stackrel{(1)}{\ge}
\Pr_{\pi,\alg^{\mathrm{card}}}
\left[
\alg^{\mathrm{card}}(\pi,p,v)=r_v(1)
\right] \\
& \stackrel{(2)}{\ge} \Pr_{\pi,\alg^{\mathrm{ord}}}
\left[
\alg^{\mathrm{ord}}(\pi,\phi(p,v),r_v)=r_v(1)
\right] \\
& \stackrel{(3)}{\ge} \beta.
\end{align*}
where $(1)$ is since $r_v(1)$ has  value $\max_{i\in[n]} v_i$ and all values are nonnegative, $(2)$ since $\alg^{\mathrm{card}}$ simulates $\alg^{\mathrm{ord}}$ under the prediction $\phi(p,v)$, and $(3)$ by the $\beta$-robustness of $\alg^{\mathrm{ord}}$ and since, by definition of $\phi$, the induced  prediction $\phi(p,v) \in \P^{\mathrm{ord}}(r_v)$ is fixed and independent of $\pi$. Thus, $\alg^{\mathrm{card}}$ is $\beta$-robust.

We next prove consistency. Fix $v \in \mathcal V$. We have
\begin{align*}
\frac{
\mathbb E_{\pi,\alg^{\mathrm{card}}}
\left[
v_{\alg^{\mathrm{card}}(\pi,\rho^{\mathrm{card}}(v,\pi),v)}
\right]
}{
\max_{i\in[n]} v_i
}
& \stackrel{(1)}{\ge}
\Pr_{\pi,\alg^{\mathrm{card}}}
\left[
\alg^{\mathrm{card}}\bigl(\pi,\rho^{\mathrm{card}}(v,\pi),v\bigr)=r_v(1)
\right] \\
& \stackrel{(2)}{\ge}
\Pr_{\pi,\alg^{\mathrm{ord}}}
\left[
\alg^{\mathrm{ord}}\bigl(\pi,\phi(\rho^{\mathrm{card}}(v,\pi),v),r_v\bigr)=r_v(1)
\right] \\
& \stackrel{(3)}{=}
\Pr_{\pi,\alg^{\mathrm{ord}}}
\left[
\alg^{\mathrm{ord}}\bigl(\pi,\rho^{\mathrm{ord}}(r_v,\pi),r_v\bigr)=r_v(1)
\right] \\
& \stackrel{(4)}{\ge} \alpha .
\end{align*}
where $(1)$ and $(2)$ are again because $r_v(1)$ has value $\max_{i\in[n]} v_i$ and
$\alg^{\mathrm{card}}$ simulates $\alg^{\mathrm{ord}}$,  $(3)$
follows from the first assumption of the lemma, and $(4)$ follows from the
$\alpha$-consistency of $\alg^{\mathrm{ord}}$. Thus, $\alg^{\mathrm{card}}$ is $\alpha$-consistent.
\end{proof}

\LemInstanceReduction*

\begin{proof}
Let $(\P^{\text{inst}}, \rho^{\text{inst}})$ be the instance prediction model and $(\P^{\text{otop}}, \rho^{\text{otop}})$  be the ordinal-top$n$-instance prediction model. Recall that $\rho^{\text{inst}}(v, \pi) = v$ and $\rho^{\text{otop}}(r, \pi) = (r(1), \dots, r(n), \hat{q})$ where $\hat{q}(i, j)$ is $\succ$ if $r^{-1}(i) < j$, $=$ if $r^{-1}(i) = j$, and $\prec$ if $r^{-1}(i) > j$.

We construct a mapping $\phi$ that satisfies the conditions of Lemma~\ref{lem:generalreduction} for these two prediction models. Given an instance prediction $\hat v$, let $(\hat{\imath}_1, \dots, \hat{\imath}_n)$ be the candidate identities ordered by decreasing predicted value, with ties broken according to an arbitrary total order on candidate identities fixed in advance. We let $i >_{\text{tie}} j$ denote that candidate $i$ takes priority over candidate $j$ under this order. Define the ordinal-top$n$-instance prediction $\phi(\hat v,v)=(\hat{\imath}_1, \dots, \hat{\imath}_n, \hat{q})$ where, for every candidate $i$,
\[
    \hat{q}(i, j) = \begin{cases}
        \succ & \text{if } v_i > \hat{v}_{\hat{\imath}_j} \text{ or } \left(v_i = \hat{v}_{\hat{\imath}_j} \text{ and } i >_{\text{tie}} \hat{\imath}_j\right) \\
        = & \text{if } v_i = \hat{v}_{\hat{\imath}_j} \text{ and } i = \hat{\imath}_j \\
        \prec & \text{if } v_i < \hat{v}_{\hat{\imath}_j} \text{ or } \left(v_i = \hat{v}_{\hat{\imath}_j} \text{ and } \hat{\imath}_j >_{\text{tie}} i \right)
    \end{cases}
\]
These comparisons are consistent with both the true ranking $r_v$ (with tie-breaking according to $>_{\text{tie}}$) and the predicted ordering, since they come from comparing the actual and predicted values, and the tie-breaking is done with respect to the same total order. Thus, $\phi(\hat v,v) \in \mathcal P^{\mathrm{otop}}(r_v)$.

We verify the two assumptions of Lemma~\ref{lem:generalreduction}. First, fix cardinal instance $v$ and arrival order $\pi$ and suppose that the instance prediction $\hat v$ is correct, i.e., $\hat v= \rho^{\text{inst}}(v, \pi) = v$. Then $\hat{\imath}_j=r_v(j)$, where $r_v$ is the ranking induced by $v$ with the fixed tie-breaking rule, for each $j \in [n]$. Moreover, $\hat{q}(i, j)$ is $\succ$ if $r_v^{-1}(i) < j$, $=$ if $r_v^{-1}(i) = j$, and $\prec$ if $r_v^{-1}(i) > j$. It follows that $\phi(\hat{v},v)=\rho^{\mathrm{otop}}(r_v,\pi)$, which verifies the first assumption.

Second, the information from $\phi(\hat v,v)$ needed by the ordinal algorithm can be constructed online. The predicted ordering $(\hat{\imath}_1, \dots, \hat{\imath}_n)$ is known from $\hat v$ at time $t = 0$. When candidate $i$ arrives and $v_i$ is revealed, the algorithm can compare the value-identity pair $(v_i, i)$ with each predicted pair $(\hat{v}_{\hat{\imath}_j}, \hat{\imath}_j)$ and determine $\hat{q}(i,j)$ for every $j \in [n]$. Thus, at every time $t$, all information from $\phi(\hat v,v)$ available to the ordinal algorithm can be constructed using only $\hat v$ and the identities and values of the candidates observed up to time $t$. This verifies the second assumption.

The lemma then follows by Lemma~\ref{lem:generalreduction}.
\end{proof}

\subsection{Omitted Proofs from \texorpdfstring{\cref{subsec: instance predictions analysis}}{Section \getrefnumber{subsec: instance predictions analysis}}}
\label{subsec: omitted proofs from instance predictions analysis}

\subsubsection{Technical Lemmas}
We begin by analyzing the success probability of a standard continuous-time
threshold policy. Consider $\ell \geq 1$ candidates with independent uniform arrival times in the continuous-time model. A $\tau$-threshold policy rejects every candidate arriving before $\tau\in(0,1]$ and accepts the first candidate that is best-so-far arriving after $\tau$. Let $q_{\ell}(\tau)$ denote the probability that this policy selects the best candidate. 

\begin{lemma}
\label{lem: instance predictions success probability of threshold}
    For all $\ell \in [n], \tau \in (0,1]$ we have $q_{\ell}(\tau) = -\tau \log(\tau) + \int_{\tau}^1 \left(1 - \frac{\tau}{t} \right) (1-t)^{\ell-1} \, dt$.
\end{lemma}
\begin{proof}
The policy can only succeed when the best candidate arrives after time $\tau$. Integrating over this arrival time, we have:
\begin{align*}
    q_{\ell}(\tau) &= \int_{\tau}^1 (1-t)^{\ell-1} + \frac{\tau}{t} \left(1 - (1 - t)^{\ell-1}\right)\, dt \\
    &= \int_{\tau}^1 \frac{\tau}{t} \, dt + \int_{\tau}^1 \left(1 - \frac{\tau}{t}\right) \cdot (1 - t)^{\ell-1}\, dt \\
    &= -\tau \log(\tau) + \int_{\tau}^1 \left(1 - \frac{\tau}{t}\right) (1 - t)^{\ell-1}\, dt.
\end{align*} 
    In the first equality, the term $(1-t)^{\ell-1}$ is the probability that the other $\ell-1$  candidates all arrive after time $t$, in which case the best candidate is the first candidate to arrive after the threshold and is thus accepted. Otherwise, at least one candidate arrives before $t$, and the policy succeeds when the best such candidate arrives before $\tau$; its conditional arrival time is uniform on $[0,t]$, giving the factor $\tau/t$. The second line follows from rearranging and the final line from simplifying.
\end{proof}

We will use the following two lower bounds.
\begin{lemma}\label{secretary-bound}
    For all $\ell \in [n], \tau \in (0, 1]$, (i) $q_{\ell}(\tau) \geq - \tau \log (\tau)$ and (ii) $q_{\ell}(\tau) \geq - \tau \log (\tau) + \frac{(1-\tau)^{\ell+1}}{\ell (\ell +1)}$.
\end{lemma}
\begin{proof}
    It will suffice to prove (ii) as (i) follows from (ii) and the fact that $\tau \leq 1$. We have:
    \begin{align*}
        \int_{\tau}^1 \left(1 - \frac{\tau}{t}\right) (1 - t)^{\ell-1}\, dt &\geq \int_{\tau}^1 (t - \tau) (1 - t)^{\ell - 1}\, dt \\
        &= \left[ \frac{(1-t)^{\ell} (\ell (\tau - t) + \tau - 1)}{\ell (\ell + 1)}\right]_{\tau}^1 \\
        &= \frac{(1-\tau)^{\ell + 1}}{\ell (\ell + 1)}, \tag{1}
    \end{align*}
    where the first line follows as $1 - \frac{\tau}{t} = \frac{t - \tau}{t} \geq t - \tau$ for all $t \in [\tau, 1]$. 
    Then:
    \begin{align*}
        q_{\ell}(\tau) 
        = -\tau \log(\tau) + \int_{\tau}^1 \left(1 - \frac{\tau}{t} \right) (1-t)^{\ell - 1} \, dt
        \geq -\tau \log(\tau) + \frac{(1-\tau)^{\ell + 1}}{\ell (\ell + 1)},
    \end{align*}
    where the equality is due to \cref{lem: instance predictions success probability of threshold} and the inequality is due to (1).
\end{proof}

We now let $E_{\tau, \ell}$ denote the event that a threshold algorithm that accepts a candidate only if it is among the $\ell$ highest ranking candidates and best-so-far, with threshold $\tau$, accepts the best candidate $r(1)$:
\begin{align*}
    E_{\tau, \ell} = \mathbbm{1}\{ t(r(1)) \geq \tau, \forall i \in \{r(2), \dots, r(\ell)\} \text{ such that } t(i) \in [\tau, t(r(1))): r^{-1}(i) > \min_{j: t(j) < t(i)} r^{-1}(j) \}.
\end{align*}
Then $\Pr\left[ E_{\tau, \ell} = 1 \right] = q_{\ell}(\tau)$ by definition of $q_{\ell}(\tau)$.

\subsubsection{No \texorpdfstring{$\succ$}{high} Candidate Analysis}
In this section, we prove the performance guarantees of $\TT$ when $\M = \emptyset$ (\Cref{lem: no-high-candidate-robustness}). 
\NoHighCandidateRobustness*

Since $\M = \emptyset$, $\TT$ never enters \textsc{High-Branch}. We analyze its behavior under \textsc{Consistency} and \textsc{Ordinal-Branch} by considering the four exhaustive cases according to the true ranks of the two predicted candidates under $\M = \emptyset$: (i) $\hat{\imath}_1 = r(1)$, (ii) $\hat{\imath}_2 = r(1)$, (iii) $1 < r^{-1}(\hat{\imath}_1) < r^{-1}(\hat{\imath}_2)$, (iv) $1 < r^{-1}(\hat{\imath}_2) < r^{-1}(\hat{\imath}_1)$ (\Cref{predicted-1-best}, \Cref{predicted-2-best}, \Cref{neither-predicted-best-1}, and \Cref{neither-predicted-best-2}, respectively) and bound the probability $\TT$ accepts $r(1)$ in each case .

\begin{lemma}\label{predicted-1-best}
For all $r$, $p \in \P(r)$ such that $\M = \emptyset$ and $\hat{\imath}_1 = r(1)$, $\Pr\left[ \TT(t, p, r) = r(1) \right] \geq \frac{\log 2}{2}$.
\end{lemma}

\begin{proof}
We have 
\begin{align*}
    \Pr[\TT(t, p, r) = r(1) ] &\geq \Pr[E_{\tau_O, n} = 1] \\
    &= q_n(\tau_O) \\
    &\geq -\tau_O \log (\tau_O) \\
    &= \frac{\log 2}{2}.
\end{align*}
The first line follows as the definition of $E_{\tau_O, n} = 1$ implies that $\hat{\imath}_1$ arrives at or after $\tau_O$ and that no candidate that is best-so-far arrives between $\tau_O$ and $t(\hat{\imath}_1)$; thus, $\{E_{\tau_O, n} = 1\} \subseteq \{\TT(t, p, r) = r(1)\}$. The second line follows by definition of $q_n$. The third line follows by \Cref{secretary-bound} and the final line follows by substituting $\tau_O = 1/2$.
\end{proof}

\begin{lemma}\label{predicted-2-best}
For all $r$, $p \in \P(r)$ such that $\M = \emptyset$ and $\hat{\imath}_2 = r(1)$, $\Pr\left[ \TT(t, p, r) = r(1) \right] \geq \frac{11}{32}$.
\end{lemma}

\begin{proof}
We have 
\begin{align*}
    &\Pr[\TT(t, p, r) = r(1)] \\
    \geq& \Pr[t(\hat{\imath}_1) < t(\hat{\imath}_2), \tau_\gamma \leq t(\hat{\imath}_2) < \tau_O] + \Pr[t(\hat{\imath}_1) < t(\hat{\imath}_2), E_{\tau_O, n} = 1] \\
    =& \int_{\tau_\gamma}^{\tau_O} \Pr[t(\hat{\imath}_1) < t(\hat{\imath}_2) \mid t(\hat{\imath}_2)] \, dt(\hat{\imath}_2) \\
    &+ \int_{\tau_O}^{1} \Pr[E_{\tau_O, n} = 1 \mid t(\hat{\imath}_2), \, t(\hat{\imath}_1) < t(\hat{\imath}_2)] \cdot \Pr[t(\hat{\imath}_1) < t(\hat{\imath}_2) \mid t(\hat{\imath}_2)] \, dt(\hat{\imath}_2) \\
    =& \int_{\tau_\gamma}^{\tau_O} t(\hat{\imath}_2) \, dt(\hat{\imath}_2) + \int_{\tau_O}^{1} \frac{\tau_O}{t(\hat{\imath}_2)} \cdot t(\hat{\imath}_2) \, dt(\hat{\imath}_2) \\
    =& \frac{\tau_O^2 - \tau_\gamma^2}{2} + \tau_O(1-\tau_O) \\
    =& \frac{11}{32}
\end{align*}
The first line follows as $M = \emptyset$ and $\hat{\imath}_2 = r(1)$ implies $\hat{q}(\hat{\imath}_1, 1)$ is $\prec$. In the first event, $\hat{\imath}_1$ is rejected before $\tau_O$ and line $26$ accepts $\hat{\imath}_2 = r(1)$ where $t(\hat{\imath}_2) < \tau_O$. In the second event, $t(\hat{\imath}_1) < t(\hat{\imath}_2)$ similarly causes $\hat{\imath}_1$ to be rejected before $\hat{\imath}_2$ and $E_{\tau_O, n} = 1$ causes line $24$ to accept $\hat{\imath}_2 = r(1)$ where $t(\hat{\imath}_2) \geq \tau_O$. The second line rewrites these probabilities by conditioning on the arrival time $t(\hat{\imath}_2)$ for the two events. The third line follows as $t(\hat{\imath}_1)$ is uniform on $[0, 1]$ and is independent of $t(\hat{\imath}_2)$, and for $E_{\tau_O, n} = 1$, the best candidate arriving before $\hat{\imath}_2$ has a uniform arrival time on $[0, t(\hat{\imath}_2)]$ and must arrive before $\tau_O$, so for $t(\hat{\imath}_2) \geq \tau_O$ in the second integral, $\Pr[E_{\tau_O, n} = 1 \mid t(\hat{\imath}_2), \, t(\hat{\imath}_1) < t(\hat{\imath}_2)] = \frac{\tau_O}{t(\hat{\imath}_2)}$.
The final line follows by substituting $\tau_O = 1/2$ and $\tau_\gamma = 1/4$.
\end{proof}

\begin{lemma}\label{neither-predicted-best-1}
For all $r$, $p \in \P(r)$ such that $\M = \emptyset$ and $1 < r^{-1}(\hat{\imath}_1) < r^{-1}(\hat{\imath}_2)$, \\$\Pr\left[ \TT(t, p, r) = r(1) \right] \geq \frac{5}{16}$.
\end{lemma}

\begin{proof}
We have
\begin{align*}
    \Pr[\TT(t, p, r) = r(1) ] \geq& \Pr[E_{\tau_O, n} = 1, \min\{t(\hat{\imath}_1), t(\hat{\imath}_2)\} < t(r(1))] \\
    =& \int_{\tau_O}^1 \Pr[E_{\tau_O, n} = 1 \mid t(r(1)), 
    \, \min\{t(\hat{\imath}_1), t(\hat{\imath}_2)\} < t(r(1))] \\
    &\cdot \Pr[\min\{t(\hat{\imath}_1), t(\hat{\imath}_2)\} < t(r(1)) \mid t(r(1))] \, dt(r(1)) \\
    =& \int_{\tau_O}^1 \frac{\tau_O}{t(r(1))} \left[1 - (1-t(r(1)))^2\right] \, dt(r(1)) \\
    =& \tau_O \int_{\tau_O}^1 (2-t(r(1))) \, dt(r(1)) \\
    =& \frac{5}{16}
\end{align*}
The first line lower-bounds the probability that $\TT$ accepts $r(1)$ in \textsc{Ordinal-Branch}. On the joint event, (i) no candidate is accepted before $r(1)$ and (ii) $r(1)$ is accepted in \textsc{Ordinal-Branch}. For (i), $\hat{q}(\hat{\imath}_1, 1)$ is $\prec$, so line $13$ fails to accept $\hat{\imath}_1$. $\hat{\imath}_2$ is also not accepted by $\TT$: if it arrives before $\hat{\imath}_1$, $\TT$ remains in \textsc{Consistency} mode when it is best-so-far, or fails line $22$ when it is not best-so-far. Similarly, if $\hat{\imath}_1$ arrives first, then $\hat{\imath}_2$ is not best-so-far and thus is not accepted. Finally, $E_{\tau_O,n}=1$ forces no best-so-far candidate between $\tau_O$ and $r(1)$. (ii) follows as the arrival of one of $\hat{\imath}_1$ or $\hat{\imath}_2$ before $r(1)$ causes $\TT$ to switch to \textsc{Ordinal-Branch} no later than the arrival of $r(1)$; combined with $E_{\tau_O, n} = 1$, $r(1)$ is then accepted. The second line follows by conditioning on $t(r(1))$ and noting that $E_{\tau_O, n} = 1$ forces $t(r(1)) \geq \tau_O$. The fourth line follows as the arrival times of $\hat{\imath}_1$ and $\hat{\imath}_2$ are independent of $t(r(1))$ and uniform on $[0, 1]$, and from the fact that the best candidate arriving before $t(r(1))$ must arrive before $\tau_O$ for $r(1)$ to be accepted, giving $\Pr[E_{\tau_O, n} = 1 \mid t(r(1)), \, \min\{t(\hat{\imath}_1), t(\hat{\imath}_2)\} < t(r(1))] = \frac{\tau_O}{t(r(1))}$. 
The final line follows from substituting $\tau_O = 1/2$ and simplifying.
\end{proof}

\begin{lemma}\label{neither-predicted-best-2}
For all $r$, $p \in \P(r)$ such that $\M = \emptyset$ and $1 < r^{-1}(\hat{\imath}_2) < r^{-1}(\hat{\imath}_1)$, \\ $\Pr\left[ \TT(t, p, r) = r(1) \right] \geq \frac{59}{192}$.
\end{lemma}

Under the conditions of this lemma, $\TT$ may accept candidate $\hat{\imath}_2$ in \textsc{Ordinal-Branch} if they arrive before time $1/2$. Consequently, we split our analysis according to whether a candidate better than $\hat{\imath}_2$ arrives before $r(1)$; after such a candidate arrives, $\TT$ can no longer accept $\hat{\imath}_2$.

For the remainder of this section, we fix a ranking $r$ and a prediction $p \in \P(r)$ satisfying $\M = \emptyset$ and $1 < r^{-1}(\hat{\imath}_2) < r^{-1}(\hat{\imath}_1)$. We let $b$ denote the best candidate $i \in [n]$ arriving before $t(r(1))$ that satisfies $1 < r^{-1}(i) < r^{-1}(\hat{\imath}_2)$ , with $b = \emptyset$ if no such candidate exists. \Cref{b-exists-bound,b-no-exist-bound} give the same conditional lower bound for $b \neq \emptyset$ and $b = \emptyset$, respectively. 

\begin{lemma}\label{b-exists-bound}
For $t(r(1)) \in \left[\frac{1}{2}, 1\right)$, whenever $\Pr[b \neq \emptyset \mid t(r(1))] > 0$, we have
$\Pr[\TT(t, p, r) = r(1) \mid t(r(1)), \, b \neq \emptyset] \geq \frac{17}{32} + \frac{t(r(1))}{2} - \frac{t(r(1))^2}{2}$.
\end{lemma}
\begin{proof}
Conditional on $b \neq \emptyset$, define the events
\begin{align*}
    &A = \{\min\{t(\hat{\imath}_1), t(\hat{\imath}_2)\} < t(r(1))\}, \\
    &B = \left\{t(b) \geq \frac{1}{2}, \, \min\{t(\hat{\imath}_1), t(\hat{\imath}_2)\} < t(b) \right\}, \\
    &C = \left\{t(\hat{\imath}_1) < t(\hat{\imath}_2) < t(b) < \frac{1}{2}, t(\hat{\imath}_2) \geq \frac{1}{4}\right\}.
\end{align*}
We have
\begin{align*}\label{b-exists-expression}
    &\Pr[\TT(t, p, r) = r(1) \mid t(r(1)), \, b \neq \emptyset] \\
    &\geq \Pr\left[A \setminus (B \cup C)\mid t(r(1)), \, b \neq \emptyset\right] \\
    &= \Pr\left[A \mid t(r(1)), \, b \neq \emptyset\right] - \Pr\left[B \mid t(r(1)), \, b \neq \emptyset\right] - \Pr\left[C \mid t(r(1)), \, b \neq \emptyset\right] \tag{1}
\end{align*}
The inequality follows as on $A \setminus (B \cup C)$, $\TT$ cannot accept any candidate before $r(1)$, and enters \textsc{Ordinal-Branch} no later than the arrival of $r(1)$, which it accepts as $t(r(1)) \geq \frac{1}{2}$. The equality follows as $B, C \subseteq A$ as $t(b) < t(r(1))$ by definition, and $B \cap C = \emptyset$, since $B$ requires $t(b) \geq \frac{1}{2}$ while $C$ requires $t(b) < \frac{1}{2}$.

We first note that conditional on $t(r(1))$ and $b \neq \emptyset$, the arrival times of $\hat{\imath}_1$ and $\hat{\imath}_2$ are each independent and uniform on $[0, 1]$, as $t(r(1))$ is fixed and the event $b \neq \emptyset$ depends only on candidates other than $\hat{\imath}_1$, $\hat{\imath}_2$, and $r(1)$. We now bound each of the terms in \cref{b-exists-expression}. For the first term, we have
\begin{align*}\label{a-event-term}
    \Pr\left[A \mid t(r(1)), \, b \neq \emptyset\right] 
    &= \Pr\left[ \{\min\{t(\hat{\imath}_1), t(\hat{\imath}_2)\} < t(r(1))\} \mid t(r(1)), \, b \neq \emptyset\right] \\
    &= 1 - \Pr[t(\hat{\imath}_1) \geq t(r(1)), \, t(\hat{\imath}_2) \geq t(r(1)) \mid t(r(1)), \, b \neq \emptyset] \\
    &= 1 - (1 - t(r(1)))^2 \tag{2}
\end{align*}
where the final equality follows as the arrival times of $\hat{\imath}_1$ and the $\hat{\imath}_2$ are independent and uniform on $[0, 1]$.

For the second term, we have
\begin{align*}\label{b-event-term}
    \Pr\left[B \mid t(r(1)), \, b \neq \emptyset\right] &= \Pr\left[t(b) \geq \frac{1}{2}, \, \min\{t(\hat{\imath}_1), t(\hat{\imath}_2)\} < t(b) \mid t(r(1)), \, b \neq \emptyset\right] \\
    &= \frac{1}{t(r(1))} \int_{\frac{1}{2}}^{t(r(1))} \Pr\left[\min\{t(\hat{\imath}_1), t(\hat{\imath}_2)\} < t(b) \mid t(b), \, t(r(1)), \, b \neq \emptyset\right] \, dt(b) \\
    &= \frac{1}{t(r(1))} \int_{\frac{1}{2}}^{t(r(1))} \left[1 - (1-t(b))^2\right] \, dt(b) \\
    &= \frac{t(r(1))^2 - \frac{t(r(1))^3}{3} - \frac{5}{24}}{t(r(1))}. \tag{3}
\end{align*}
The second line follows as the conditional density of $t(b)$ is $\frac{1}{t(r(1))}$, since $t(b) < t(r(1))$ and its arrival time is independent uniform on $[0, t(r(1))]$), and $t(b)$ is independent of $t(\hat{\imath}_1)$ and $t(\hat{\imath}_2)$. The third line follows the same logic as the first term. 

For the third term, we have
\begin{align*}\label{c-event-term}
    \Pr\left[C \mid t(r(1)), \, b \neq \emptyset\right] 
    &= \Pr\left[\left\{t(\hat{\imath}_1) < t(\hat{\imath}_2) < t(b) < \frac{1}{2}, t(\hat{\imath}_2) \geq \frac{1}{4}\right\} \mid t(r(1)), \, b \neq \emptyset\right]  \\
    &= \int_{\frac{1}{4}}^{\frac{1}{2}} \Pr\left[t(\hat{\imath}_1) < t(\hat{\imath}_2), \, t(\hat{\imath}_2) < t(b) < \frac{1}{2} \mid t(\hat{\imath}_2), \, t(r(1)), \, b \neq \emptyset\right] \, dt(\hat{\imath}_2) \\
    &= \int_{\frac{1}{4}}^{\frac{1}{2}} \Pr\left[t(\hat{\imath}_1) < t(\hat{\imath}_2) \mid t(\hat{\imath}_2), \, t(r(1)), \, b \neq \emptyset\right] \\
    &\cdot \Pr\left[t(\hat{\imath}_2) < t(b) < \frac{1}{2} \mid t(\hat{\imath}_2), \, t(r(1)), \, b \neq \emptyset\right] \, dt(\hat{\imath}_2) \\
    &= \frac{1}{t(r(1))} \int_{\frac{1}{4}}^{\frac{1}{2}} t(\hat{\imath}_2)\left( \frac{1}{2} - t(\hat{\imath}_2)\right) \, dt(\hat{\imath}_2) \\
    &= \frac{1}{96t(r(1))}. \tag{4}
\end{align*}
The second equality follows as conditioning on $t(\hat{\imath}_2)$, the conditional density is $1$. The third equality follows from the independence of the events. The fourth equality follows by the uniformity of the arrival times of $\hat{\imath}_1$, on $[0, 1]$, and $b$, on $[0, t(r(1))]$, respectively.

Plugging these terms back into \Cref{b-exists-expression} gives
\begin{align*}
    &\Pr[\TT(t, p, r) = r(1) \mid t(r(1)), \, b \neq \emptyset] \\
    &\geq \Pr\left[A \mid t(r(1)), \, b \neq \emptyset\right] - \Pr\left[B \mid t(r(1)), \, b \neq \emptyset\right] - \Pr\left[C \mid t(r(1)), \, b \neq \emptyset\right] \\
    &= 1 - (1 - t(r(1)))^2 - \frac{t(r(1))^2 - \frac{t(r(1))^3}{3} - \frac{5}{24}}{t(r(1))} - \frac{1}{96t(r(1))} \\
    &= t(r(1)) - \frac{2}{3}t(r(1))^2 + \frac{19}{96t(r(1))} \\
    &= \frac{17}{32} + \frac{t(r(1))}{2} - \frac{t(r(1))^2}{2} + \frac{1-t(r(1))}{32t(r(1))} + \frac{(1-t(r(1)))^3}{6t(r(1))} \\
    &\geq \frac{17}{32} + \frac{t(r(1))}{2} - \frac{t(r(1))^2}{2}
\end{align*}
where the equalities follow from simplifying and rearranging the terms. The final inequality follows by dropping the two nonnegative terms, as $t(r(1)) \in [0, 1]$.
\end{proof}

\begin{lemma}\label{b-no-exist-bound}
For $t(r(1)) \in \left[\frac{1}{2}, 1\right)$,
$\Pr[\TT(t, p, r) = r(1) \mid t(r(1)), \, b = \emptyset] \geq \frac{17}{32} + \frac{t(r(1))}{2} - \frac{t(r(1))^2}{2}$.
\end{lemma}

\begin{proof}
We have
\begin{align*}\label{no-b-bound}
    &\Pr[\TT(t, p, r) = r(1) \mid t(r(1)), \, b = \emptyset] \\
    \geq& \Pr\left[t(\hat{\imath}_2) < \frac{1}{4} \mid t(r(1)), b = \emptyset \right] \\
    &+ \Pr \left[\frac{1}{4} \leq t(\hat{\imath}_2) < \min\{t(\hat{\imath}_1), t(r(1))\} \mid t(r(1)), b = \emptyset\right] \\
    &+ \Pr[ t(\hat{\imath}_1) < t(r(1)) < t(\hat{\imath}_2), E_{1/2, n} = 1 \mid t(r(1)), b = \emptyset] \tag{1}
\end{align*}
The first inequality follows as the three events are disjoint and each leads to $\TT$ accepting $r(1)$ in \textsc{Ordinal-Branch}. The first event requires $t(\hat{\imath}_2) < \frac{1}{4}$; the second event requires $t(\hat{\imath}_2) \in \left[\frac{1}{4}, t(r(1))\right)$, and the final event requires $t(\hat{\imath}_2) > t(r(1))$. 

We now work to bound each of the three terms. We first note that conditional on $t(r(1))$ and $b = \emptyset$, the arrival times of $\hat{\imath}_1$ and $\hat{\imath}_2$ are each independent and uniform on $[0, 1]$, as $t(r(1))$ is fixed and the event $b = \emptyset$ depends only on candidates other than $\hat{\imath}_1$, $\hat{\imath}_2$, and $r(1)$. We now bound each of these terms.
 
 For the first term, we have $\Pr\left[t(\hat{\imath}_2) < \frac{1}{4} \mid t(r(1)), b = \emptyset \right] = \Pr\left[t(\hat{\imath}_2) < \frac{1}{4}\right] = \frac{1}{4}$, where the equalities follow from the independent, uniform arrival time of $\hat{\imath}_2$. For the second term, we have
\begin{align*}
    &\Pr \left[\frac{1}{4} \leq t(\hat{\imath}_2) < \min\{t(\hat{\imath}_1), t(r(1))\} \mid t(r(1)), b = \emptyset\right] \\
    &= \int_{\frac{1}{4}}^{t(r(1))} \Pr[t(\hat{\imath}_1) > t(\hat{\imath}_2) \mid t(\hat{\imath}_2), t(r(1)), b = \emptyset] \, dt(\hat{\imath}_2) \\
    &= \int_{\frac{1}{4}}^{t(r(1))} 1 - t(\hat{\imath}_2) \, dt(\hat{\imath}_2) \\
    &= t(r(1)) - \frac{t(r(1))^2}{2} - \frac{7}{32}.
\end{align*}
The first equality follows by the law of total probability, using the conditional density $1$ of $t(\hat{\imath}_2)$. The second equality follows by the independent uniform arrival time of $\hat{\imath}_1$. For the third term, we have
\begin{align*}
    &\Pr[ t(\hat{\imath}_1) < t(r(1)) < t(\hat{\imath}_2), E_{1/2, n} = 1 \mid t(r(1)), b = \emptyset] \\
    &= \Pr[ t(\hat{\imath}_1) < t(r(1)) < t(\hat{\imath}_2) \mid t(r(1)), b = \emptyset] \\
    &\quad \cdot \Pr[ E_{1/2, n} = 1 \mid t(\hat{\imath}_1) < t(r(1)) < t(\hat{\imath}_2), t(r(1)), b = \emptyset] \\
    &= t(r(1)) (1-t(r(1))) \Pr[ E_{1/2, n} = 1 \mid t(\hat{\imath}_1) < t(r(1)) < t(\hat{\imath}_2), t(r(1)), b = \emptyset] \\
    &= \frac{t(r(1)) (1-t(r(1)))}{2t(r(1))}
\end{align*}
The first equality follows by properties of conditional probabilities. The second equality follows as for the first term, $\{t(\hat{\imath}_1) < t(r(1))\}$ and $\{t(r(1)) < t(\hat{\imath}_2)\}$ are independent events, and the arrival times of $t(\hat{\imath}_1)$ and $t(\hat{\imath}_2)$ are independent and uniform. For the second term, $\{E_{1/2, n} = 1\}$ under the conditioning if and only if the best candidate arriving before $r(1)$ arrives before $1/2$, which occurs with probability $\frac{1}{2t(r(1))}$.

Plugging these terms back into \Cref{no-b-bound} gives
\begin{align*}
    &\Pr[\TT(t, p, r) = r(1) \mid t(r(1)), \, b = \emptyset] \\
    &\geq \frac{1}{4} + \left(t(r(1)) - \frac{t(r(1))^2}{2} - \frac{7}{32}\right) + \frac{t(r(1)) (1-t(r(1)))}{2t(r(1))} \\
    &= \frac{17}{32}+\frac{t(r(1))}{2}-\frac{t(r(1))^2}{2}
\end{align*} 
where the final line follows by simplifying.
\end{proof}

\begin{proof}[Proof of \Cref{neither-predicted-best-2}]
Since $r(1)$ is neither $\hat{\imath}_1$ nor $\hat{\imath}_2$, it can only be accepted by $\TT$ in the line $24$ of \textsc{Ordinal-Branch}, which requires $t(r(1)) \geq \tau_O = \frac{1}{2}$. Throughout the following conditional calculations, the conditioning value satisfies $t(r(1)) \in \left[\frac{1}{2}, 1\right)$. We have
\begin{align*}
    &\Pr[\TT(t, p, r) = r(1) \mid t(r(1))] \\
    &= \Pr[\TT(t, p, r) = r(1) \mid t(r(1)), \, b = \emptyset] \cdot \Pr[b = \emptyset \mid t(r(1))] \\
    &\quad+ \Pr[\TT(t, p, r) = r(1) \mid t(r(1)), \, b \neq \emptyset] \cdot \Pr[b \neq \emptyset \mid t(r(1))] \\
    &\geq \left(\frac{17}{32} + \frac{t(r(1))}{2} - \frac{t(r(1))^2}{2} \right) (\Pr[b = \emptyset \mid t(r(1))] + \Pr[b \neq \emptyset \mid t(r(1))]) \\
    &= \frac{17}{32} + \frac{t(r(1))}{2} - \frac{t(r(1))^2}{2}.
\end{align*}
where the inequality follows by \Cref{b-exists-bound} and \Cref{b-no-exist-bound}.
Thus, we have 
\begin{align*}
     \Pr[\TT(t, p, r) = r(1)] &=  \int_{\frac{1}{2}}^1 \Pr[\TT(t, p, r) = r(1) \mid t(r(1))] \, dt(r(1))\\
     &\geq \int_{\frac{1}{2}}^1 \left(\frac{17}{32} + \frac{t(r(1))}{2} - \frac{t(r(1))^2}{2}\right) \, dt(r(1)) \\
     &= \frac{59}{192},
\end{align*}
giving the desired bound.
\end{proof}

\begin{proof}[Proof of \Cref{lem: no-high-candidate-robustness}]
Recall that the following cases exhaust all rankings $r$ and predictions $p \in \P(r)$ with $\M = \emptyset$: (i) $\M = \emptyset$ and $\hat{\imath}_1 = r(1)$, (ii) $\M = \emptyset$ and $\hat{\imath}_2 = r(1)$, (iii) $\M = \emptyset$ and $1 < r^{-1}(\hat{\imath}_1) < r^{-1}(\hat{\imath}_2)$, (iv) $\M = \emptyset$ and $1 < r^{-1}(\hat{\imath}_2) < r^{-1}(\hat{\imath}_1)$.

By \Cref{predicted-1-best}, \Cref{predicted-2-best}, \Cref{neither-predicted-best-1}, and \Cref{neither-predicted-best-2} which cover (i), (ii), (iii), and (iv), respectively, we have $\Pr\left[ \TT(t, p, r) = r(1) \right] \geq \min\left\{\frac{\log 2}{2}, \frac{11}{32}, \frac{5}{16}, \frac{59}{192} \right\} \geq \frac{59}{192}$, giving the desired result.
\end{proof}

\subsubsection{\texorpdfstring{$\succ$}{high} Candidate Analysis}
In this section, we prove the performance guarantees of $\TT$ when $\M \neq \emptyset$ (\Cref{lem: high-candidate-robustness}). 

\HighCandidateRobustness*
When $\M \neq \emptyset$, $r(1) \in \M$, but $\TT$ may accept another candidate before any candidate in $\M$
arrives. We first control this possibility using
\Cref{lem: pre-high-candidate-survival}, and analyze the selection made in \textsc{High-Branch}. To prove \Cref{lem: high-candidate-robustness}, we reduce our analysis to bounding a term that depends only on the number of high candidates $|\M|$ in an instance and the chosen thresholds $\tau_H$ of $\TT$. \Cref{S-term-bound} proves the required bound through separate arguments for when $|\M|$ is large (\Cref{many-high-candidate-helper}) and small (\Cref{low-high-candidate-helper}). 

Throughout this section, we let $t_{\M} = \min_{i \in \M} t(i)$ denote the first arrival time of a candidate in $\M$. We also set $t(\emptyset) = \infty$, so that $t(\TT(r,t,p))=\infty$ if $\TT$ does not accept any candidate.\footnote{We note that this convention is only used for analysis: $\TT$ can also accept the final candidate whenever it would otherwise make no selection and this would preserve the proved guarantees.} The following lemma bounds the probability that $\TT$ has not accepted a candidate by time $m$, conditional on $t_{\M} > m$. 
\begin{restatable}{lemma}{NoHighCandidateSurvival}\label{lem: pre-high-candidate-survival}
For all $n \geq 3$, $r$, and $p \in \P(r)$ such that $\M \neq \emptyset$, \\
$\Pr[t(\TT(t, p, r)) > m \mid t(i) > m \quad \forall i \in \M] \geq 1 - m$ holds for all $m \in (0, 1)$.
\end{restatable}

\begin{proof}
Fix $m \in (0, 1)$. Conditional on the event $\{t_{\M} > m\}$, $\TT$ does not enter \textsc{High-Branch} by time $m$. We split our analysis according to the comparison $\hat{q}(\hat{\imath}_1, 1)$. 

First, suppose that $\hat{q}(\hat{\imath}_1, 1)$ is not $=$. Since line $13$ never holds, $\TT$ will never accept a candidate in \textsc{Consistency} mode. Furthermore, under $t_{\M} > m$, $\TT$ can only accept by time $m$ in \textsc{Ordinal-Branch}, which can only accept a best-so-far candidates after time $t \geq \min\{\tau_O, \tau_{\gamma}\} = \frac{1}{4}$. Thus, if $m < 1/4$, the statement immediately holds. We now suppose $m \geq \frac{1}{4}$. Let $b$ denote the best candidate arriving before time $m$, with $b = \emptyset$ if no candidate arrives before $m$. It follows that
\begin{align*}
    &\Pr[t(\TT(t, p, r)) > m \mid t_{\M} > m] \\
    &\geq \Pr[b = \emptyset \mid t_{\M} > m] + \Pr\left[b \neq \emptyset, t(b) < \frac{1}{4} \mid t_{\M} > m\right] \\
    &= \Pr[b = \emptyset \mid t_{\M} > m] + \Pr\left[b \neq \emptyset \mid t_{\M} > m\right] \cdot \Pr\left[t(b) < \frac{1}{4} \mid t_{\M} > m, \, b \neq \emptyset\right] \\
    &= \Pr[b = \emptyset \mid t_{\M} > m] + \frac{1}{4m} \Pr\left[b \neq \emptyset \mid t_{\M} > m\right] \\
    &\geq \frac{1}{4m} \Pr[b = \emptyset \mid t_{\M} > m] + \frac{1}{4m} \Pr\left[b \neq \emptyset \mid t_{\M} > m\right] \\
    &= \frac{1}{4m} \\
    &\geq 1 - m.
\end{align*}
The first line follows as under $t_{\M} > m$, the disjoint events $\{b = \emptyset\}$ and $\{b \neq \emptyset, \, t(b) < \frac{1}{4}\}$ guarantee $\TT$ does not accept a candidate by time $m$: in the former event, no candidate arrives by $m$. In the latter event, no candidate is accepted before time $1/4$ and every candidate arriving in $[1/4, m]$ is not best-so-far and thus cannot be accepted by $\TT$. The third line follows as $t(b)$ is independent of the identity of $b$ and is uniform on $[0, m]$ on the conditionals; thus, $\Pr\left[t(b) < \frac{1}{4} \mid t_{\M} > m, \, b \neq \emptyset\right] = \frac{1}{4m}$. The fourth line follows as $m \geq \frac{1}{4}$ implies $\frac{1}{4m} \leq 1$. The final line follows as $\frac{1}{4m} - (1 -m) = \frac{(2m - 1)^2}{4m} \geq 0$.

Now, suppose that $\hat{q}(\hat{\imath}_1, 1)$ is $=$. Let $c$ denote the best candidate arriving by time $m$ whose rank satisfies $r^{-1}(\hat{\imath}_1) < r^{-1}(c) < r^{-1}(\hat{\imath}_2)$, with $c = \emptyset$ if no such candidate exists. We have
\begin{align*}\label{case-2-expression}
    \Pr[t(\TT(t, p, r)) > m \mid t_{\M} > m] 
    &= \Pr[t(\TT(t, p, r)) > m, \, c = \emptyset \mid t_{\M} > m] \\
    &+ \Pr\left[t(\TT(t, p, r)) > m, \, c \neq \emptyset \mid t_{\M} > m\right]. \tag{1} 
\end{align*}
We now work to bound each of these terms. For the first term, we have
\begin{align*}\label{case-2-first-term}
    &\Pr\left[t(\TT(t, p, r)) > m, \, c = \emptyset \mid t_{\M} > m\right] \\
    &= \Pr[t(\hat{\imath}_1) > m, \, c = \emptyset \mid t_{\M} > m] \\
    &= \Pr[t(\hat{\imath}_1) > m \mid t_{\M} > m, \, c = \emptyset] \Pr[c = \emptyset \mid t_{\M} > m] \\
    &= \Pr[t(\hat{\imath}_1) > m] \Pr[c = \emptyset \mid t_{\M} > m] \\
    &= (1-m) \Pr[c = \emptyset \mid t_{\M} > m] \tag{2}
\end{align*}
The first equality follows as under $t_{\M} > m$, $\TT$ cannot leave \textsc{Consistency} mode until either $\hat{\imath}_1$ or $\hat{\imath}_2$ arrives. If $\hat{\imath}_2 \in \M$, it arrives after $m$ by $t_{\M} > m$. Otherwise, if $\hat{\imath}_2$ arrives before $\hat{\imath}_1$, the event $\{c=\emptyset\}$ ensures that it is the best-so-far and that no subsequent arrival before $m$, except $\hat{\imath}_1$, can surpass it. Thus $\TT$ remains in \textsc{Consistency} through time $m$ unless $\hat{\imath}_1$ arrives, where it accepts $\hat{\imath}_1$ in line $14$. The third line follows because $t(\hat{\imath}_1)$ is independent of the events $t_{\M} > m$ and $c = \emptyset$, which depend only on arrival times other than $t(\hat{\imath}_1)$. The final line follows as $t(\hat{\imath}_1)$ is uniform on $[0, 1]$. 

For the second term, we have
\begin{align*}\label{case-2-second-term-a}
    &\Pr\left[t(\TT(t, p, r)) > m, \, c \neq \emptyset \mid t_{\M} > m\right] \\
    &= \Pr[c \neq \emptyset \mid t_{\M} > m] \cdot \Pr\left[t(\TT(t, p, r)) > m  \mid t_{\M} > m, \, c \neq \emptyset\right]. \tag{3}
\end{align*}
We now work to bound the second factor of \Cref{case-2-second-term-a}. When $m < \frac{1}{2}$, we have
\begin{align*}
    \Pr\left[t(\TT(t, p, r)) > m  \mid t_{\M} > m, \, c \neq \emptyset\right] &\geq \Pr\left[t(\hat{\imath}_1) > m  \mid t_{\M} > m, \, c \neq \emptyset\right] \\
    &= \Pr[t(\hat{\imath}_1) > m] \\
    &= 1 - m.
\end{align*}
For $m \geq \frac{1}{2}$, we have
\begin{align*}
    &\Pr\left[t(\TT(t, p, r)) > m  \mid t_{\M} > m, \, c \neq \emptyset\right] \\
    &\geq \Pr\left[\max\{t(\hat{\imath}_2), t(c)\} < t(\hat{\imath}_1) < \frac{1}{2} \mid t_{\M} > m, \, c \neq \emptyset\right] \\
    &\quad+ \Pr\left[t(c) < \max \left\{\frac{1}{2}, t(\hat{\imath}_2)\right\}, \, t(\hat{\imath}_1) > m \mid t_{\M} > m, \, c \neq \emptyset\right] \\
    &= \int_0^{\frac{1}{2}} \Pr[t(\hat{\imath}_2) < t(\hat{\imath}_1) \mid t_{\M} > m, \, c \neq \emptyset, \, t(\hat{\imath}_1)] \cdot \Pr[t(c) < t(\hat{\imath}_1) \mid t_{\M} > m, \, c \neq \emptyset, \, t(\hat{\imath}_1)] \, dt(\hat{\imath}_1) \\
    &\quad+ \Pr[t(\hat{\imath}_1) > m] \cdot \Pr\left[t(c) < \max \left\{\frac{1}{2}, t(\hat{\imath}_2)\right\} \mid t_{\M} > m, \, c \neq \emptyset\right] \\
    &= \int_0^{\frac{1}{2}} t(\hat{\imath}_1) \cdot \frac{t(\hat{\imath}_1)}{m} \, dt(\hat{\imath}_1) + (1-m)\left(1 - \int_{\frac{1}{2}}^{m} \frac{t(c)}{m} \, dt(c)\right) \\
    &= \, 1 - m  + \frac{(4m-3)^2}{24} + \frac{(1-m)^3}{6m} \\
    &\geq  \, 1 - m
\end{align*}
The first line follows as the listed disjoint events guarantee $\TT$ does not accept a candidate by time $m$: in the former event, $\TT$ is in \textsc{Ordinal-Branch} by the time both $\hat{\imath}_2$ and $c$ have arrived, and $\hat{\imath}_1$ is rejected before time $1/2$, yielding no accepted candidate before $m$. In the latter event, candidate $c$ arrives before any possible acceptance (before time $1/2$ or before both $\hat{\imath}_1$ and $\hat{\imath}_2$ arrive) and so since $\hat{\imath}_1$ also arrives after $m$, $\TT$ cannot accept any candidate before time $m$. The second equality follows from the independence of the arrival times. The third equality follows by evaluating the integral and rearranging.

Combining the above results, and substituting them back into \Cref{case-2-second-term-a} gives
\begin{align*}\label{case-2-second-term}
    \Pr\left[t(\TT(t, p, r)) > m, \, c \neq \emptyset \mid t_{\M} > m\right] \geq (1-m) \Pr[c \neq \emptyset \mid t_{\M} > m]. \tag{4}
\end{align*}
Plugging in \Cref{case-2-first-term} and \Cref{case-2-second-term} into \Cref{case-2-expression}, we have that for all $m \in (0, 1)$,
\begin{align*}
    \Pr[t(\TT(t, p, r)) > m \mid t_{\M} > m] &\geq (1-m) \Pr[c = \emptyset \mid t_{\M} > m] \\
    &+ (1-m) \Pr[c \neq \emptyset \mid t_{\M} > m] \\
    &= 1 - m,
\end{align*}
as desired.
\end{proof}

With \Cref{lem: pre-high-candidate-survival}, we are ready to prove \Cref{lem: high-candidate-robustness}.

\HighCandidateRobustness*

\begin{proof}
Since $\M \neq \emptyset$, we have $r(1) \in \M$. It follows that
\begin{align*}
    &\Pr[\TT(t, p, r) = r(1)] \\
    &= \int_0^1 f_{t_{\M}}(m) \cdot \Pr[\TT(t, p, r) = r(1) \mid t_{\M} = m] \, dm \\
    &= \int_0^1 |\M|(1-m)^{|\M| - 1} \cdot \Pr[\TT(t, p, r) = r(1) \mid t_{\M} = m] \, dm \\
    &= |\M| \int_0^1 (1-m)^{|\M| - 1} \cdot \Pr[t(\TT(t, p, r)) \geq m \mid t_{\M} = m] \\
    &\quad\cdot \Pr[\TT(t, p, r) = r(1) \mid t_{\M} = m, \, t(\TT(t, p, r)) \geq m]\, dm \\
    &\geq |\M| \int_0^1 (1-m)^{|\M|} \Pr\left[\TT(t, p, r) = r(1) 
    \biggm| \begin{gathered}
        t_{\M} = m \\
        t(\TT(t, p, r)) \geq m
    \end{gathered} \right]\, dm
\end{align*}
The first equality follows by the law of total probability. The second equality follows as $\Pr[t_{\M} \leq m] = 1 - (1-m)^{|\M|}$, so $f_{t_{\M}}(m) = |\M|(1-m)^{|\M| - 1}$. The third equality follows from properties of conditional probabilities and the fact that $r(1) \in \M$ requires that, for $\TT$ to accept $r(1)$, it cannot accept a candidate before $t_{\M}$. The final line follows as $\Pr[t(\TT(t, p, r)) \geq m \mid t_{\M} = m] = \Pr[t(\TT(t, p, r)) > m \mid t_{\M} > m] \geq 1 - m$, where equality follows as $\TT$ observes the same distribution of histories strictly before $m$ under each conditioning and that under $t_{\M} > m$, no candidate arrives at exactly $m$ with positive probability; the inequality follows from \Cref{lem: pre-high-candidate-survival}. 

We now consider the resulting integral expression. A key observation is that it depends only on $|\M|$ and the thresholds $\tau_H$ of $\TT$. Conditional on $t_{\M} = m$, whether $\TT$ accepts a candidate strictly before $m$ depends only on candidates outside $\M$. Thus, further conditioning on the event $\{t(\TT(t, p, r)) \geq m\}$ does not change the conditional arrival distribution of candidates in $\M$. Furthermore, at the first arrival of a candidate in $\M$, $\TT$ enters (and remains in) \textsc{High-Branch}, whose decisions depend only on the thresholds $\tau_H$ and the arrival times and relative order of candidates in $\M$; the conditional distribution of these times and relative order depends only on $\M$ and $m$. Thus, the integrand depends only on $\M$, $m$, and $\tau_H$, and the integral depends only on $|\M|$ and $\tau_H$. Thus, we denote this integral by $S_{|\M|}(\tau_H)$ and work to bound it in the following lemmas.
\end{proof}

When there are many high candidates, the first fourteen are likely to arrive before their thresholds, after which \textsc{High-Branch} uses the fixed threshold $1/4$. \Cref{many-high-candidate-helper} uses this comparison to bound $S_{|\M|}(\tau_H)$ for $|\M| \geq 140$. For the remaining cases, \Cref{low-high-candidate-helper} gives an exact recurrence that accounts for the individually chosen thresholds.

\begin{lemma}\label{S-term-bound}
For all $|\M| \geq 1$, $S_{|\M|}(\tau_H) > 0.306$.
\end{lemma}

To prove the above lemma, we split our analysis into large $|\M|$ and small $|\M|$. 
\begin{lemma}\label{many-high-candidate-helper}
For all $|\M| \geq 140$, $S_{|\M|}(\tau_H) > 0.306$.
\end{lemma}

\begin{proof}
Let $X := \left|\left\{i \in \M: t(i) < \frac{3}{20} \right\}\right|$ denote the number of candidates in $\M$ that arrive before time $\frac{3}{20}$. Recall that by definition, $E_{1/4, |\M|} = 1$ indicates that the $\frac{1}{4}$-threshold rule applied to candidates in $\M$ selects $r(1)$. We have

\begin{align*}
    &S_{|\M|}(\tau_H) \\
    &= |\M| \int_0^1 (1-m)^{|\M|} \Pr\left[\TT(t, p, r) = r(1) 
    \biggm| \begin{gathered}
        t_{\M} = m \\
        t(\TT(t, p, r)) \geq m
    \end{gathered} \right]\, dm \\
    &\geq |\M| \int_0^1 (1-m)^{|\M|} \Pr\left[E_{1/4, |\M|} = 1, \, X \geq 14 
    \biggm| \begin{gathered}
        t_{\M} = m \\
        t(\TT(t, p, r)) \geq m
    \end{gathered} \right]\, dm \\
    &= |\M| \int_0^1 (1-m)^{|\M|} \Pr\left[E_{1/4, |\M|} = 1, \, X \geq 14 
    \mid t_{\M} = m \right]\, dm \\
    &= |\M| \int_0^1 (1-m)^{|\M| - 1} \left(
    \begin{gathered}
        \Pr\left[E_{1/4, |\M|} = 1, \, X \geq 14 \mid t_{\M} = m \right] \\
        - m \Pr\left[E_{1/4, |\M|} = 1, \, X \geq 14 \mid t_{\M} = m \right]
    \end{gathered} \right) \, dm \\ 
    &\geq |\M| \int_0^1 (1-m)^{|\M| - 1} \left(
    \begin{gathered}
        \Pr\left[E_{1/4, |\M|} = 1 \mid t_{\M} = m \right] \\
        - \Pr\left[E_{1/4, |\M|} = 1, \, X \leq 13 \mid t_{\M} = m \right] - m
    \end{gathered}
    \right) \, dm \\    
    &\geq |\M| \int_0^1 (1-m)^{|\M| - 1} \left(\Pr\left[E_{1/4, |\M|} = 1 \mid t_{\M} = m \right] - \Pr\left[X \leq 13 \mid t_{\M} = m \right] - m\right)\, dm \\
    &= \int_0^1 f_{t_{\M}}(m) \left(\Pr\left[E_{1/4, |\M|} = 1 \mid t_{\M} = m \right] - \Pr\left[X \leq 13 \mid t_{\M} = m \right] - m\right) \, dm \\
    &= \Pr[E_{1/4, |\M|} = 1] - \Pr[X \leq 13] - \mathbb{E}[t_{\M}] \\
    &= q_{|\M|}\left(\frac{1}{4}\right) - \Pr[X \leq 13] - \frac{1}{|\M| + 1} \\
    &\geq \frac{1}{4} \log 4 - \frac{1}{|\M| + 1} - \sum_{k=0}^{13} \binom{|\M|}{k} \left(\frac{3}{20}\right)^{k} \left(\frac{17}{20}\right)^{|\M| - k} 
\end{align*}
The first line follows by the definition of $S_{|\M|}$. The second line follows as when $X \geq 14$, $\TT$ rejects the first $14$ candidates in $\M$ as they arrive before time $3/20$. Since $\tau_H(j) > 3/20$ for all $j$ and $\tau_H(j) = 1/4$ for all $j \geq 15$, it follows that under the conditioning, $\{E_{1/4, |\M|} = 1, \, X \geq 14\} \subseteq \{\TT(t, p, r) = r(1)\}$. The third line follows as conditional on $t_{\M} = m$, the event $\{ t(\TT(t, p, r)) \geq m\}$ depends only on arrivals of candidates not in $\M$ before time $m$, which is independent of $E_{1/4, |\M|}$ and $X$ which depend only on arrivals of candidates in $\M$. The fourth line follows by expanding a $1-m$ factor. The fifth line follows by partitioning the event $E_{1/4, |\M|}$ according to the disjoint events $X \geq 14$ and $X \leq 13$ and the trivial upper bound $\Pr\left[E_{1/4, |\M|} = 1, \, X \geq 14 \mid t_{\M} = m \right] \leq 1$. The sixth line follows by the upper bound $\Pr\left[E_{1/4, |\M|} = 1, \, X \leq 13 \mid t_{\M} = m \right] \leq \Pr\left[X \leq 13 \mid t_{\M} = m \right]$. The seventh line follows from recognizing $f_{t_M}(m) = |\M|(1-m)^{|\M| - 1}$. The eighth line follows from the law of total probability applied to the first two terms and recognizing the third as an expectation. The ninth line follows by the definition of the $q$ function and the fact that $t_{\M}$ is the minimum of $|\M|$ independent uniform arrival times. The final line follows by applying \Cref{secretary-bound}(i) to the first term and using $X \sim \mathrm{Binomial}\left(|\M|, \frac{3}{20}\right)$ for the second term.

Note that the resulting bound is increasing in $|\M|$. Since for $|\M| = 140$, we have
\begin{align*}
    S_{140}(\tau_H) \geq \frac{1}{4} \log 4 - \frac{1}{140 + 1} - \sum_{k=0}^{13} \binom{140}{k} \left(\frac{3}{20}\right)^{k} \left(\frac{17}{20}\right)^{140 - k} > 0.306
\end{align*}
it follows that for all $|\M| \geq 140$, $S_{|\M|}(\tau_H) > 0.306$, as desired.
\end{proof}

We now derive the exact expression used to evaluate
$S_{|\M|}(\tau_H)$ for $1 \leq |\M| \leq 139$.

\begin{lemma}\label{low-high-candidate-helper}
Define $f_1(u) := 1 - u$ and for $j \geq 1$, 
\begin{align*}
    f_{j+1}(u) = \int_0^u \left(j - \mathbf{1}\{s \geq \tau_H(j)\}\right) f_j(s) \, ds.
\end{align*}
For every $|\M| \geq 1$, $S_{|\M|}(\tau_H) = \sum_{j=1}^{|\M|} \dbinom{|\M| - 1}{j-1} \int_{\tau_H(j)}^1 (1-u)^{|\M| - j} f_j(u) \, du$.
\end{lemma}

\begin{proof}
For ease of reference, let $i_1, \dots, i_{|\M|}$ represent the candidates in $\M$ sorted by arrival order, so that $t_{\M} = t(i_1) < t(i_2) < \dots < t(i_{|\M|})$. We further let $R_j$ denote the event that $\TT$'s \textsc{High-Branch} (which is run from $t_{\M}$) rejects its first $j$ candidates: 
\begin{align*}
    R_j = \bigcap_{k=1}^{j} \left(\{t(i_k) < \tau_H(k)\} \, \cup \, \left\{ r^{-1}(i_k) > \min_{1 \leq \ell \leq k} r^{-1}(i_{\ell}) \right\} \right).
\end{align*}
The inner expression implies that for each candidate $k \in [j]$, $i_k$ either arrives before its corresponding threshold or is not best-so-far, and thus is not accepted in \textsc{High-Branch}. By convention, for $j = 0$, the rejection condition is vacuous, so $\mathbf{1}\{R_0\} = 1$.

We now rewrite the expression for $S_{|\M|}(\tau_H)$. We have
\begin{align*}
    &S_{|\M|}(\tau_H) \\
    &= |\M| \int_0^1 (1-m)^{|\M|} \Pr\left[\TT(t, p, r) = r(1) 
    \biggm| \begin{gathered}
        t_{\M} = m \\
        t(\TT(t, p, r)) \geq m
    \end{gathered} \right]\, dm \\
    &= |\M| \int_0^1 (1-m)^{|\M|} \sum_{j=1}^{|\M|} \Pr\left[
    R_{j-1}, \, i_j = r(1), \, t(i_j) \geq \tau_H(j) \biggm| \begin{gathered}
        t_{\M} = m \\
        t(\TT(t, p, r)) \geq m
    \end{gathered} \right]\, dm \\
    &= |\M| \int_0^1 (1-m)^{|\M|} \sum_{j=1}^{|\M|} \Pr\left[
    R_{j-1}, \, i_j = r(1), \, t(i_j) \geq \tau_H(j) \mid t_{\M} = m  \right]\, dm \\
    &= \int_0^1 (1-m) f_{t_{\M}}(m) \sum_{j=1}^{|\M|} \Pr\left[
    R_{j-1}, \, i_j = r(1), \, t(i_j) \geq \tau_H(j) \mid t_{\M} = m  \right] \, dm \\
    &= \sum_{j=1}^{|\M|} \mathbb{E}\left[(1 - t_{\M}) \mathbf{1}\{R_{j-1}\} \mathbf{1}\{i_j = r(1)\} \mathbf{1}\{t(i_j) \geq \tau_H(j)\}\right] \\
    &= \sum_{j=1}^{|\M|} \mathbb{E}\left[(1 - t(i_1)) \mathbf{1}\{R_{j-1}\} \mathbf{1}\{i_j = r(1)\} \mathbf{1}\{t(i_j) \geq \tau_H(j)\}\right].    
\end{align*}
The first line follows by the definition of $S_{|\M|}(\tau_H)$. The second line follows as on the conditional, the first arrival in $\M$ causes $\TT$ to switch to \textsc{High-Branch}, where it accepts $r(1)$ as the $j$th arrival in $\M$ when all of $R_{j-1}$, $i_j = r(1)$, $t(i_j) \geq \tau_H(j)$ (which are disjoint across $j$) hold. The third line follows as conditional on $t_{\M} = m$, the event $\{ t(\TT(t, p, r)) \geq m\}$ depends only on arrivals of candidates not in $\M$ before time $m$, and thus so conditioning on this event also does not change the conditional arrival distribution of candidates in $\M$. The fourth line folows as $f_{t_{\M}}(m) = |\M| (1-m)^{|\M| - 1}$. The fifth line follows by the linearity of expectation and by interpreting the integral as an expected value. The final line follows from the definition $t_{\M} = t(i_1)$. 

We now show by induction that the recursively defined functions $f_j$ satisfy, for all $1 \leq j \leq |\M|$ and $0 < u < 1$, 
\begin{align*}\label{recursive-f-property}
    \mathbb{E}\left[(1 - t(i_1)) \mathbf{1}\{R_{j-1}\} \mid t(i_j) = u\right] = \frac{f_j(u)}{u^{j-1}}. \tag{1}
\end{align*}
For $j = 1$, we have $\mathbb{E}\left[(1 - t(i_1)) \mathbf{1}\{R_{0}\} \mid t(i_1) = u\right] = 1-u = f_1(u)$ by definition. Suppose now that the above holds for some $1 \leq j < |\M|$. We have
\begin{align*}
    &\mathbb{E}\left[(1 - t(i_1)) \mathbf{1}\{R_{j}\} \mid t(i_{j+1}) = u\right] \\
    &= \int_0^u f_{t(i_j)\mid t(i_{j+1})}(s) \mathbb{E}\left[(1 - t(i_1)) \mathbf{1}\{R_{j}\} \mid t(i_j) = s, \, t(i_{j+1}) = u\right] \, ds \\    
    &= \int_0^u \frac{js^{j-1}}{u^j}\mathbb{E}\left[(1 - t(i_1)) \mathbf{1}\{R_{j}\} \mid t(i_j) = s, \, t(i_{j+1}) = u\right] \, ds \\
    &= \int_0^u \frac{js^{j-1}}{u^j} \left(1 - \frac{\mathbf{1}\{ s \geq \tau_H(j)\}}{j}\right)\mathbb{E}\left[(1 - t(i_1)) \mathbf{1}\{R_{j-1}\} \mid t(i_j) = s, \, t(i_{j+1}) = u\right] \, ds \\
    &= \int_0^u \frac{js^{j-1}}{u^j} \left(1 - \frac{\mathbf{1}\{ s \geq \tau_H(j)\}}{j}\right)\mathbb{E}\left[(1 - t(i_1)) \mathbf{1}\{R_{j-1}\} \mid t(i_j) = s \right] \, ds \\
    &= \int_0^u \frac{js^{j-1}}{u^j} \left(1 - \frac{\mathbf{1}\{ s \geq \tau_H(j)\}}{j}\right) \frac{f_j(s)}{s^{j-1}} \, ds \\
    &= \frac{1}{u^j} \int_0^u \left(j - \mathbf{1}\{ s \geq \tau_H(j)\}\right) f_j(s) \, ds \\
    &= \frac{f_{j+1}(u)}{u^j}.
\end{align*}
The first equality follows by the law of total expectation. The second equality follows as conditional on $t(i_{j+1}) = u$, the time $t(i_j)$ is the maximum of $j$ independent uniforms on $(0, u)$, so $\Pr[t(i_j) \leq s \mid t(i_{j+1}) = u] = \left(\frac{s}{u}\right)^j$ for $0 < s < u$; taking the derivative yields $f_{t(i_j) \mid t(i_{j+1})}(s) = \frac{js^{j-1}}{u^j}$. The third equality follows as the relative rank of $i_j$ among $\{i_1, \dots, i_j\}$ is uniform on $\{1, \dots, j\}$ and is independent of the previous relative rankings and arrival times; furthermore, a rejection at $R_{j}$ yields the additional factor $1 - \frac{\mathbf{1}\{ s \geq \tau_H(j)\}}{j}$: candidate $i_j$ is rejected unless it arrives after $\tau_H(j)$ and is best-so-far. The fourth equality follows as conditional on $t(i_j) = s$, conditioning on a later candidate $t(i_{j+1}) = u$ does not affect the earlier arrival times and relative ordering of the first $j$ candidates. The fifth equality applies the induction hypothesis. 

Finally, we have
\begin{align*}
    S_{|\M|}(\tau_H) &= \sum_{j=1}^{|\M|} \mathbb{E}\left[(1 - t(i_1)) \mathbf{1}\{R_{j-1}\} \mathbf{1}\{i_j = r(1)\} \mathbf{1}\{t(i_j) \geq \tau_H(j)\}\right] \\
    &= \sum_{j=1}^{|\M|} \int_{\tau_H(j)}^1 \Pr[i_j = r(1) \mid t(r(1)) = u] \cdot \mathbb{E}\left[(1 - t(i_1)) \mathbf{1}\{R_{j-1}\} \mid t(r(1)) = u, \, i_j = r(1)\right] \, du \\
    &= \sum_{j=1}^{|\M|} \int_{\tau_H(j)}^1 \Pr[i_j = r(1) \mid t(r(1)) = u] \cdot \mathbb{E}\left[(1 - t(i_1)) \mathbf{1}\{R_{j-1}\} \mid t(i_j) = u\right] \, du \\
    &= \sum_{j=1}^{|\M|} \int_{\tau_H(j)}^1 \binom{|\M|-1}{j-1} u^{j-1} (1-u)^{|\M| - j} \frac{f_j(u)}{u^{j-1}} \, du \\
    &= \sum_{j=1}^{|\M|} \binom{|\M|-1}{j-1} \int_{\tau_H(j)}^1 (1-u)^{|\M| - j} f_j(u) \, du
\end{align*}
The first line follows from the above formulas. The second equality follows by conditioning on $t(r(1)) = u$, with density $1$, and on the event $i_j = r(1)$. On these events, $u = t(i_j) \geq \tau_H(j)$, giving the integral bounds. The third equality follows as under both conditionings, the preceding arrival times are order statistics of $j-1$ independent uniforms on $(0, u)$ with an independent, uniformly random relative ordering. Furthermore, the integrand depends only on these times and relative ordering. The fourth equality follows by applying \Cref{recursive-f-property} to the second term and noting that for the first term, conditional on $t(r(1)) = u$, each of the other $|\M| - 1$ candidates arrives before $u$ independently with probability $u$, yielding $\Pr[i_j = r(1) \mid t(r(1)) = u] = \binom{|\M|-1}{j-1} u^{j-1} (1-u)^{|\M| - j}$.
\end{proof}

\begin{proof}[Completing the Proof of \Cref{lem: high-candidate-robustness}]
For $1 \leq |\M| \leq 139$, we evaluate the recurrence and expression for $S_{|\M|}(\tau_H)$ from \Cref{low-high-candidate-helper}. This verifies $S_{|\M|}(\tau_H) > 0.306$.\footnote{See our
\href{https://github.com/dyang5/Unifying-LP-Framework-for-Secretary-with-Predictions}
{GitHub repository} for the code.} Combining this with \Cref{many-high-candidate-helper} gives \Cref{S-term-bound}: when $|\M| \geq 1$, $S_{|\M|}(\tau_H) > 0.306$.

Putting everything together, we have that for all $n \geq 3$, $r$, and $p \in \P(r)$ such that $\M \neq \emptyset$,
\begin{align*}
    \Pr[\TT(t, p, r) = r(1)] &\geq S_{|\M|}(\tau_H) > 0.306
\end{align*}
which proves \Cref{lem: high-candidate-robustness}.
\end{proof}

\begin{proof}[Proof of \Cref{thm: main-robustness-IPM}]
When the predictions are correct, i.e. $p = \rho(r, \pi)$, $\TT$ remains in \textsc{Consistency} until it accepts $\hat{\imath}_1 = r(1)$, and so it is $1$-consistent. For the robustness, \Cref{lem: no-high-candidate-robustness} and \Cref{lem: high-candidate-robustness} show that $\TT$ is $0.306$-robust.
\end{proof}

\subsection{Omitted Proofs from \texorpdfstring{\cref{subsec: instance predictions impossibility}}{Section \getrefnumber{subsec: instance predictions impossibility}}}
\label{subsec: omitted proofs from instance predictions impossibility}

\paragraph{Family of hard instances.}
The hard instances contain high candidates whose true qualities exceed every predicted quality; all remaining candidates have qualities matching the prediction. Thus, the arrival of a high candidate reveals that the prediction is incorrect; furthermore, before the first high candidate arrives, the observed history is compatible with a fully correct prediction, so $1$-consistency forces the algorithm to wait for the predicted best candidate and accept it if it arrives.

Each instance has the same offline prediction, a predicted ordering $(\hat{\imath}_1, \dots, \hat{\imath}_n) = (1, \dots, n)$ of the candidates from best to worst, with $n \geq 26$. 

For each $k \in \{0, \dots, 25\}$, choose $\M$ uniformly among the $k$-element subsets of $[n]$, representing the set of high candidates. Conditional on the choice of $\M$, choose the true ranking $r$ uniformly among rankings satisfying $\{r(1), \dots, r(k)\} = \M$, with $r(k+1) < \dots < r(n)$. Thus, the high candidates have a uniformly random relative order, while the remaining candidates retain their predicted order. We define the online predictions $\hat{q}$ by
\begin{align*}
    \hat{q}(i, j) = \begin{cases}
        \succ & i \in \M \text{ or } i < j \\
        = & i \notin \M \text{ and } i = j \\
        \prec & i \notin \M \text{ and } i > j 
    \end{cases}
\end{align*}
The hard-instance family consists of all resulting pairs $(r,p)$, where $p=(1,\dots,n,\hat q)$, and the case $k=0$ gives the correct prediction with ranking $r = (1, \dots, n)$. We note that the randomization ensures that a high candidate’s identity does not reveal a predetermined rank among the high candidates.

\paragraph{LP Variables.} We now define the variables and coefficients of this LP. We first define the event $E_{t, j}$, where the current candidate is a high candidate, best-so-far, and exactly $j$ high candidates arrived before it:
\begin{equation}\label{lp:record-event}
E_{t,j} = \left\{\begin{gathered}
    \pi(t)\in \M, \quad |\M \cap \{\pi(1), \dots, \pi(t-1) \}| = j,\\
    r^{-1}(\pi(t)) < r^{-1}(\pi(s)) \quad \forall s < t
\end{gathered}\right\}.
\end{equation}

We index the LP states by $\mathcal{S}_n = \{(t, j): 1 \leq t \leq n, \, 0 \leq j \leq \min\{24, t-1\}\}$. For every $(t,j) \in \mathcal{S}_n$, the event $E_{t,j}$ has positive probability on an instance with $k=j+1$ high candidates. Furthermore, for any $k$ under which $E_{t,j}$ has positive probability, the conditional distribution of the observed history given $E_{t,j}$ is independent of $k$: conditional on $E_{t,j}$, the ordered identity prefix, the positions of the $j$ earlier high candidates, and their relative order are jointly uniform over their possible choices.  These choices determine the observed history, and their distribution is the same for every compatible $k$. Thus, in the following variables and coefficients, we suppress conditioning on $|\M| = k$ when conditioning on $E_{t, j}$. 

Throughout this section, unless otherwise stated, probabilities and expectations are taken over the random hard instance $(r, p)$ generated above, for a fixed number of high candidates, and the independent uniformly random arrival order $\pi$. Furthermore, all state indices in this section range over $\mathcal{S}_n$.

For $k \geq 1$, $r(1)$ is necessarily a high candidate and belongs to $\M$. Thus, accepting $r(1)$ requires accepting a high candidate that is best-so-far. We express the probabilities of these acceptance events using the history variables from $LP(\mathcal{P}, 1)$ in \Cref{sec:LP}. 

Given a feasible solution $(\mathbf{x}, \beta)$ to $LP(\mathcal{P}, 1)$, define for each $(t, j)$, the primal variable
\begin{equation}\label{primal-variables-upper-bound-lp}
\begin{split}
    x_{t, j} &:= \mathbb{E}[x_{H(r, \pi, p, t)} \mid E_{t, j}]
\end{split}
\end{equation} 
For history variables induced by an algorithm, this is its probability of accepting the candidate at position $t$, conditional on $E_{t,j}$.

\paragraph{LP Coefficients.} We also define and calculate a number of coefficients to make the LP formulation more concise.

Let $w_{t,j}^{k}$ be the probability that $r(1)$ arrives at $t$ with $j$ earlier high candidates, on the hard instance with $k \in \{1, \dots, 25\}$ high candidates:
\begin{equation}\label{primal-coefficient-w}
    w_{t, j}^k := \Pr[\pi(t) = r(1), \, E_{t, j}] = \frac{1}{k} \frac{\binom{t-1}{j}\binom{n-t}{k-j-1}}{\binom{n}{k}}
\end{equation}
Let $A_{t,j \to t', j'}$ for $t' > t$, $j' > j$, be the probability of $E_{t, j}$ conditional on $E_{t', j'}$: 
\begin{equation}\label{primal-coefficient-a}
    A_{t,j \to t', j'} := \Pr[E_{t, j} \mid E_{t', j'}] = \frac{1}{j+1}\frac{\binom{t-1}{j}\binom{t'-t-1}{j'-j-1}}{\binom{t' - 1}{j'}}
\end{equation}
Finally, we define a term that represents the behavior enforced by $1$-consistency. Recall that by construction, until the first high candidate arrives, there is no contradiction to the prediction. In particular, for any of the constructed hard instances with $\M \neq \emptyset$ and arrival order $\pi$, before $t_{\M} := \min_{i \in \M} \pi^{-1}(i)$, the algorithm observes the same history on any hard instance as it does on the correct instance having ranking $(1, \dots, n)$ on the same arrival order. By $1$-consistency, the algorithm must reject any candidate other than $\hat{\imath}_1$, and accept $\hat{\imath}_1$ if it arrives before $t_{\M}$. 

We let $F_{t, j}$ represent the probability that $\hat{\imath}_1$ arrives before $t_{\M}$, causing this forced behavior, conditional on $E_{t, j}$:
\begin{equation}\label{forced-term}
    F_{t, j} := \Pr[\pi^{-1}(\hat{\imath}_1) < t_{\M} \mid E_{t, j}] = \frac{t-j-1}{n(j+1)}
\end{equation}

These give rise to the following LP and its dual, which we show in \Cref{lem:history-lp-specialization} is a specialization of the general LP framework in \Cref{sec:LP}.

\begin{table}[ht]
    \centering
    \caption{Primal and dual for family of hard instances}
    \label{tab:instance-primal-dual}
    \small
    \begin{tabular}{@{}p{0.48\textwidth} p{0.48\textwidth}@{}}
        \toprule
        \textbf{Primal LP} & \textbf{Dual LP} \\
        \midrule
        $\begin{aligned}[t]
            \max\quad
            & \beta \\
            \text{s.t.}\quad
            & \sum_{t,j}
                w^k_{t,j}x_{t,j}\geq\beta
                \quad (k\in[25]), \\
            & x_{t,j}
                +\sum_{\substack{t'<t\\j'<j}}
                    A_{t',j'\to t,j}x_{t',j'} \\
            & \qquad
                +F_{t,j}\le1
                \quad (t,j), \\[6pt]
            & \beta\ge0,\qquad x_{t,j}\ge0.
        \end{aligned}$
        &
        $\begin{aligned}[t]
            \min\quad
            & \sum_{t,j}
                (1-F_{t,j})\mu_{t,j} \\
            \text{s.t.}\quad
            & \sum_{k=1}^{25}\lambda_k\ge1, \\
            & \mu_{t,j}
                +\sum_{\substack{t'>t\\j'>j}}
                    A_{t,j\to t',j'}\mu_{t',j'} \\
            & \qquad
                \geq\sum_{k=1}^{25}w^k_{t,j}\lambda_k
                \quad (t,j), \\[6pt]
            & \lambda_k\ge0,\qquad\mu_{t,j}\ge0.
        \end{aligned}$ \\
        \bottomrule
    \end{tabular}
\end{table}

\begin{lemma}\label{lem:history-lp-specialization}
Every feasible solution $(\mathbf{x}, \beta)$ to $LP(\mathcal{P}, 1)$ induces a feasible solution to the above LP with objective value $\beta$.
\end{lemma}

\begin{proof}[Proof of \Cref{lem:history-lp-specialization}]
Let $(\mathbf x,\beta)$ be feasible for $LP(\mathcal P,1)$, and define $x_{t,j}$ by \Cref{primal-variables-upper-bound-lp}. We verify the primal constraints of the above LP. 

In the following calculation, all sums range over states $(t,j) \in \mathcal{S}_n$ with $w_{t,j}^k > 0$. For every $k \in [25]$, we have that
\begin{align*}
    \sum_{t, j} w^k_{t,j}x_{t,j} &= \sum_{t, j} \Pr[\pi(t) = r(1), E_{t, j}] \mathbb{E}[x_{H(r, \pi, p, t)} \mid E_{t, j}] \\
    &= \sum_{t, j} \Pr[\pi(t) = r(1), E_{t, j}] \mathbb{E}[x_{H(r, \pi, p, t)} \mid \pi(t) = r(1), \, E_{t, j}] \\
    &= \sum_{t, j} \mathbb{E}[\mathbf{1}\{\pi(t) = r(1), \, E_{t, j}\} x_{H(r, \pi, p, t)}] \\
    &= \mathbb{E}\left[\sum_{t, j} \mathbf{1}\{\pi(t) = r(1), \, E_{t, j}\} x_{H(r, \pi, p, t)}\right] \\    
    &= \mathbb{E}[x_{H(r, \pi, p, \pi^{-1}(r(1)))}] \\
    &= \mathbb{E}_{r, p}\left[\frac{1}{n!} \sum_{\pi \in \Pi} x_{H(r, \pi, p, \pi^{-1}(r(1)))}\right] \\
    &\geq \beta.
\end{align*}
The first line follows by substituting the definitions of $x_{t, j}$ and $w^k_{t, j}$. The second line follows as the additional conditioning of $\pi(t) = r(1)$ preserves the conditional distribution of the observed history through $t$, given $E_{t,j}$. The third line follows from properties of conditional expectations. The fourth line follows by the linearity of expectation. The fifth line follows by partitioning the arrival of $r(1)$ by its position and the number of earlier high candidates. The sixth line follows as the arrival order is uniform. The final line follows as $\mathbf{x}$ is feasible and satisfies the robustness constraint of $LP(\mathcal P,1)$ for every hard instance $(r,p)$.

Next, fix $(t, j) \in \mathcal{S}_n$. In the following calculation, the predecessor sums include only terms with $A_{t',j'\to t,j}>0$.
\begin{align*}
    &x_{t,j} +\sum_{\substack{t'<t\\j'<j}} A_{t',j'\to t,j}x_{t',j'} + F_{t, j} \\
    &= \mathbb{E}[x_{H(r, \pi, p, t)} \mid E_{t, j}] + \sum_{\substack{t'<t\\j'<j}} A_{t',j'\to t,j}\mathbb{E}[x_{H(r, \pi, p, t')} \mid E_{t', j'}] + F_{t, j} \\
    &= \mathbb{E}[x_{H(r, \pi, p, t)} \mid E_{t, j}] + \sum_{\substack{t'<t\\j'<j}} A_{t',j'\to t,j}\mathbb{E}[x_{H(r, \pi, p, t')} \mid E_{t, j}, \, E_{t', j'}] + F_{t, j} \\
    &= \mathbb{E}\left[x_{H(r, \pi, p, t)} + \sum_{\substack{t'<t\\j'<j}}\mathbf{1}\{E_{t', j'}\} x_{H(r, \pi, p, t')} + \mathbf{1}\{\pi^{-1}(\hat{\imath}_1) < t_{\M}\} \Biggm| E_{t, j} \right] \\
    &= \mathbb{E}\left[x_{H(r, \pi, p, t)} + \sum_{\substack{t'<t\\j'<j}}\mathbf{1}\{E_{t', j'}\} x_{H(r, \pi, p, t')} + \mathbf{1}\{\pi^{-1}(\hat{\imath}_1) < t_{\M}\} x_{H(r, \pi, p, \pi^{-1}(\hat{\imath}_1))} \Biggm| E_{t, j} \right] \\    
    &\leq \mathbb{E}\left[\sum_{t' = 1}^t x_{H(r, \pi, p, t')} \mid E_{t, j} \right] \\
    &\leq 1.
\end{align*}
The first line follows by substituting the definition of $x_{t, j}$. The second line follows as additionally conditioning on $E_{t, j}$ preserves the conditional history distribution through $t' < t$. The third line follows by substituting the definition of $F_{t, j}$ and $A_{t',j'\to t,j}$ and applying the linearity of expectation. The fourth line follows as on the event $\{\pi^{-1}(\hat{\imath}_1) < t_{\M}\}$, $x_{H(r, \pi, p, \pi^{-1}(\hat{\imath}_1))} = 1$ due to consistency on the correct instance with $k=0$ and the feasibility of $(\mathbf{x}, \beta)$ for $LP(\P, 1)$. The fifth line follows as the first two terms correspond to distinct arrival positions and the final term corresponds to behavior forced by $1$-consistency. The final inequality follows from $\mathbf{x}$ satisfying the path constraint of $LP(\mathcal P,1)$.

Thus, the constructed solution is feasible for the above primal LP and has objective value $\beta$.
\end{proof}

We now prove \Cref{thm: ordinal-upper-bound-IPM}. The key ingredient is to invoke weak duality and exhibit a feasible dual solution with dual objective below $0.307$.

\OrdinalUpperBoundIPM*

\begin{proof}
Set $n = 500$. By \Cref{lem:feasible-to-alg}, a $1$-consistent, $\beta$-robust algorithm in this prediction model induces a feasible solution to $LP(\mathcal P,1)$. By \Cref{lem:history-lp-specialization}, this induces a feasible solution to the primal with objective $\beta$. By weak duality, it suffices to construct a feasible solution to the dual with objective strictly below $0.307$.

We first choose the dual weights $\lambda_k = $ $0.251$, $0.547$, $0.017$, $0.084$, $0.089$, $0.01$, and $0.002$ for $k = $ $1$, $4$, $5$, $11$, $12$, $24$, and $25$, respectively (all other weights are $0$). We define the remaining dual variables backward in $t$. For $t = n$, we set 
\[
    \mu_{n,j}=\sum_{k=1}^{25}w^k_{n,j}\lambda_k.
\]
For $t = n-1, \dots, 1$, we set
\[
    \mu_{t,j} = \max\left\{0, \sum_{k=1}^{25} w_{t, j}^k \lambda_k - \sum_{t' > t, j' > j} A_{t, j \to t', j'} \mu_{t', j'}\right\}.
\]
so that $\mu_{t,j}$ is the smallest nonnegative value satisfying the dual constraint indexed by $t,j$, given the variables at later positions; this process specifies each dual variable uniquely, as the right-hand side depends only on previously defined dual variables.

By construction, the dual variables satisfy
\begin{align*}
    \mu_{t,j} + \sum_{\substack{t'>t, j'>j}} A_{t,j\to t',j'} \mu_{t',j'} &= \max\left\{\sum_{\substack{t'>t, j'>j}} A_{t,j\to t',j'} \mu_{t',j'}, \sum_{k=1}^{25} w_{t, j}^k \lambda_k \right\} \\
    &\geq \sum_{k=1}^{25} w_{t,j}^k \lambda_k
\end{align*}
and $\sum_{k=1}^{25} \lambda_k = 1$ and are nonnegative, so they form a dual feasible solution. The dual objective value is less than $0.307$.\footnote{See our
\href{https://github.com/dyang5/Unifying-LP-Framework-for-Secretary-with-Predictions}
{GitHub repository} for the code.}
\end{proof}

\subsection{Omitted Proofs from \texorpdfstring{\cref{sec:cardinal-to-ordinal-reduction}}{Section \getrefnumber{sec:cardinal-to-ordinal-reduction}}}
\label{subsec: omitted proofs from instance predictions cardinal impossibility}

We prove \cref{lem: reduction-cardinal-to-ordinal} in two steps. We first use the full ordinal instance and prediction to define a distribution over numerical realizations. We then construct a simulator that generates numerical inputs online and show that its probability of selecting the best candidate is close to that of the cardinal algorithm on those realizations.

\begin{definition}
    Let $\cF_d$ be a distribution over $d$-element subsets of an ordered set $X$, and let $V = \{v_1 < \dots < v_d\} \sim \cF_d$. 
    The distribution $\cF_d$ is $\epsilon$-order-statistics-indistinguishable ($\epsilon$-OSI) if $d_{TV}(V_I, V_J) \leq \epsilon$ for all $I, J \subseteq [d]$ with $|I| = |J|$, where $V_I = \{v_i: i \in I\}$.
\end{definition}

The following result guarantees the existence of such distributions with arbitrarily small error.
\begin{lemma}[Lemma $2.4$ of \cite{gravin2023online}]
    For any integer $d \geq 1$ and every $\epsilon > 0$, there exists a finitely-supported $\epsilon$-OSI distribution over $d$-subsets of $\mathbbm{N}$.
\end{lemma}

We now construct the distribution required for our reduction. Since there are at most $2n$ distinct actual and predicted values, it suffices to construct a distribution of $2n$ values. Fix an integer $T \geq 2$, and let $\cD_{2n}$ be a finitely supported $1/T$-OSI distribution over $2n$-element subsets of $\mathbbm{N}$. We sample $S = \{s_1 < \dots < s_{2n}\} \sim \cD_{2n}$, set $u_j = T^{s_j}$ for every $j \in [2n]$, and let $\cF_{2n}$ denote the distribution of $V = \{u_1 < \dots < u_{2n}\}$. 

We first show that this construction gives large gaps between successive values while preserving order-statistics indistinguishability. We refer the reader to \cref{sec: total variation distance} for the definition and properties of total variation distance used in the OSI construction.

\begin{lemma}\label{lem: constructed-osi-distribution-properties}
    The distribution $\cF_{2n}$ is finitely supported and $1/T$-OSI. Moreover, every set in its support satisfies $u_{j+1} \geq Tu_{j}$ for all $j \in [2n-1]$. 
\end{lemma}

\begin{proof}
First, $\cF_{2n}$ is finitely supported as $\cD_{2n}$ is finitely supported. We now show the $1/T$-OSI property of $\cF_{2n}$. For any finite set $A$, let $W(A) = \{T^a: a \in A\}$, so that $V = W(S)$. For any $I, J \subseteq [2n]$ with $|I| = |J|$, we have
\begin{align*}
    d_{TV}(V_I, V_J) &= d_{TV}(W(S_I), W(S_J)) \\
    &\leq d_{TV}(S_I, S_J) \\
    &\leq \frac{1}{T}
\end{align*}
where the first line follows as the function $a \mapsto T^a$ is strictly increasing and preserves ranks, the second line follows from the mapping property of total variation applied to $W$, and the final line follows from the fact that $\cD_{2n}$ is $1/T$-OSI.

Furthermore, for every $j \in [2n-1]$, we have
\begin{align*}
    u_{j+1} = T^{s_{j+1}} \geq T^{s_j + 1} = Tu_j
\end{align*}
where the inequality follows as $s_j, s_{j+1}$ are distinct integers.
\end{proof}

\paragraph{Realizing an arbitrary ordinal instance.} The following lemma gives the numerical assignment corresponding to an arbitrary ordinal instance $(r, p)$ and relates the cardinal algorithm's robustness to the probability of selecting the best candidate.

For the remainder of our analysis, we fix the distribution $\mathcal F_{2n}$ defined above. 

\begin{lemma}\label{lem: ordinal-to-cardinal-loss}
Fix $T \geq 2$. For every ordinal instance $(r, p)$ with $p \in \P(r)$, there is a distribution over numerical instances $(\hat{v}, v)$ that preserves all rankings and comparisons of $(r, p)$ such that every $\beta$-robust cardinal algorithm $\alg_c$ satisfies
\[
    \Pr[\alg_c(\pi, \hat{v}, v) = r(1)] \geq \beta - \frac{1}{T}.
\]
\end{lemma}

\begin{proof}
Fix an ordinal instance $(r, p)$ with $p \in \P(r)$. Let $\cQ(r, p)$ be the ordered set of distinct actual and predicted qualities specified by $(r, p)$, and let $a_i, \hat{a}_i \in \cQ(r, p)$ denote the actual and predicted qualities of candidate $i$. Furthermore, let $\ell_i := |\{q \in \cQ(r, p): q \leq a_i\}|$ and $\hat{\ell}_i := |\{q \in \cQ(r, p): q \leq \hat{a}_i\}|$ denote the positions of the corresponding qualities in increasing order. 

We sample $V = \{u_1, \dots, u_{2n}\} \sim \cF_{2n}$. We define a distribution over instances with $v_i = u_{\ell_i}$ and $\hat{v}_i = u_{\hat{\ell}_i}$ for all $i \in [n]$. 

It follows that
\begin{align*}
    \beta &\leq \mathbb{E}\left[\frac{v_{\alg_c(\pi, \hat{v}, v)}}{v_{r(1)}}\right] \\
    &\leq \mathbb{E}\left[ \mathbf{1}\{\alg_c(\pi, \hat{v}, v) = r(1)\}+ \frac{1}{T}\right] \\
    &= \Pr[\alg_c(\pi, \hat{v}, v) = r(1)] + \frac{1}{T}
\end{align*}
where the first line follows as $\alg_c$ is $\beta$-robust and the second line follows as $v_i \leq \frac{v_{r(1)}}{T}$ by \Cref{lem: constructed-osi-distribution-properties} and the fact that $\ell_i < \ell_{r(1)}$ for all $i \neq r(1)$. Rearranging gives the desired result.
\end{proof}

\paragraph{Ordinal Simulation.} We now present an ordinal simulator (\Cref{alg: instance prediction ordinal simulation}) that generates numerical inputs using only the information available to an ordinal algorithm and runs $\alg$ on those inputs. 

\begin{algorithm}[ht]
\caption{\textsc{Sim}: Ordinal Simulation for Instance Prediction Model}
\label{alg: instance prediction ordinal simulation}
\begin{algorithmic}[1]
    \Require Cardinal algorithm $\alg$, distribution $\cF_{2n}$, prediction $p$
    \Ensure The selected candidate
    \State Sample $V = \{u_1 < \dots < u_{2n}\} \sim \cF_{2n}$    
    \State $\tilde{V} \gets V_{[n]}$ \Comment{stores all distinct qualities that have arrived (predictions and values)}
    \State $m \gets n$ \Comment{number of distinct values}
    \State Set $\hat{v}_{\hat{\imath}_j}^{\text{sim}} \gets u_{n+1-j}$ for each $j \in [n]$
    \State Give $\hat{v}^{\text{sim}}$ to $\alg$ as the prediction, before any arrivals
    \For{timestep $t = 1, \dots, n$}
        \State Candidate $i = \pi(t)$ arrives, observe its relative rank and $(\hat{q}(i, j))_{j \in [n]}$
        \If{$\exists j \in [n]$ such that $\hat{q}(i, j)$ is $=$}
            \State $\tilde{v}_i \gets \hat{v}_{\hat{\imath}_j}^{\text{sim}}$
        \Else
            \State $m \gets m + 1$
            \State $\rho_t \gets$ rank of $i = \pi(t)$ among the distinct predicted and observed qualities, including $i$
            \State $J_t \gets [m] \setminus \{\rho_t\}$
            \If{$\Pr_{W \sim \cF_{2n}}[W_{J_t} = \tilde{V}] > 0$}
                \State Sample $\tilde{W} = \{\tilde{w}_1 < \dots < \tilde{w}_{2n}\} \sim
                    \left( \cF_{2n} \mid \tilde{W}_{J_t} = \tilde{V}\right)$
                \State $\tilde{v}_{i} \gets \tilde{w}_{\rho_t}$
            \Else
                \State Write $\tilde{V} = \{x_1 < \dots < x_{m-1}\}$, set 
                \begin{align*}
                    \tilde{v}_i \gets \begin{cases}
                        x_1/2 & \rho_t = 1 \\
                        (x_{\rho_{t} - 1} + x_{\rho_{t}})/2 & 1 < \rho_t < m \\
                        x_{m-1} + 1 & \rho_t = m
                    \end{cases}
                \end{align*}
            \EndIf
            
            \State $\tilde{V} \gets \tilde{V} \cup \{\tilde{v}_{i}\}$
        \EndIf
        \State Give candidate $i$ arriving with value $\tilde{v}_i$ to the running instance of $\alg$
        \If{the running instance of $\alg$ accepts $i$}
            \State \Return $i$
        \EndIf
    \EndFor
    \State \Return $\emptyset$
\end{algorithmic}
\end{algorithm}

The key to our argument will be to bound the loss of the simulator compared to the cardinal algorithm $\alg_c$ on the corresponding cardinal instances. In the following lemma, $(\hat{v}, v)$ is the numerical realization defined in \Cref{lem: ordinal-to-cardinal-loss}.
\newcommand{\Sim}{\textsc{Sim}}
\begin{lemma}\label{lem: cardinal-to-ordinal-sim}
For every cardinal algorithm $\alg$ and ordinal ranking $(r, p)$ with $p \in \P(r)$, $\Sim$ satisfies
\[
    \Pr[\alg(\pi, \hat{v}, v) = r(1)] \leq \Pr[\Sim(\pi, p, r) = r(1)] + \frac{n}{T}
\]
\end{lemma}

To prove the above result, we will need the following lemma, which compares the simulator's stored values with the sample used in the numerical realization.

\begin{lemma}\label{lem: stored-value-total-variation}
Fix a ranking $r$, prediction $p \in \P(r)$, and arrival order $\pi$. Let $m$ be the number of distinct actual and predicted qualities in $(r, p)$. Let $\tilde{V}$ be the set of all numerical values assigned by $\Sim$ to
predictions and candidates, continuing the assignments after selection without changing the selected candidate. For $V \sim \cF_{2n}$, let $V_{[m]}$ denote its $m$ smallest values. Then
\[
    d_{TV}(\tilde{V}, V_{[m]}) \leq \frac{m-n}{T} \leq \frac{n}{T}.
\]
\end{lemma}

\begin{proof}
Let $\tilde{V}_t$ denote the set of numerical values assigned by $\Sim$ after $t$ arrivals (which do not use the decisions of $\alg_c$), including all predictions, and let $m_t = |\tilde{V}_t|$. We prove the stronger claim $d_{TV}(\tilde{V}_t, V_{[m_t]}) \leq \frac{m_t - n}{T}$ for all $t \in \{0, \dots, n\}$ via induction. At $t = 0$, $\tilde{V}_0$ is sampled from the distribution of $V_{[n]}$, so the statement immediately holds. 

For $t \geq 1$, if the condition in line $8$ is satisfied, then $\tilde{V}_t = \tilde{V}_{t-1}$ and $m_t = m_{t-1}$, so the claim is satisfied. Otherwise, we have $m_t = m_{t-1} + 1$ and $J_t = [m_t] \setminus \{\rho_t\}$. Let $f_t$ denote the randomized update in lines $14$ to $19$. We have
\begin{align*}
    d_{TV}(\tilde{V}_t, V_{[m_t]}) &\leq d_{TV}(\tilde{V}_{t-1}, V_{J_t}) \\
    &\leq d_{TV}(\tilde{V}_{t-1}, V_{[m_{t-1}]}) + d_{TV}(V_{[m_{t-1}]}, V_{J_t}) \\
    &\leq \frac{m_{t-1} - n}{T} + \frac{1}{T} \\
    &= \frac{m_t - n}{T}
\end{align*}
For the first inequality, note that when $\Pr[V_{J_t} = S] > 0$, the simulator gives $f_t(S)$ the conditional distribution of $V_{[m_t]}$ given $V_{J_t} = S$, so $f_t(V_{J_t}) \overset{d}{=} V_{[m_t]}$. Thus, $f_t(\tilde{V}_{t-1}) \overset{d}{=} \tilde{V}_t$ and $f_t(V_{J_t}) \overset{d}{=} V_{[m_t]}$, so the first inequality follows by the mapping property of total variation. The second inequality follows by the triangle inequality. The third inequality follows from the inductive hypothesis and the $1/T$-OSI property, as $|J_t| = m_{t-1}$. Taking $t = n$ and noting that $\tilde{V}_n = \tilde{V}$, $m_n = m$, and $m \leq 2n$, we get the desired result. 
\end{proof}

\begin{proof}[Proof of \Cref{lem: cardinal-to-ordinal-sim}]
Fix an ordinal instance $(r, p)$ with $p \in \P(r)$. Fix an arrival order $\pi$. For any set $S = \{s_1 < \dots < s_m\}$, define $f(S) := \alg_c(\pi, \hat{v}(S), v(S))$ where $\hat{v}_i(S) = s_{\hat{\ell}_i}$ and $v_i(S) = s_{\ell_i}$. We have
\begin{align*}
     \left|\Pr[\Sim(\pi, p, r) = r(1)] - \Pr[\alg_c(\pi, \hat{v}, v) = r(1)] \right| &= \left|\Pr[f(\tilde{V}) = r(1)] - \Pr[f(V_{[m]}) = r(1)] \right| \\
     &\leq d_{TV}(f(\tilde{V}), f(V_{[m]})) \\
     &\leq d_{TV}(\tilde{V}, V_{[m]}) \\
     &\leq \frac{n}{T}
\end{align*}
The first line follows as $\Sim$ preserves comparisons and earlier assignments, so the numerical assignment defining $f$ recovers every numerical input supplied to $\alg_c$, including its initial predictions. It follows that $f(\tilde{V})$ has the simulator's output distribution, while $f(V_{[m]})$ has the output distribution on the numerical realization. The second line follows by the definition of total variation applied to the event that $r(1)$ is selected. The third line follows from the mapping property of total variation. The final line follows from \Cref{lem: stored-value-total-variation}. Since the bound holds for every arrival order, averaging over uniformly random arrival orders and rearranging yields the desired result.
\end{proof}

We now return to prove the reduction lemma, \Cref{lem: reduction-cardinal-to-ordinal}, which lets us extend the ordinal upper bound to the cardinal instance-prediction model.

\begin{proof}[Proof of \Cref{lem: reduction-cardinal-to-ordinal}]
Choose $T \geq \max\left\{2, \frac{n+1}{\epsilon}\right\}$ and let $\alg_o = \Sim$. When the ordinal prediction is correct, every arriving candidate matches its own predicted quality, so $\Sim$ assigns $\tilde{v}_i=\hat{v}_i^{\text{sim}}$ for each $i \in [n]$. Conditional on the initial prediction sample, $\alg_c$ receives correct numerical predictions and an independent uniform arrival order. Since the numerical maximum is unique, its $1$-consistency implies that $\Sim$ selects the best candidate with probability one; in other words, $\alg_o$ is $1$-consistent.

We now prove the robustness guarantee. Our OSI distribution $\cF_{2n}$ is dependent on only $n$ and $T$. Thus, for every $r$ and $p \in \P(r)$, we have
\begin{align*}
    \Pr[\alg_o(\pi, p, r) = r(1)] &\geq \Pr[\alg_c(\pi, \hat{v}, v) = r(1)] - \frac{n}{T} \\
    &\geq \beta - \frac{1}{T} - \frac{n}{T} \\ 
    &\geq \beta - \epsilon
\end{align*}
where the first line follows by \Cref{lem: cardinal-to-ordinal-sim}, the second line follows by \Cref{lem: ordinal-to-cardinal-loss}, and the final line follows by the definition of $T$.
\end{proof}

\newpage

\section{Omitted Proofs from \texorpdfstring{\cref{sec: max value}}{Section \getrefnumber{sec: max value}}}
\label{sec: omitted proofs max value predictions}

\subsection{Algorithm Analysis}

Throughout, we write $\alg(t, \hat{c}, r)$ for the candidate accepted by $\alg$ on instance $r$ with arrival times $t = (t(i))_{i \in [n]}$ and prediction $\hat{c}$.

\subsubsection{Proof of \texorpdfstring{\cref{lem: max value ordinal to cardinal}}{Lemma \getrefnumber{lem: max value ordinal to cardinal}}}

\MaxValueOrdinalToCardinal*
\Cref{alg: max value ordinal to cardinal} defines how an algorithm for secretary with max-value predictions runs an algorithm $\textsc{Ord}$ for secretary with ordinal max-value predictions on the data it observes.

\begin{algorithm}[ht]
    \caption{Running an ordinal algorithm on max-value predictions}
    \label{alg: max value ordinal to cardinal}
    \begin{algorithmic}[1]
        \Require Algorithm $\textsc{Ord}$ for secretary with ordinal max-value predictions, predicted value $\hat{v}$
        \For{$t = 1, \dots, n$}
            \State Observe the identity $\pi(t)$ and the value $v_{\pi(t)}$ of the current candidate
            \State $\hat{c}_{\pi(t)} \gets \operatorname{sign}(v_{\pi(t)} - \hat{v})$ \label{line: max value comparison}
            \State Give $\textsc{Ord}$ the candidate $\pi(t)$, its rank $1 + |\{t' \in [t-1] : v_{\pi(t')} > v_{\pi(t)}\}|$ and $\hat{c}_{\pi(t)}$ \label{line: max value feed}
            \If{$\textsc{Ord}$ accepts $\pi(t)$} \label{line: max value decision}
                \State \Return $\pi(t)$
            \EndIf
        \EndFor
        \State \Return $\emptyset$
    \end{algorithmic}
\end{algorithm}

\begin{proof}
    Let $\textsc{Ord}$ be an $\alpha$-consistent and $\beta$-robust algorithm for secretary with ordinal max-value predictions, and let $\alg$ be \cref{alg: max value ordinal to cardinal} with input $\textsc{Ord}$.
    For an instance $v \in \mathcal{V}$, let $r_v$ be the ranking induced by $v$, and let $\hat{c}_i = \operatorname{sign}(v_i - \hat{v})$ for all $i \in [n]$, as computed in line~\ref{line: max value comparison}.
    As the values are distinct, $v_{\pi(t')} > v_{\pi(t)}$ if and only if $\pi(t') \succ_{r_v} \pi(t)$, so the rank given to $\textsc{Ord}$ in line~\ref{line: max value feed} is the relative rank of $\pi(t)$ under $r_v$.
    So $\textsc{Ord}$ observes exactly what it observes on the ordinal instance $r_v$ with prediction $\hat{c}$, and by line~\ref{line: max value decision}, $\alg$ accepts the candidate that $\textsc{Ord}$ accepts.
    We start by relating the performance of $\alg$ to that of $\textsc{Ord}$:
    \begin{align}
        \mathbb{E}_\pi\left[\Gamma(\alg, \pi, \hat{v}, v)\right]
        &= \mathbb{E}_\pi\left[\frac{\mathbb{E}_{\alg}\left[v_{\alg(\pi, \hat{v})}\right]}{\max_{i \in [n]} v_i}\right] \notag \\
        &\ge \mathbb{E}_\pi\left[\frac{v_{r_v(1)} \cdot \Pr_{\alg}\left[\alg(\pi, \hat{v}) = r_v(1)\right]}{\max_{i \in [n]} v_i}\right] \notag \\
        &= \mathbb{E}_\pi\left[\Pr_{\textsc{Ord}}\left[\textsc{Ord}(\pi, \hat{c}, r_v) = r_v(1)\right]\right] \notag \\
        &= \mathbb{E}_\pi\left[\Gamma(\textsc{Ord}, \pi, \hat{c}, r_v)\right], \tag{1}
    \end{align}
    where the first line is the definition of $\Gamma$ for cardinal instances,
    the second line holds because all values are nonnegative, so dropping every candidate other than $r_v(1)$ from the expectation does not increase it,
    the third line holds because $v_{r_v(1)} = \max_{i \in [n]} v_i$ and, as $\textsc{Ord}$ observes exactly what it observes on $(r_v, \hat{c})$ and makes the same random decisions, $\alg$ accepts $r_v(1)$ if and only if $\textsc{Ord}(\pi, \hat{c}, r_v) = r_v(1)$, and the fourth line is the definition of $\Gamma$ for ordinal instances.

    For robustness, $\hat{c} \in \mathcal{P}(r_v)$ for every $\hat{v} \ge 0$, because $\operatorname{sign}(v_i - \hat{v}) \ge \operatorname{sign}(v_j - \hat{v})$ whenever $v_i > v_j$, and at most one entry of $\hat{c}$ is $0$ as the values are distinct.
    So the right-hand side of (1) is at least $\beta$, as $\textsc{Ord}$ is $\beta$-robust, and $\alg$ is $\beta$-robust.

    For consistency, if $\hat{v} = \max_{i \in [n]} v_i$ is the correct prediction, then $\hat{c}_{r_v(1)} = 0$ and $\hat{c}_i = -1$ for all $i \ne r_v(1)$, so $\hat{c} = \rho(r_v, \pi)$ is the correct prediction for $r_v$.
    So the right-hand side of (1) is at least $\alpha$, as $\textsc{Ord}$ is $\alpha$-consistent, and $\alg$ is $\alpha$-consistent.
\end{proof}

\subsubsection{Proof of \cref{lem: max value algorithm analysis}}

\MaxValueAlgorithmAnalysis*

For a candidate $i$, a set $S$ of candidates and $0 \le \tau < t \le 1$, let
\[
    E(S, i, \tau, t) = \{t(i) \in [\tau,t), \forall j \in S \text{ such that } j \succ_r i: t(j) \geq t \}.
\]
\begin{lemma}
    \label{lem: max value threshold lemma}
    Let $S \subseteq [n]$, $|S| = m$ and $0 \le \tau < t \le 1$. Then
    \[
        \Pr\Bigl[\,\bigcup_{i \in S} E(S, i,\tau,t) \Bigr] = \bigl(1-(1-t)^m\bigr)\cdot\frac{t-\tau}{t}.
    \]
\end{lemma}
\begin{proof}
    We proceed to calculate the probability:
    \begin{align*}
        \Pr\Bigl[\,\bigcup_{i \in S} E(S, i,\tau,t) \Bigr]
        &= \sum_{i \in S} \Pr\bigl[E(S, i,\tau,t) \bigr]\\
        &= \sum_{i \in S} \Pr\bigl[t(i) \in [\tau,t)\bigr] \cdot \prod_{j \in S:\, j \succ_r i} \Pr\bigl[t(j) \ge t\bigr]\\
        &= \sum_{k=1}^{m} (t-\tau)(1-t)^{k-1}\\
        &= (t-\tau)\cdot\frac{1-(1-t)^m}{1-(1-t)},
    \end{align*}
    where the first line holds because the events in the union are disjoint, 
    the second line is due to independence of the arrival times,
    the third line holds because arrival times are uniform on $[0,1]$, and the $k$-th best
    candidate $i \in S$ has exactly $k-1$ candidates $j \in S$ with $j \succ_r i$
    and the fourth line
    is the geometric sum.
\end{proof}

For the remaining proof, let $b = e^{W_0(- \beta)}$ to ease notation.

\begin{lemma}
    \label{lem: max value algorithm consistency}
    \cref{alg: max value} is $(\beta + e^{W_0(- \beta)})$-consistent for secretary with ordinal max-value predictions.
\end{lemma}
\begin{proof}
    Let $\hat{c} = \rho(r, \pi)$ be the correct prediction, that is, $\hat{c}_{r(1)} = 0$ and $\hat{c}_i = -1$ for all $i \ne r(1)$, and let $S = [n] \setminus \{r(1)\}$.
    For $i \in S$ let $R(S, i, b, s) = \{t(i) \in [b,s), \forall j \in S \text{ such that } j \succ_r i: t(j) > t(i)\}$.
    We proceed to calculate the probability:
    \begin{align*}
        \Pr\left[ \alg(t, \hat{c}, r) = r(1) \right]
        &= \int_0^1 \Pr\bigl[\alg(t, \hat{c}, r) = r(1) \bigm| t(r(1)) = s \bigr] \, ds \\
        &= \int_0^1 \Bigl(1 - \Pr\bigl[ \exists i \in S: \alg(t, \hat{c}, r) = i, t(i) < s \bigm| t(r(1)) = s \bigr]\Bigr) ds \\
        &= \int_0^1 \Bigl(1 - \Pr\Bigl[\,\bigcup_{i \in S} R(S, i, b, s) \Bigm| t(r(1)) = s \Bigr]\Bigr) ds\\
        &= \int_0^1 \Bigl(1 - \Pr\Bigl[\,\bigcup_{i \in S} E(S, i, b, s) \Bigm| t(r(1)) = s\Bigr]\Bigr) ds\\
        &= \int_0^1 \Bigl(1 - \Pr\Bigl[\,\bigcup_{i \in S} E(S, i, b, s)\Bigr]\Bigr) ds\\
        &= \int_0^b 1\, ds + \int_b^1 \Bigl[1 - \bigl(1-(1-s)^{n-1}\bigr)\frac{s-b}{s}\Bigr] ds\\
        &\ge \int_0^b 1\, ds + \int_b^1 \frac{b}{s}\, ds\\
        &= b - b\log b \\
        &= b + \beta,
    \end{align*}
    where the first line is the law of total probability, as $t(r(1))$ is uniform on $[0,1]$,
    the second line holds because $r(1)$ is the only candidate $i \in [n]$ with $\hat{c}_{i} = 0$, so it is accepted on
    arrival unless a candidate of $S$ was accepted before,
    the third line holds because candidates $i \in S$ have $\hat{c}_i = -1$, so the algorithm accepts the first $i \in S$
    that arrives at time at least $b$ and is the best so far, and given $t(r(1)) = s$, $i$ arriving before $s$ is the
    best so far exactly when $t(j) > t(i)$ for all $j \in S$ with $r^{-1}(j) < r^{-1}(i)$,
    the fourth line holds because $E(S, i, b, s) \subseteq R(S, i, b, s)$ (as $t(j) \ge s > t(i)$), and if
    $R(S, i, b, s)$ occurs then the best $i^* \in S$ arriving before $s$ is $i$ or satisfies $i^* \succ_r i$, so
    $t(i^*) \ge t(i) \ge b$ and $E(S, i^*, b, s)$ occurs,
    the fifth line holds because the event depends only on the arrival times in $S$, which are independent of $t(r(1))$,
    the sixth line holds because $[b,s) = \emptyset$ for $s \le b$ and by Lemma~\ref{lem: max value threshold lemma}
    with $m = n-1$, $\tau = b$ and $t = s$ for $s > b$,
    the seventh line holds because $1-(1-s)^{n-1} \le 1$ and $1 - \frac{s-b}{s} = \frac bs$,
    and the eighth line evaluates the integrals and uses $-b\log b = \beta$.
\end{proof}

\begin{lemma}
    \label{lem: max value algorithm robustness}
    \cref{alg: max value} is $\beta$-robust for secretary with ordinal max-value predictions for all $\beta \le 0.249 $.
\end{lemma}
\begin{proof}
    Since $-b\log b = \beta \le 0.249 < \frac{7}{10}\log\frac{10}{7} = -\frac{7}{10}\log\frac{7}{10}$, $b \in [1/e, 1]$ as $W_0(-\beta) \in [-1, 0]$,
    and $-x\log x$ is strictly decreasing on $[1/e,1]$, we have $b \ge \frac{7}{10}$. We consider three cases, based on $\hat{c}_{r(1)}$.
 
    First, let $\hat{c}_{r(1)} = -1$, so that $\hat{c}_i = -1$ for all $i \in [n]$, as $\hat{c}$ is consistent with $r$.
    Let $S$ be the set of the candidates other than $r(1)$. Then
    \begin{align*}
        \Pr\left[ \alg(t, \hat{c}, r) = r(1) \right]
        &= \int_0^1 \Pr\bigl[ \alg(t, \hat{c}, r) = r(1) \bigm| t(r(1)) = s \bigr] \, ds \\
        &= \int_b^1 \Bigl(1 - \Pr\Bigl[\,\bigcup_{i \in S} E(S, i, b, s) \Bigm| t(r(1)) = s\Bigr]\Bigr) ds \\
        &= \int_b^1 \Bigl(1 - \Pr\Bigl[\,\bigcup_{i \in S} E(S, i, b, s)\Bigr]\Bigr) ds \\
        &= \int_b^1 \Bigl[1 - \bigl(1-(1-s)^{n-1}\bigr)\tfrac{s-b}{s}\Bigr] ds \\
        &\ge \int_b^1 \tfrac{b}{s}\, ds \\
        &= \beta,
    \end{align*}
    where the first equality is the law of total probability,
    the second holds because every candidate has $\hat{c}_i = -1$, so given $t(r(1)) = s$ the candidate $r(1)$ is accepted if and only
    if $s \ge b$ and no candidate of $S$ is accepted before $s$, which by the third and fourth lines of the proof of
    \cref{lem: max value algorithm consistency} is the complement of $\bigcup_{i \in S} E(S, i, b, s)$,
    the third holds because this event depends only on the arrival times in $S$, which are independent of $t(r(1))$,
    the fourth is \cref{lem: max value threshold lemma} with $m = n-1$, $\tau = b$ and $t = s$,
    and the last two hold because $1-(1-s)^{n-1} \le 1$ and $\int_b^1 \frac bs\,ds = -b\log b = \beta$.
 
    Second, let $\hat{c}_{r(1)} = 0$.
    Then $\hat{c}_i = -1$ for all $i \ne r(1)$, as $\hat{c}$ is consistent with $r$ and has at most one entry equal to $0$, so $\hat{c} = \rho(r, \pi)$ and
    \[
        \Pr\left[\alg(t, \hat{c}, r) = r(1) \right] \ge b + \beta \ge \beta,
    \]
    where the first inequality is \cref{lem: max value algorithm consistency} and the second holds because $b \ge 0$.
 
    Third, let $\hat{c}_{r(1)} = 1$.
    Let $H$ be the set of the $k \ge 0$ candidates $i \ne r(1)$ with $\hat{c}_i = 1$ (\emph{high}),
    $e$ the candidate with $\hat{c}_e = 0$ (if there is none, remove the conditions on $t(e)$ below; this only increases the
    probabilities, so the bounds remain valid),
    and $L$ the set of the candidates with $\hat{c}_i = -1$ (\emph{low}).
    As $\hat{c}$ is consistent with $r$, every candidate of $H$ is better than $e$, and $e$ is better than every candidate of $L$.
    For $s \in [\frac15, 1]$ let
    \begin{align*}
        F_1(s) &= \{t(j) \ge s\ \ \forall j \in H \cup \{e\}\} \setminus \bigcup_{i \in L} E(L, i, b, s), \\
        F_2(s) &= \bigcup_{i \in H} \Bigl( E(H, i, 0, s) \cap \{t(i) < \tfrac15,\ t(e) > t(i)\} \Bigr),
    \end{align*}
    where the union over $L$ is empty if $s \le b$. Then
    \begin{align*}
        &\Pr\left[ \alg(t, \hat{c}, r) = r(1) \right] \\
        =\ &\int_{1/5}^1 \Pr\bigl[ \alg(t, \hat{c}, r) = r(1) \bigm| t(r(1)) = s\bigr] \, ds\\
        \ge\ &\int_{1/5}^1 \Bigl(\Pr\bigl[F_1(s) \bigm| t(r(1)) = s\bigr] + \Pr\bigl[F_2(s) \bigm| t(r(1)) = s\bigr]\Bigr) ds \\
        =\ &\int_{1/5}^1 \bigl(\Pr[F_1(s)] + \Pr[F_2(s)]\bigr) ds \\
        \geq\ &\int_{1/5}^1 \Bigl((1-s)^{k+1}\bigl(1 - \Pr\bigl[\textstyle\bigcup_{i \in L} E(L, i, b, s)\bigr]\bigr) \\
            &\hspace{4em} + \sum_{i \in H} \Pr\bigl[E(H, i, 0, s) \cap \{t(i) < \tfrac15, t(e) > t(i)\}\bigr]\Bigr) ds\\
        \ge\ &\int_{1/5}^1 \Bigl((1-s)^{k+1}\min\bigl\{1,\tfrac{b}{s}\bigr\} + \sum_{j=1}^{k} (1-s)^{j-1} \int_0^{1/5} (1-w)\, dw\Bigr) ds\\
        =\ &\int_{1/5}^1 \Bigl((1-s)^{k}\cdot(1-s)\min\bigl\{1,\tfrac{b}{s}\bigr\} + \bigl(1-(1-s)^k\bigr)\cdot\frac{9}{50s}\Bigr) ds \\
        \ge\ &\int_{1/5}^1 \min\Bigl\{(1-s)\min\bigl\{1,\tfrac{b}{s}\bigr\},\ \frac{9}{50s}\Bigr\} ds \\
        \ge\ &\int_{1/5}^{1/4} \frac{18}{25}\, ds + \int_{1/4}^{7/10} \frac{9}{50s}\, ds + \int_{7/10}^1 \frac{3(1-s)}{5s}\, ds \\
        =\ &\frac{9}{250} + \frac{9}{50}\log\frac{14}{5} + \frac35\Bigl(\log\frac{10}{7} - \frac{3}{10}\Bigr) \\
        >\ &0.255 \\
        >\ &\frac{7}{10}\log\frac{10}{7} \\
        \ge\ &\beta,
    \end{align*}
    where, numbering the lines after the left-hand side,
    the first line is the law of total probability, using that for $s < 1/5$ the candidate $r(1)$ is rejected on
    arrival (as $\hat{c}_{r(1)} = 1$) and never accepted later,
    the second line holds because $F_1(s)$ and $F_2(s)$ are disjoint (only $F_2(s)$ has a high
    candidate arriving before $s$) and each implies success given $t(r(1)) = s$: on $F_1(s)$ only low candidates arrive
    before $s$ and, by the third and fourth lines of the proof of \cref{lem: max value algorithm consistency}, none is accepted, so $r(1)$,
    the best so far with $\hat{c}_{r(1)} = 1$ at time $s \ge 1/5$, is accepted; on $F_2(s)$, $i$ beats everyone arriving before $s$,
    so candidates arriving in $(t(i),s)$ are not the best so far, $i$ is rejected as $t(i) < 1/5$, and candidates
    arriving before $t(i)$ arrive before $\frac15 < b$ and are high or low, so all are rejected and $r(1)$ is accepted,
    the third line holds because $F_1(s)$ and $F_2(s)$ depend only on arrival times independent of $t(r(1))$,
    the fourth line, which spans two rows, is due to independence of the arrival times (each of the $k+1$ candidates in $H \cup \{e\}$ arrives
    after $s$ with probability $1-s$) and to the events in the union over $H$ being disjoint as in
    \cref{lem: max value threshold lemma},
    the fifth line holds because the union over $L$ is empty if $s \le b$ and has probability at most $\frac{s-b}{s}$
    by \cref{lem: max value threshold lemma} if $s > b$, and because the $j$-th best candidate of $H$
    ($j = 1,\dots,k$) has $j-1$ better candidates in $H$, each arriving after $s$ with probability $1-s$, while
    $t(i) = w$ is uniform and $t(e) > w$ has probability $1-w$,
    the sixth line uses $\sum_{j=1}^{k}(1-s)^{j-1} = \frac{1-(1-s)^k}{s}$ and
    $\int_0^{1/5}(1-w)\,dw = \frac{9}{50}$,
    the seventh line holds because a weighted average of two numbers is at
    least the smaller one,
    the eighth line bounds the integrand on three pieces
    (on $[\frac15,\frac{7}{10}]$ we have $s \le b$, so $\min\{1,\frac bs\} = 1$;
    on $[\frac15,\frac14]$, $1-s \ge \frac34$ and $\frac{9}{50s} \ge \frac{18}{25}$;
    on $[\frac14,\frac{7}{10}]$, $s(1-s) \ge \frac{9}{50}$ by concavity, as $s(1-s)$ is $\frac{3}{16}$ and
    $\frac{21}{100}$ at the endpoints, so $1-s \ge \frac{9}{50s}$;
    on $[\frac{7}{10},1]$, $\min\{1,\frac bs\} \ge \frac{7}{10s}$ and $\frac35(1-s)$ is at most both
    $\frac{7}{10}(1-s)$ and $\frac35\cdot\frac{3}{10} = \frac{9}{50}$),
    the ninth line evaluates the integrals as $\frac{18}{25}\cdot\frac1{20}$,
    $\frac{9}{50}\bigl(\log\frac{7}{10} - \log\frac14\bigr)$ and $\frac35\int_{7/10}^1(\frac1s - 1)\,ds$,
    the tenth line holds because these are numerically $0.0360$, $0.1853$ and $0.0340$,
    the eleventh line uses $\frac{7}{10}\log\frac{10}{7} \approx 0.2497$,
    and the twelfth line is the assumption $\beta \le 0.249$.
\end{proof}

We are now ready to prove \cref{lem: max value algorithm analysis}.
\begin{proof}[Proof of \cref{lem: max value algorithm analysis}]
    The statement follows directly from \cref{lem: max value algorithm consistency,lem: max value algorithm robustness}.
\end{proof}

\subsubsection{Proof of \texorpdfstring{\cref{lem: max value alg extension}}{Lemma \getrefnumber{lem: max value alg extension}}}

\MaxValueAlgorithmExtension*
Let $\textsc{Thr}$ be the classic $1/e$-threshold algorithm \cite{dynkin} (\cref{alg: threshold}), with arrival times as in \cref{alg: max value}: it ignores the prediction and accepts the first candidate that arrives at time at least $1/e$ and is best so far.

\begin{algorithm}[ht]
    \caption{$1/e$-threshold algorithm $\textsc{Thr}$}
    \label{alg: threshold}
    \begin{algorithmic}[1]
        \For{$t \in [0,1]$}
            \If{candidate $i$ arrives at $t(i) = t$, $i$ is best so far and $t \ge 1/e$}
                \State \Return $i$
            \EndIf
        \EndFor
    \end{algorithmic}
\end{algorithm}
\begin{proof}
    First, we consider the case $\beta \in [0, \beta^*]$.
    In this range, $\alg'$ runs $\alg$ with parameter $\beta$, with probability $1$, so it is $\beta$-robust and $f(\beta)$-consistent by assumption.
    
    Second, we consider the case $\beta \in (\beta^*, 1/e]$.
    Let $p = \frac{1/e - \beta}{1/e - \beta^*}$ for all $\beta \in (\beta^*, 1/e]$. 
    In this range, $\alg'$ runs $\alg$ with parameter $\beta^*$ with probability $p$ and the $1/e$-threshold algorithm with probability $1-p$.
    Note that $p \in [0, 1)$, as $\beta \in (\beta^*, 1/e]$.
    We start by bounding the probability that $\textsc{Thr}$ accepts the best candidate, for every instance $r$ and prediction $\hat{c}$, with $S = [n] \setminus \{r(1)\}$:
    \begin{align}
        \Pr\left[ \textsc{Thr}(t, \hat{c}, r) = r(1) \right]
        &= \int_0^1 \Pr\bigl[ \textsc{Thr}(t, \hat{c}, r) = r(1) \bigm| t(r(1)) = s \bigr] \, ds \notag \\
        &= \int_{1/e}^1 \Bigl(1 - \Pr\Bigl[\,\bigcup_{i \in S} E(S, i, 1/e, s) \Bigm| t(r(1)) = s\Bigr]\Bigr) ds \notag \\
        &= \int_{1/e}^1 \Bigl(1 - \Pr\Bigl[\,\bigcup_{i \in S} E(S, i, 1/e, s)\Bigr]\Bigr) ds \notag \\
        &= \int_{1/e}^1 \Bigl[1 - \bigl(1-(1-s)^{n-1}\bigr)\tfrac{s-1/e}{s}\Bigr] ds \notag \\
        &\ge \int_{1/e}^1 \tfrac{1}{e s}\, ds \notag \\
        &= \frac{1}{e}, \tag{1}
    \end{align}
    where the first line is the law of total probability, as $t(r(1))$ is uniform on $[0,1]$,
    the second line holds because $r(1)$ is best so far when it arrives, so given $t(r(1)) = s$ it is accepted if and only if $s \ge 1/e$ and no candidate of $S$ arriving in $[1/e, s)$ is best so far, which happens if and only if the best candidate of $S$ arriving before $s$ (if any) arrives before $1/e$, that is, if and only if none of the disjoint events $E(S, i, 1/e, s)$, $i \in S$, occurs,
    the third line holds because this event depends only on the arrival times in $S$, which are independent of $t(r(1))$,
    the fourth line is \cref{lem: max value threshold lemma} with $m = n-1$, $\tau = 1/e$ and $t = s$,
    the fifth line holds because $1-(1-s)^{n-1} \le 1$ and $1 - \frac{s-1/e}{s} = \frac{1}{es}$,
    and the sixth line holds because $\int_{1/e}^1 \frac{1}{es}\, ds = \frac{1}{e}\bigl(\log 1 - \log\frac1e\bigr) = \frac1e$.

    To analyze the robustness $\alg'$, we show that for all predictions $\hat{c}$:
    \begin{align*}
        \Pr\left[ \alg'(t, \hat{c}, r) = r(1) \right]
        &= p \cdot \Pr\left[ \alg(t, \hat{c}, r) = r(1) \right] + (1 - p) \cdot \Pr\left[ \textsc{Thr}(t, \hat{c}, r) = r(1) \right] \\
        &\geq p \cdot \beta^* + (1-p) \cdot \Pr\left[ \textsc{Thr}(t, \hat{c}, r) = r(1) \right] \\
        &\geq p \cdot \beta^* + (1-p) \cdot \frac{1}{e} \\
        &= p \cdot \left( \beta^* - \frac{1}{e} \right) + \frac{1}{e} \\
        &= \beta,
    \end{align*}
    where the first line is the law of total probability over the random decision of $\alg'$ between $\alg$ with parameter $\beta^*$ and $\textsc{Thr}$,
    the second line is because $\alg$ with parameter $\beta^*$ is $\beta^*$-robust and $p \ge 0$,
    the third line is due to (1) and $1 - p > 0$,
    the fourth line follows by factoring and the fifth line follows by substituting $p$.
    To analyze the consistency of $\alg'$, we show that for the correct prediction $\hat{c} = \rho(r, \pi)$:
    \begin{align*}
        \Pr\left[ \alg'(t, \hat{c}, r) = r(1) \right] 
        &= p \cdot \Pr\left[ \alg(t, \hat{c}, r) = r(1) \right] + (1 - p) \cdot \Pr\left[ \textsc{Thr}(t, \hat{c}, r) = r(1) \right] \\
        &\geq p \cdot f(\beta^*) + (1-p) \cdot \Pr\left[ \textsc{Thr}(t, \hat{c}, r) = r(1) \right] \\
        &\geq p \cdot f(\beta^*) + (1-p) \cdot \frac{1}{e} \\
        &= \frac{1/e - \beta}{1/e - \beta^*} \cdot f(\beta^*) + \frac{\beta - \beta^*}{1/e - \beta^*} \cdot \frac{1}{e},
    \end{align*}
    where the first line is the law of total probability over the random decision of $\alg'$ between $\alg$ with parameter $\beta^*$ and $\textsc{Thr}$,
    the second line follows by the assumption that $\alg$ with parameter $\beta^*$ is $f(\beta^*)$-consistent and $p \ge 0$,
    the third line is due to (1) and $1 - p > 0$,
    and the fourth line follows by substituting $p$.
\end{proof}

\subsection{Impossibility Result for Max-Value Model}\label{subsec: max value impossibility}
We first show \Cref{lem: max value anonymous algorithms}, the reduction to anonymous algorithms. We then give the hard instances in \cref{subsec: max value hard instances appendix} and prove the reduction to ordinal max-value predictions in \cref{subsec: max value cardinal reduction appendix}. Finally, in \cref{subsec: max value linear program appendix}, we use an LP to prove \cref{lem: max value ordinal upper bound}.

\MaxValueAnonymous*
\begin{proof}
    Let $\alg'$ be the following algorithm. Before the first arrival, it draws $\sigma \in \Pi$ uniformly at random. At time $t$, it presents to $\alg$ a candidate with identity $\sigma(t)$ and value $v_{\pi(t)}$, and it accepts the current candidate if and only if $\alg$ accepts. Since $\alg'$ observes only $v_{\pi(1)}, \dots, v_{\pi(t)}$, it is anonymous.

    Let $v' \in \mathcal{V}$ be the instance defined by $v'_{\sigma(t)} = v_{\pi(t)}$ for all $t \in [n]$. Then $\alg'$ on $(\pi, \hat{v}, v)$ simulates $\alg$ on $(\sigma, \hat{v}, v')$, i.e., 
    $\alg'$ makes the same decision at timestep $t$ as $\alg$ that observes identity $\sigma(t)$ and value $v'_{\sigma(t)} = v_{\pi(t)}$. 
    Moreover, the entries of $v'$ are those of $v$, so $\max_{i \in [n]} v'_i = \max_{i \in [n]} v_i$, and for every fixed $\sigma$, $v'$ is a uniformly random relabeling of $v$ because $\pi$ is uniform, so $v'$ is independent of $\sigma$.

    We start with robustness. For all $v \in \mathcal{V}$ and $\hat{v} \in \mathcal{P}(v)$,
    \begin{align*}
        \mathbb{E}_\pi\big[\Gamma(\alg', \pi, \hat{v}, v)\big]
        &= \mathbb{E}_{\pi, \sigma}\big[\Gamma(\alg, \sigma, \hat{v}, v')\big] \\
        &= \mathbb{E}_{v'}\Big[\mathbb{E}_\sigma\big[\Gamma(\alg, \sigma, \hat{v}, v')\big]\Big] \\
        &\ge \beta,
    \end{align*}
    where the first line is because $\alg'$ accepts $\pi(t)$ exactly when $\alg$ on $(\sigma, \hat{v}, v')$ accepts $\sigma(t)$, both candidates have value $v_{\pi(t)}$, and $\max_{i \in [n]} v'_i = \max_{i \in [n]} v_i$, the second line is the tower rule, using that $v'$ is independent of $\sigma$ and $\sigma$ is uniform over $\Pi$, and the third line is because, for every realization of $v'$, $\alg$ is $\beta$-robust and $\hat{v} \in \mathbb{R}_{\ge 0} = \mathcal{P}(v')$.

    Next, we show consistency. For all $v \in \mathcal{V}$,
    \begin{align*}
        \mathbb{E}_\pi\big[\Gamma(\alg', \pi, \rho(v, \pi), v)\big]
        &= \mathbb{E}_\pi\big[\Gamma(\alg', \pi, \max_{i \in [n]} v_i, v)\big] \\
        &= \mathbb{E}_{\pi, \sigma}\Big[\Gamma\big(\alg, \sigma, \max_{i \in [n]} v'_i, v'\big)\Big] \\
        &= \mathbb{E}_{v'}\Big[\mathbb{E}_\sigma\big[\Gamma(\alg, \sigma, \rho(v', \sigma), v')\big]\Big] \\
        &\ge \alpha,
    \end{align*}
    where the first line is by definition of $\rho$, the second line is because $\alg'$ accepts $\pi(t)$ exactly when $\alg$ on $(\sigma, \max_{i \in [n]} v_i, v')$ accepts $\sigma(t)$, both candidates have value $v_{\pi(t)}$, and $\max_{i \in [n]} v'_i = \max_{i \in [n]} v_i$, the third line is due to the tower rule and $\max_{i \in [n]} v'_i = \rho(v', \sigma)$ and the fourth line is because, for every realization of $v'$, $\alg$ is $\alpha$-consistent.
\end{proof}

\subsubsection{Hard Instances for Max-Value Model}\label{subsec: max value hard instances appendix}
Take $V=\{v_1<\cdots<v_{n+1}\}$ with nonnegative values. Both instances use the prediction $\hat v=v_{n+1}$.
\begin{align*}
    \text{Instance 1 (overestimate):} &\quad V\setminus\{v_{n+1}\},\\
    \text{Instance 2 (correct prediction):} &\quad V\setminus\{v_n\}.
\end{align*}
In each instance, assign the $i$th smallest value to candidate $i$, so the instances share the ranking $r(i)=n+1-i$. All entries of $\hat c^1$ are $-1$. The vector $\hat c^2$ differs only at $r(1)=n$, where the comparison is $0$.

Under a common arrival order, the ordinal histories coincide until the best candidate arrives. An acceptance made before that arrival in Instance $1$ can therefore also occur in Instance $2$, preventing the algorithm from selecting the best candidate there.

We define robustness within this family of hard instances, since we only focus on them for the impossibility result. We say that $\ord$ is $\beta$-robust on the hard instances if $\Pr\left[ \ord(\pi, \hat{c}^1, r) = r(1) \right] \geq \beta$.
Note that instance 2 is the unique instance in which the predictions are correct, so the usual notion of consistency suffices, i.e., $\ord$ is $\alpha$-consistent if $\Pr\left[ \ord(\pi, \hat{c}^2, r) = r(1) \right] \geq \alpha$.

\subsubsection{Cardinal-to-Ordinal Reduction for Max-Value Model}\label{subsec: max value cardinal reduction appendix}

This section is dedicated to proving the following reduction.
\MaxValueReduction*

We first use order-statistics-indistinguishable distributions, a tool introduced by \citet{gravin2023online}, to ``hide'' the ranks of the values that arrive. We refer the reader to \cref{sec: total variation distance} for the definition and properties of total variation distance used in the OSI construction.

\begin{definition}
    Let $\cF_n$ be a distribution and $V = \{v_1 < \dots < v_n\} \sim \cF_n$. 
    Then $\cF_n$ is $\epsilon$-OSI over $n$-subsets of $X$ if $d_{TV}(V_I, V_J) \leq \epsilon$ for all $I, J \subseteq [n], |I| = |J|$,
    where $V_I = \{v_i: i \in I\}$.
\end{definition}

\begin{lemma}[\cite{gravin2023online}]
    There exists a distribution that is $\epsilon$-OSI over $n$-subsets of $\mathbbm{N}$ for any $\epsilon$.
\end{lemma}

We proceed to define the distribution $\cF_{n+1}$ from which we draw the $n+1$ values of $V$. Let $S = \{s_1 < \dots < s_{n+1}\}$ be sampled according to an $\frac{1}{n^2}$-OSI distribution. Let $v_i = n^{s_i}$ for all $i \in [n+1]$ and $V = \{v_1 < v_2 < \dots < v_{n+1}\}$ with distribution $\cF_{n+1}$.

We now show a property of the constructed distribution.
\begin{restatable}{lemma}{MaxValueGapOSI}
\label{lem: max value constructed distribution osi}
    $\cF_{n+1}$ is an $\frac{1}{n^2}$-OSI distribution over $(n+1)$-subsets of $\mathbbm{N}$.
\end{restatable}

\begin{proof}
    Let $\cD_{n+1}$ be an $\frac{1}{n^2}$-OSI distribution over $(n+1)$-subsets of $\mathbbm{N}$ and $S = \{s_1 < \dots < s_{n+1}\} \sim \cD_{n+1}$. 
    Also let $g(x) = n^{x}$ and define the following mapping for any set $X = \{x_1 < \dots < x_k\}$ where $k \in [n+1]$:
    \begin{align*}
        W(X) = (g(x_1), \dots, g(x_{k})).
    \end{align*}
    Notice that $W(S) \sim \cF_{n+1}$, so we proceed to show that $W(S)$ satisfies the definition of $\frac{1}{n^2}$-OSI.
    Then for any $I, J \subseteq [n+1]$ such that $|I|= |J|$:
    \begin{align*}
        d_{TV}(W(S)_{I}, W(S)_{J}) 
        = d_{TV}(W(S_I), W(S_J))
        \leq d_{TV}(S_I, S_J)
        \leq \frac{1}{n^2},
    \end{align*}
    where the equality is because $g(x)$ is strictly increasing so the rank of $s_i$ in $S$ is the same as the rank of $n^{s_i}$ in $W(S)$, the first inequality is due to \cref{lem: total variation mapping} and the second inequality is because $S$ is sampled from an $\frac{1}{n^2}$-OSI distribution.
\end{proof}

First, we reduce the objective from ratio to the probability of accepting the best candidate, by leveraging the exponential gaps between the values.
\begin{restatable}{lemma}{MaxValueReductionObjective}
\label{lem: max value ordinal objective}
    For all algorithms $\alg$ for secretary with max-value predictions and $i \in \{n, n+1\}$:
    \[
        \E_{V \sim \cF_{n+1}}\Big[\E\big[\Gamma(\alg,\pi,v_{n+1},V\setminus\{v_i\})\big]\Big]
        \le \Pr_{V\sim\mathcal F_{n+1}}\big[\alg(\pi,v_{n+1},V\setminus\{v_i\})=r(1)\big]+\frac{1}{n}.
    \]
\end{restatable}

\begin{proof}
    Fix $i \in \{n, n+1\}$:
    \begin{align*}
        &\E\left[ v(\alg(\pi, v_{n+1}, V \setminus \{v_i\})) \right] \\
        =\ &\E\left[ v(\alg(\pi, v_{n+1}, V \setminus \{v_i\})) \cdot \mathbbm{1}\{ \alg(\pi, v_{n+1}, V \setminus \{v_i\}) = r(1) \} \right] \\ 
        &+ \E\left[ v(\alg(\pi, v_{n+1}, V \setminus \{v_i\})) \cdot \mathbbm{1}\{ \alg(\pi, v_{n+1}, V \setminus \{v_i\}) \neq r(1) \} \right] \\
        \leq\ &\max \left(V\setminus\{v_i\} \right) \cdot \left( \Pr\left[ \alg(\pi, v_{n+1}, V \setminus \{v_i\}) = r(1) \right] + \frac{1}{n} \right), \tag{1}
    \end{align*}
    where the inequality is because $\alg(\pi, v_{n+1}, V \setminus \{v_i\}) \neq r(1)$, implies $v(\alg(\pi, v_{n+1}, V \setminus \{v_i\})) \leq v_{n-1} = n^{s_{n-1}} \leq \frac{\max \left(V\setminus\{v_i\} \right)}{n}$.
    Then:
    \begin{align*}
        &\E_{V \sim \cF_{n+1}} \left[ \E\big[\Gamma(\alg,\pi,v_{n+1},V\setminus\{v_i\})\big] \right] \\
        = \ &\E_{V \sim \cF_{n+1}} \left[ \frac{\E\left[ v(\alg(\pi, v_{n+1}, V \setminus \{v_i\})) \right]}{\max \left(V\setminus\{v_i\} \right)} \right] \\
        \leq \ &\Pr_{V \sim \cF_{n+1}}\left[ \alg(\pi, v_{n+1}, V \setminus \{v_i\}) = r(1) \right] + \frac{1}{n},
    \end{align*}
    where the inequality is due to (1).
\end{proof}

Next, we reduce to secretary with ordinal max-value predictions.
\begin{restatable}{lemma}{MaxValueOrdinalAlgorithmReduction}
\label{lem: max value reduction to ordinal algorithms}
    Let $\alg$ be an anonymous algorithm for secretary with max-value predictions. There exists an anonymous algorithm $\ord$ for secretary with ordinal max-value predictions such that for $i \in \{n, n+1\}$:
    \[
        \Pr_{V \sim \cF_{n+1}}\left[ \alg(\pi, v_{n+1}, V \setminus \{v_i\}) = r(1) \right] \leq \Pr_{V \sim \cF_{n+1}}\left[ \ord(\pi, v_{n+1}, V \setminus \{v_i\}) = r(1) \right] + \frac{1}{n}.
   \]
\end{restatable}

To prove the above result, we give a simulator (\Cref{alg: max value ordinal simulation}) which samples a numerical prediction before any candidates arrive, then assigns each arriving candidate a value consistent with its observed relative rank and comparison. It feeds the fixed prediction and the assigned values to the cardinal algorithm and follows its acceptance decisions. 

\begin{algorithm}[ht]
    \caption{Ordinal Simulation}
    \label{alg: max value ordinal simulation}
    \begin{algorithmic}[1]
        \Require Anonymous cardinal algorithm $\alg$, $\frac{1}{n^2}$-OSI distribution $\cF_{n+1}$ over $(n+1)$-subsets of $\mathbb{N}$
        \Ensure The selected candidate
        \State $\tilde{V} \gets \emptyset$ \Comment{values sampled for low candidates}
        \State $m \gets 0$ \Comment{number of low candidates so far}
        \State $\mathit{sel} \gets \emptyset$ \Comment{accepted candidate}
        \State Sample $V = \{v_1 < \dots < v_{n+1}\} \sim \cF_{n+1}$
        \For{timestep $t = 1, \dots, n$}
            \State Candidate $\pi(t)$ arrives, with comparison $\hat{c}_{\pi(t)}$
            \If{$\hat{c}_{\pi(t)} = -1$}
                \State $m \gets m + 1$
                \State $\rho \gets$ rank of $\pi(t)$ among the $m$ low candidates arrived so far (rank $1$ is the smallest)\label{line:max-value-sim-rank}
                \State Sample $\tilde{W} = \{\tilde{w}_1 < \dots < \tilde{w}_{n+1}\} \sim
                    \left( \cF_{n+1} \middle| \tilde{W}_{[m] \setminus \{\rho\}} = \tilde{V},\ \tilde{w}_{n+1} = v_{n+1} \right)$\label{line:max-value-sim-sample}
                \If{sampling $\tilde{W}$ fails}
                    \State \Return $\mathit{sel}$ \Comment{$\emptyset$ if no candidate was accepted}
                \EndIf
                \State $\tilde{v}_{t} \gets \tilde{w}_{\rho}$
                \State $\tilde{V} \gets \tilde{V} \cup \{\tilde{v}_{t}\}$\label{line:max-value-sim-store}
            \ElsIf{$\hat{c}_{\pi(t)} = 0$}
                \State $\tilde{v}_{t} \gets v_{n+1}$
            \EndIf
            \If{$\mathit{sel} = \emptyset$ and $\alg$ with prediction $v_{n+1}$ and observed values $\tilde{v}_1, \dots, \tilde{v}_t$ accepts $\pi(t)$}
                \State $\mathit{sel} \gets \pi(t)$ \Comment{accept $\pi(t)$}
            \EndIf
        \EndFor
        \State \Return $\mathit{sel}$
    \end{algorithmic}
\end{algorithm}

The following lemma shows that the sampled set $\tilde{V}$ is close in distribution to the values $V$ sampled from $\cF_{n+1}$ which implies that sampling fails with low probability.
We introduce notation for the proof.
Sampling in line~\ref{line:max-value-sim-sample} fails exactly when the event it conditions on has probability $0$.
The analysis may refer to $\pi$, even though \cref{alg: max value ordinal simulation} does not observe it: we write $\tilde{v}_{\pi(t)} = \tilde{v}_t$ for the value assigned to the candidate arriving at time $t$, and $\tilde{V}_{\pi[k]}$ for the set $\tilde{V}$ after step $k$, with $\tilde{V}_{\pi[k]} = \emptyset$ if sampling fails in step $k$ or earlier.
For $k \in \{0\} \cup [n]$, let $m_k = |\{j \le k : \hat{c}_{\pi(j)} = -1\}|$.
For $k \in [n]$ with $\hat{c}_{\pi(k)} = -1$, let $\rho_k$ be the value of $\rho$ in line~\ref{line:max-value-sim-rank} at step $k$ and $J_k = [m_k] \setminus \{\rho_k\}$.
For a random object $A$ and a value $p$, let $A \mid p$ denote the distribution of $A$ conditioned on $v_{n+1} = p$.
\begin{lemma}
\label{lem: max value failure probability}
    Let $V = \{v_1 < \dots < v_{n+1}\} \sim \cF_{n+1}$ and $\tilde{V}$ be sampled as in \cref{alg: max value ordinal simulation}. 
    Then for all $\pi$ and $k \in \{0\} \cup [n]$:
    \[
        \E_{v_{n+1}}\Bigl[ d_{TV}\bigl(\tilde{V}_{\pi[k]} \mid v_{n+1},\ V_{[m_k]} \mid v_{n+1}\bigr) \Bigr] \le \frac{k}{n^2}.
    \]
\end{lemma}
\begin{proof}
    Fix $\pi$. We prove the bound by induction on $k$.
    For $k = 0$, both $\tilde{V}_{\pi[0]}$ and $V_{[m_0]}$ are empty, so the distance is $0$.
    For $k \in [n]$ with $\hat{c}_{\pi(k)} = 0$, no value is added in step $k$, so $\tilde{V}_{\pi[k]} = \tilde{V}_{\pi[k-1]}$
    and $m_k = m_{k-1}$, and the bound follows by the induction hypothesis.
    For $k \in [n]$ with $\hat{c}_{\pi(k)} = -1$, we have $m_k = m_{k-1} + 1$ and:
    \begin{align*}
        \E_{v_{n+1}}\Bigl[ d_{TV}\bigl(\tilde{V}_{\pi[k]} \mid v_{n+1},\ V_{[m_k]} \mid v_{n+1}\bigr) \Bigr]
        &= \E_{v_{n+1}}\Bigl[ d_{TV}\bigl(\tilde{V}_{\pi[k]} \mid v_{n+1},\
            V_{J_k} \cup \{v_{\rho_k}\} \mid v_{n+1}\bigr) \Bigr]\\
        &\le \E_{v_{n+1}}\Bigl[ d_{TV}\bigl(\tilde{V}_{\pi[k-1]} \mid v_{n+1},\ V_{J_k} \mid v_{n+1}\bigr) \Bigr]\\
        &\le \E_{v_{n+1}}\Bigl[ d_{TV}\bigl(\tilde{V}_{\pi[k-1]} \mid v_{n+1},\ V_{[m_{k-1}]} \mid v_{n+1}\bigr) \Bigr]\\
        &\qquad + \E_{v_{n+1}}\Bigl[ d_{TV}\bigl(V_{[m_{k-1}]} \mid v_{n+1},\ V_{J_k} \mid v_{n+1}\bigr) \Bigr]\\
        &\le \frac{k-1}{n^2} + d_{TV}\bigl(V_{[m_{k-1}] \cup \{n+1\}},\ V_{J_k \cup \{n+1\}}\bigr)\\
        &\le \frac{k-1}{n^2} + \frac{1}{n^2} \\
        &= \frac{k}{n^2},
    \end{align*}
    where the first line holds because $V_{[m_k]} = V_{J_k} \cup \{v_{\rho_k}\}$ as $J_k \cup \{\rho_k\} = [m_k]$,
    the second line follows by \cref{lem: total variation mapping} for every value $p$ of $v_{n+1}$: by
    lines~\ref{line:max-value-sim-sample} and~\ref{line:max-value-sim-store}, given $v_{n+1} = p$ and $\tilde{V}_{\pi[k-1]}$,
    if the event that $V_{J_k} = \tilde{V}_{\pi[k-1]}$ and $v_{n+1} = p$ has positive probability, then $\tilde{V}_{\pi[k]}$ is
    obtained from $\tilde{V}_{\pi[k-1]}$ by adding an element distributed as $v_{\rho_k}$ conditioned on this event, as the earlier
    values occupy the positions $[m_k] \setminus \{\rho_k\} = J_k$ and $v_{n+1}$ occupies position $n+1$, and otherwise sampling fails
    and $\tilde{V}_{\pi[k]} = \emptyset$, which includes the case of a failure in an earlier step, as then $\tilde{V}_{\pi[k-1]} = \emptyset$
    and $|J_k| = m_{k-1} \ge 1$, since sampling happens only in steps with $\hat{c}_{\pi(j)} = -1$; applied to $V_{J_k} \mid p$, this
    randomized mapping always adds an element, as $V_{J_k}$ given $v_{n+1} = p$ takes only values of positive probability, and gives
    $V_{J_k} \cup \{v_{\rho_k}\} \mid p$; so both sets in the first line are obtained from $\tilde{V}_{\pi[k-1]} \mid p$ and
    $V_{J_k} \mid p$, respectively, by the same randomized mapping,
    the third and fourth lines follow by \cref{lem: total variation triangle inequality} for every value of $v_{n+1}$,
    the fifth line follows by the induction hypothesis for the left term, and for the right term because
    $(V_I, v_{n+1})$ and $V_{I \cup \{n+1\}}$ determine each other for $I \subseteq [n]$, as $v_{n+1}$ is the largest element,
    and because
    $\E_{v_{n+1}}\bigl[d_{TV}(A \mid v_{n+1}, B \mid v_{n+1})\bigr] = d_{TV}\bigl((A, v_{n+1}), (B, v_{n+1})\bigr)$ for any
    random objects $A, B$, which follows from the definition of total variation distance by writing
    $\Pr[A = a, v_{n+1} = p] = \Pr[v_{n+1} = p] \Pr[A = a \mid v_{n+1} = p]$ and likewise for $B$,
    and the sixth line holds because $\cF_{n+1}$ is $\frac{1}{n^2}$-OSI and $[m_{k-1}] \cup \{n+1\}$ and $J_k \cup \{n+1\}$ are
    both subsets of $[n+1]$ of size $m_k$.
\end{proof}

\begin{proof}[Proof of \cref{lem: max value reduction to ordinal algorithms}]
    Let $\ord$ be \cref{alg: max value ordinal simulation} with input $\alg$.
    Then $\ord$ is anonymous, since its decisions depend only on the relative ranks and comparisons of the arriving candidates and on its own samples.
    For $i \in \{n, n+1\}$, the number of candidates with $\hat{c}_{\pi(t)} = -1$ is $m_n = i - 1$,
    and we let $\tilde{V}^i = \tilde{V}_{\pi[n]}$ if $i = n+1$ and $\tilde{V}^i = \tilde{V}_{\pi[n]} \cup \{v_{n+1}\}$ if $i = n$
    be the values that $\ord$ assigns to the candidates.
    Then:
    \begin{align*}
        &\Pr\left[ \alg(\pi, v_{n+1}, V \setminus \{v_i\}) = r(1) \right]\\
        =\ &\E_{\pi, v_{n+1}}\Bigl[ \Pr\bigl[ \alg(\pi, v_{n+1}, V \setminus \{v_i\}) = r(1) \bigm| \pi, v_{n+1} \bigr] \Bigr]\\
        \le\ &\E_{\pi, v_{n+1}}\Bigl[ \Pr\bigl[ \alg(\pi, v_{n+1}, \tilde{V}^i) = r(1),\ |\tilde{V}_{\pi[n]}| = m_n \bigm| \pi, v_{n+1} \bigr]\\
            &\qquad + d_{TV}\bigl(\tilde{V}_{\pi[n]} \mid v_{n+1},\ V_{[m_n]} \mid v_{n+1}\bigr) \Bigr]\\
        \le\ &\Pr\left[ \alg(\pi, v_{n+1}, \tilde{V}^i) = r(1),\ |\tilde{V}_{\pi[n]}| = m_n \right] + n \cdot \frac{1}{n^2}\\
        \le\ &\Pr\left[ \ord(\pi, v_{n+1}, V \setminus \{v_i\}) = r(1) \right] + \frac{1}{n},
    \end{align*}
    where the first line is the law of total probability,
    the second line, which spans two rows, holds because $\alg$ is anonymous, so, for fixed $\pi$, $v_{n+1}$ and random decisions of
    $\alg$, the run of $\alg$ on a set of $n$ values is determined by the values in arrival order, which are determined by the set,
    as each value is assigned to the arriving candidate with the matching rank, so the event that the set of values has $n$ elements
    and $\alg$ accepts $r(1)$ on it is an event of the set of values, whose probabilities under two distributions differ by at most
    their total variation distance; the sets of values are $V_{[m_n]}$ and $\tilde{V}_{\pi[n]}$ for $i = n+1$, and
    $V_{[m_n]} \cup \{v_{n+1}\}$ and $\tilde{V}_{\pi[n]} \cup \{v_{n+1}\}$ for $i = n$, whose distance is at most
    $d_{TV}(\tilde{V}_{\pi[n]} \mid v_{n+1}, V_{[m_n]} \mid v_{n+1})$ by \cref{lem: total variation mapping} as $v_{n+1}$
    is fixed; the set $V \setminus \{v_i\}$ always has $n$ elements, and the set of values for $\tilde{V}_{\pi[n]}$ has $n$ elements
    if and only if $|\tilde{V}_{\pi[n]}| = m_n$, as $\tilde{V}_{\pi[n]}$ does not contain $v_{n+1}$ and $n \ge 2$; finally, the bound
    holds for every fixed random decisions of $\alg$, so also after averaging over them, as they are independent of the values,
    the third line follows by the law of total probability for the left term, and for the right term by
    \cref{lem: max value failure probability} with $k = n$ for every $\pi$, which bounds
    $\E_{v_{n+1}}\bigl[d_{TV}(\tilde{V}_{\pi[n]} \mid v_{n+1}, V_{[m_n]} \mid v_{n+1})\bigr]$ by $n \cdot \frac{1}{n^2}$ for every $\pi$,
    and so also its expectation over $\pi$, as $\pi$ is independent of $V$,
    and the fourth line holds because $|\tilde{V}_{\pi[n]}| = m_n$ implies that sampling never fails, as $m_n = i - 1 \ge n - 1 \ge 1$,
    so $\ord$ runs until step $n$ and, at each timestep $t$ until it accepts, runs $\alg$ with the same random decisions on
    $\tilde{v}_1, \dots, \tilde{v}_t$, which are the first $t$ values of $\tilde{V}^i$ in arrival order, so $\ord$ accepts exactly the
    candidate that $\alg$ accepts on the values $\tilde{V}^i$; hence the event in the third line is contained in the event that $\ord$
    accepts $r(1)$, and $n \cdot \frac{1}{n^2} = \frac{1}{n}$.
\end{proof}

We are ready to prove \cref{lem: max value reduction}, by combining \cref{lem: max value ordinal objective} and \cref{lem: max value reduction to ordinal algorithms}.
\begin{proof}[Proof of \cref{lem: max value reduction}]
    Let $\ord$ be the anonymous algorithm for secretary with ordinal max-value predictions from \cref{lem: max value reduction to ordinal algorithms} that corresponds to $\alg$.
    We start with the first part of the statement:
    \begin{align*}
        \Pr\left[ \ord(\pi, \hat{c}^1, r) = r(1) \right]
        &= \Pr_{V \sim \cF_{n+1}}\left[ \ord(\pi, v_{n+1}, V \setminus \{v_{n+1}\}) = r(1) \right] \\
        &\geq \Pr_{V \sim \cF_{n+1}}\left[ \alg(\pi, v_{n+1}, V \setminus \{v_{n+1}\}) = r(1) \right] - \frac{1}{n} \\
        &\geq \E_{V \sim \cF_{n+1}}\Big[\E\big[\Gamma(\alg,\pi,v_{n+1},V\setminus\{v_{n+1}\})\big]\Big] - \frac{2}{n} \\
        &\geq \beta - \frac{2}{n},
    \end{align*}
    where the first line is because $\ord$ only observes ordinal ranks and comparisons and not the values of $V$, the second line is due to \cref{lem: max value reduction to ordinal algorithms}, the third line is due to \cref{lem: max value ordinal objective} and the fourth line is by the assumption that $\alg$ is $\beta$-robust.
    For the second part of the statement:
    \begin{align*}
        \inf_V \E\big[\Gamma(\alg,\pi,v_{n+1},V\setminus\{v_n\})\big]
        &\leq \E_{V \sim \cF_{n+1}} \left[ \E\big[\Gamma(\alg,\pi,v_{n+1},V\setminus\{v_n\})\big] \right] \\
        &\leq \Pr_{V \sim \cF_{n+1}}\left[ \alg(\pi, v_{n+1}, V \setminus \{v_{n}\}) = r(1) \right] + \frac{1}{n} \\
        &\leq \Pr_{V \sim \cF_{n+1}}\left[ \ord(\pi, v_{n+1}, V \setminus \{v_{n}\}) = r(1) \right] + \frac{2}{n} \\
        &= \Pr\left[ \ord(\pi, \hat{c}^2, r) = r(1) \right] + \frac{2}{n},
    \end{align*}
    where the first line is because the left-hand side is minimizing over the possible values $V$, the second line is due to \cref{lem: max value ordinal objective}, the third line is due to \cref{lem: max value reduction to ordinal algorithms} and the fourth line is because $\ord$ only observes ordinal ranks and comparisons and not the values of $V$. 
\end{proof}

\subsubsection{Upper Bound via LP}\label{subsec: max value linear program appendix}
Our LPs which bound the tradeoffs over the two hard instances are as follows:
\begin{table}[ht]
\centering
\caption{Primal and Dual Linear Programming Formulations}
\label{tab:max-value-primal-dual}
    \begin{tabular}{p{0.46\textwidth} p{0.46\textwidth}}
        \toprule
        \textbf{Primal LP} & \textbf{Dual LP} \\ 
        \midrule
        $\begin{aligned}[t]
            \max\quad & \frac{1}{n}\sum_{t=1}^{n}y_t \quad & \\
            \text{s.t.} \quad & \frac{1}{n} \sum_{t=1}^n x_t \ge \beta - \frac{2}{n} & \\
            \quad & y_t \leq 1 - \sum_{k = 1}^{t-1} \frac{x_k}{k} \quad &\forall t \in [n] \\
            \quad & x_t \leq 1 - \sum_{k = 1}^{t-1} \frac{x_k}{k} \quad &\forall t \in [n] \\
            \quad & x_t, y_t \geq 0 \quad &\forall t \in [n]
        \end{aligned}$
        &
        $\begin{aligned}[t]
            \min\quad &\sum_{t=1}^{n} (\mu_t + \lambda_t) - \beta \gamma + \frac{2 \gamma}{n} \\
            \text{s.t.} \quad & \mu_t + \frac{1}{t} \sum_{k = t+1}^{n} (\mu_k + \lambda_k) \geq \frac{\gamma}{n} \quad &\forall t \in [n] \\ \\
            &\lambda_t \geq \frac{1}{n} \quad &\forall t \in [n] \\ \\
            &\mu_t, \lambda_t, \gamma \geq 0 \quad &\forall t \in [n]
        \end{aligned}$ \\ 
        \bottomrule
    \end{tabular}
\end{table}

For $t \in [n]$, let $B_t = \bigl\{r^{-1}(\pi(t)) < \min_{t' < t} r^{-1}(\pi(t'))\bigr\}$ be the event that $\pi(t)$ is
the best so far, and let $\ord$ be an anonymous algorithm for secretary with ordinal max-value predictions that is $\left(\beta - \frac{2}{n} \right)$-robust on the hard instances.
\[
    x^o_t = \Pr\bigl[\ord(\pi, \hat{c}^1, r) = \pi(t) \bigm| B_t\bigr],
    \qquad
    y^o_t = \Pr\bigl[\ord(\pi, \hat{c}^2, r) = \pi(t) \bigm| \hat{c}^2_{\pi(t)} = 0\bigr].
\]

We first show that we can find a feasible solution to the primal LP and that the objective is an upper bound on the consistency of $\ord$.
\begin{restatable}{lemma}{MaxValueAlgorithmFeasibleSolution}
\label{lem: max value algorithm feasible}
    Let $\ord$ be an anonymous algorithm for secretary with ordinal max-value predictions that is $\left( \beta - \frac{2}{n} \right)$-robust on the hard instances.
    Then $x^o$, $y^o$ is a feasible solution to the Primal LP and the consistency of $\ord$ is at most $\frac{1}{n} \sum_{t=1}^{n} y^o_t$. 
\end{restatable}

\begin{proof}
    For the first constraint, we compute:
    \begin{align*}
        \beta - \frac{2}{n}
        &\le \Pr\bigl[\ord(\pi, \hat{c}^1, r) = r(1)\bigr]\\
        &= \sum_{t=1}^{n} \Pr\bigl[\ord(\pi, \hat{c}^1, r) = \pi(t),\ \pi(t) = r(1)\bigr]\\
        &= \sum_{t=1}^{n} \Pr\bigl[\ord(\pi, \hat{c}^1, r) = \pi(t),\ B_t\bigr] \cdot \frac{t}{n}\\
        &= \sum_{t=1}^{n} \frac{1}{t}\, x^o_t \cdot \frac{t}{n} \\
        &= \frac{1}{n} \sum_{t=1}^{n} x^o_t,
    \end{align*}
    where the first line holds because $\ord$ is $\left( \beta - \frac{2}{n} \right)$-robust on the hard instances,
    the second line holds because the events for different $t$ are disjoint,
    the third line holds because $\pi(t) = r(1)$ implies $B_t$, and given the relative order of the first $t$ arrivals
    and the internal randomness, which determine $B_t$ and, since $\ord$ is anonymous, whether $\ord(\pi, \hat{c}^1, r) = \pi(t)$, the set of the
    first $t$ arrivals is a uniform $t$-subset, so that on $B_t$ we have $\pi(t) = r(1)$ with probability $\frac{t}{n}$,
    and the fourth line uses $\Pr[B_t] = \frac{1}{t}$ and the definition of $x^o_t$.
 
    For the constraint on $x^o_t$, we compute:
    \begin{align*}
        x^o_t
        &= \Pr\bigl[\ord(\pi, \hat{c}^1, r) = \pi(t) \bigm| B_t\bigr]\\
        &\le 1 - \sum_{k=1}^{t-1} \Pr\bigl[\ord(\pi, \hat{c}^1, r) = \pi(k) \bigm| B_t\bigr]\\
        &\le 1 - \sum_{k=1}^{t-1} \Pr\bigl[\ord(\pi, \hat{c}^1, r) = \pi(k),\ B_k \bigm| B_t\bigr]\\
        &= 1 - \sum_{k=1}^{t-1} \Pr\bigl[\ord(\pi, \hat{c}^1, r) = \pi(k),\ B_k\bigr]\\
        &= 1 - \sum_{k=1}^{t-1} \frac{x^o_k}{k},
    \end{align*}
    where the first line is the definition of $x^o_t$,
    the second line holds because accepting $\pi(t)$ requires that nothing is accepted before $t$,
    and acceptances at different steps are disjoint,
    the third line drops the part of each event where $\pi(k)$ is not the best so far,
    the fourth line holds because for $k < t$, since $\ord$ is anonymous, the event is determined by the relative order of the first $k$ arrivals
    and the internal randomness, which are independent of $B_t$,
    and the fifth line uses $\Pr[B_k] = \frac{1}{k}$ and the definition of $x^o_k$.
 
    For the constraint on $y^o_t$, note that $\hat{c}^2_{\pi(t)} = 0$ if and only if $\pi(t) = n$. We compute:
    \begin{align*}
        y^o_t
        &= \Pr\bigl[\ord(\pi, \hat{c}^2, r) = \pi(t) \bigm| \pi(t) = n\bigr]\\
        &\le 1 - \sum_{k=1}^{t-1} \Pr\bigl[\ord(\pi, \hat{c}^2, r) = \pi(k),\ B_k \bigm| \pi(t) = n\bigr]\\
        &= 1 - \sum_{k=1}^{t-1} \Pr\bigl[\ord(\pi, \hat{c}^1, r) = \pi(k),\ B_k \bigm| \pi(t) = n\bigr]\\
        &= 1 - \sum_{k=1}^{t-1} \Pr\bigl[\ord(\pi, \hat{c}^1, r) = \pi(k),\ B_k\bigr]\\
        &= 1 - \sum_{k=1}^{t-1} \frac{x^o_k}{k},
    \end{align*}
    where the first line is the definition of $y^o_t$,
    the second line holds by the same two steps as the second and third lines above,
    the third line holds because $\ord$ is anonymous, so on $\{\pi(t) = n\}$ the two runs see the same observations up to step $t-1$,
    as $\hat{c}^1$ and $\hat{c}^2$ differ only at candidate $n$, which has not arrived yet,
    and therefore, with the same internal randomness, make the same decisions at every $k < t$,
    the fourth line holds because for $k < t$, since $\ord$ is anonymous, the event is determined by the relative order of the first $k$ arrivals
    and the internal randomness, and this relative order is uniform and independent of which candidate arrives at step $t$,
    and the fifth line uses $\Pr[B_k] = \frac{1}{k}$ and the definition of $x^o_k$.
    
    Finally, $x^o_t, y^o_t \ge 0$ since they are probabilities, so $x^o$, $y^o$ is a feasible solution.
 
    For the consistency, we compute:
    \begin{align*}
        \Pr\left[ \ord(\pi, \hat{c}^2, r) = r(1) \right]
        &= \Pr\bigl[\ord(\pi, \hat{c}^2, r) = n \bigr]\\
        &= \sum_{t=1}^{n} \Pr\bigl[\ord(\pi, \hat{c}^2, r) = \pi(t),\ \pi(t) = n\bigr]\\
        &= \sum_{t=1}^{n} \Pr[\pi(t) = n] \cdot \Pr\bigl[\ord(\pi, \hat{c}^2, r) = \pi(t) \bigm| \pi(t) = n\bigr]\\
        &= \frac{1}{n} \sum_{t=1}^{n} y^o_t,
    \end{align*}
    where the first line holds because $r(1) = n$,
    the second line holds because the events for different $t$ are disjoint,
    the third line is the definition of conditional probability,
    and the fourth line uses $\Pr[\pi(t) = n] = \frac{1}{n}$ and the definition of $y^o_t$,
    as $\hat{c}^2_{\pi(t)} = 0$ if and only if $\pi(t) = n$.
    Since $\ord$ is anonymous, its consistency is $\Pr\left[ \ord(\pi, \hat{c}^2, r) = r(1) \right]$, as shown in \cref{subsec: max value hard instances}, which completes the proof.
\end{proof}

We now construct a feasible solution to the Dual LP such that its objective is upper bounded, which implies an upper bound for the objective of the optimal solution.
\begin{restatable}{lemma}{MaxValueFeasibleDualObjective}
\label{lem: max value dual feasible objective}
    For all $\beta \in \left( 0, \frac{1}{e} - \frac{1}{\sqrt{n}} \right)$, there exists a feasible solution $\mu_t, \lambda_t, \gamma$ to the Dual LP whose objective is at most
    $\beta + e^{W_0(-\beta)} + \frac{4}{\sqrt{n}}$.
\end{restatable}

We first prove the following lemma, which helps us specify a feasible solution to the Dual LP.
\begin{lemma}
    \label{lem: max value ordinal dual feasible}
    Let $\beta \in \left( 0, \frac{1}{e} - \frac{1}{\sqrt{n}} \right)$ and
    $\xi_t = \frac{1}{n}\Bigl((\gamma+1)\Bigl(1 - \sum_{k=t}^{n-1}\frac{1}{k}\Bigr) - 1\Bigr)$ for all $t \in [n]$.
    Then $\gamma = \frac{\beta}{e^{W_0(-\beta)} - \beta}$, $\lambda_t = \frac{1}{n}$, $\mu_t = \max(\xi_t, 0)$ for all $t \in [n]$ is a feasible solution
    to the Dual LP.
\end{lemma}
\begin{proof}
    Since $\beta \in (0, 1/e)$, we have $W_0(-\beta) \in (-1, 0)$, and $W_0(-\beta)\, e^{W_0(-\beta)} = -\beta$ gives
    $\frac{\beta}{e^{W_0(-\beta)}} = -W_0(-\beta) \in (0, 1)$, so $e^{W_0(-\beta)} > \beta$ and $\gamma \ge 0$;
    also $\mu_t \ge 0$ and $\lambda_t = \frac{1}{n}$, so the nonnegativity and $\lambda$-constraints hold.
    For the remaining constraints, we use that for $0 \le t \le n-1$,
    \begin{align*}
        \sum_{k=t+1}^{n} \xi_k = \frac{1}{n}\Bigl((\gamma+1)\Bigl(1 + t\sum_{k=t+1}^{n-1}\frac{1}{k}\Bigr) - (n-t)\Bigr), \tag{1}
    \end{align*}
    which holds because $\sum_{k=t+1}^{n}\sum_{j=k}^{n-1}\frac{1}{j} = \sum_{j=t+1}^{n-1}\frac{j-t}{j}
    = (n-1-t) - t\sum_{j=t+1}^{n-1}\frac{1}{j}$.
    Then for every $t \in [n]$:
    \begin{align*}
        \mu_t + \frac{1}{t}\sum_{k=t+1}^{n} (\mu_k + \lambda_k)
        &\ge \xi_t + \frac{1}{t}\sum_{k=t+1}^{n} \xi_k + \frac{n-t}{nt}\\
        &= \xi_t + \frac{\gamma+1}{n}\Bigl(\frac{1}{t} + \sum_{k=t+1}^{n-1}\frac{1}{k}\Bigr) - \frac{n-t}{nt} + \frac{n-t}{nt}\\
        &= \frac{1}{n}\Bigl((\gamma+1)\Bigl(1 - \sum_{k=t}^{n-1}\frac{1}{k}\Bigr) - 1\Bigr)
            + \frac{\gamma+1}{n}\sum_{k=t}^{n-1}\frac{1}{k}\\
        &= \frac{\gamma}{n},
    \end{align*}
    where the first line holds because $\mu_k \ge \xi_k$ for all $k$ and $\lambda_k = \frac{1}{n}$,
    the second line follows by (1),
    the third line substitutes $\xi_t$ and uses $\frac{1}{t} + \sum_{k=t+1}^{n-1}\frac{1}{k} = \sum_{k=t}^{n-1}\frac{1}{k}$,
    and the fourth line cancels the sums.
    Hence the solution is feasible.
\end{proof}

We proceed to prove \cref{lem: max value dual feasible objective}, by upper bounding the objective of the solution of \cref{lem: max value ordinal dual feasible}.
\begin{proof}[Proof of \cref{lem: max value dual feasible objective}]
    Let $\xi_t = \frac{1}{n}\Bigl((\gamma+1)\Bigl(1 - \sum_{k=t}^{n-1}\frac{1}{k}\Bigr) - 1\Bigr)$ for all $t \in [n]$.
    Then $\gamma = \frac{\beta}{e^{W_0(-\beta)} - \beta}$, $\lambda_t = \frac{1}{n}$, $\mu_t = \max(\xi_t, 0)$ for all $t \in [n]$ is a feasible solution
    to the Dual LP due to \cref{lem: max value ordinal dual feasible}.

    For its objective, note that $\xi_t$ is increasing in $t$ and $\xi_n = \frac{\gamma}{n} \ge 0$,
    so $\tau = \min\{t \in [n] : \xi_t \ge 0\}$ exists, $\mu_t = \xi_t$ for $t \ge \tau$ and $\mu_t = 0$ for $t < \tau$.
    We compute:
    \begin{align*}
        \sum_{t=1}^{n} (\mu_t + \lambda_t) - \beta\gamma + \frac{2 \gamma }{n}
        &= \sum_{t=\tau}^{n} \xi_t + 1 - \beta\gamma + \frac{2 \gamma }{n} \\
        &= \frac{1}{n}\Bigl((\gamma+1)\Bigl(1 + (\tau-1)\sum_{k=\tau}^{n-1}\frac{1}{k}\Bigr) - (n-\tau+1)\Bigr) + 1 - \beta\gamma + \frac{2 \gamma }{n} \\
        &\le \frac{1}{n}\Bigl((\gamma+1)\bigl(1 - (\tau-1)W_0(-\beta)\bigr) - (n-\tau+1)\Bigr) + 1 - \beta\gamma + \frac{2 \gamma }{n} \\
        &= \frac{(\gamma+1)\tau}{n} - \beta\gamma + \frac{2 \gamma }{n} \\
        &\le (\gamma+1)\Bigl(e^{W_0(-\beta)} + \frac{2}{n}\Bigr) - \beta\gamma + \frac{2 \gamma }{n} \\
        &\le e^{W_0(-\beta)} + \beta + \frac{4(\gamma+1)}{n}, \tag{1}
    \end{align*}
    where the first line holds because $\mu_t = 0$ for $t < \tau$ and $\sum_{t=1}^{n}\lambda_t = 1$,
    the second line is the identity above with $t = \tau - 1$,
    the third line holds because $\xi_\tau \ge 0$ means $\sum_{k=\tau}^{n-1}\frac{1}{k} \le \frac{\gamma}{\gamma+1}$,
    and $\frac{\gamma}{\gamma+1} = \frac{\beta}{e^{W_0(-\beta)}} = -W_0(-\beta)$,
    the fourth line uses $-(\gamma+1)W_0(-\beta) = \gamma$,
    the fifth line holds because $\tau \le e^{W_0(-\beta)} n + 2$: this is clear if $\tau \le 2$, and otherwise
    $\xi_{\tau-1} < 0$ gives
    $-W_0(-\beta) < \sum_{k=\tau-1}^{n-1}\frac{1}{k} \le \int_{\tau-2}^{n-1}\frac{dx}{x} = \log\frac{n-1}{\tau-2}$,
    so $\tau - 2 < e^{W_0(-\beta)}(n-1)$,
    the sixth line holds because $\gamma + 1 = \frac{e^{W_0(-\beta)}}{e^{W_0(-\beta)} - \beta}$ gives
    $(\gamma+1)\, e^{W_0(-\beta)} - \beta\gamma = \frac{e^{2W_0(-\beta)} - \beta^2}{e^{W_0(-\beta)} - \beta} = e^{W_0(-\beta)} + \beta$.

    Next, we bound the last term of (1):
    \begin{align*}
        \frac{4(\gamma + 1)}{n}
        &= \frac{4}{n} \cdot \frac{e^{W_0(-\beta)}}{e^{W_0(-\beta)} - \beta} \\
        &= \frac{4}{n} \cdot \frac{e^{W_0(-\beta)}}{e^{W_0(-\beta)} + W_0(-\beta)\, e^{W_0(-\beta)}} \\
        &= \frac{4}{n (1 + W_0(-\beta))} \\
        &\le \frac{4}{n (1 - e\beta)} \\
        &\le \frac{4}{e \sqrt{n}} \\
        &\le \frac{4}{\sqrt{n}},
        \tag{2}
    \end{align*}
    where the first line is the definition of $\gamma$, the second line follows from $W_0(-\beta)\, e^{W_0(-\beta)} = -\beta$, which is the definition of $W_0$, the third line is due to dividing by $e^{W_0(-\beta)}$, the fourth line is because $W_0(-\beta) \ge -e\beta$, which holds as $x \mapsto x e^{x}$ is increasing on $[-1, \infty)$, $-e\beta \in [-1, 0)$, and $(-e\beta)\, e^{-e\beta} \le -\beta$, which is equivalent to $e^{1 - e\beta} \ge 1$, i.e., $e\beta \le 1$, the fifth line is due to the assumption $\beta \le \frac{1}{e} - \frac{1}{\sqrt{n}}$, which gives $1 - e\beta \ge \frac{e}{\sqrt{n}}$, and the sixth line is because $e \ge 1$.

    Combining (1) and (2) gives the statement.
\end{proof}

Finally, we return to prove \cref{lem: max value ordinal upper bound}.
\begin{proof}[Proof of \cref{lem: max value ordinal upper bound}]
    Let $\ord$ be an anonymous algorithm for secretary with ordinal max-value predictions that is $\left( \beta - \frac{2}{n} \right)$-robust on the hard instances.
    By \cref{lem: max value algorithm feasible} there are $x^o_t, y^o_t$ that are feasible solutions to the Primal LP and whose objective is the consistency of $\ord$.
    Let $\mu^*_t, \lambda^*_t, \gamma^*$ be an optimal solution for the Dual LP.
    Then $\ord$ has consistency:
    \begin{align*}
        \Pr\left[ \ord(\pi, \hat{c}^2, r) = r(1) \right]
        \leq \frac{1}{n}\sum_{t=1}^{n} y^o_t 
        \leq \sum_{t=1}^{n}\left( \mu^*_t + \lambda^*_t \right) - \beta \gamma^* +  \frac{2 \gamma^*}{n} 
        \leq \beta + e^{W_0(-\beta)} + \frac{4}{\sqrt{n}},
    \end{align*}
    the first inequality is due to \cref{lem: max value algorithm feasible}, the second inequality is due to weak duality and the third inequality is due to \cref{lem: max value dual feasible objective}.
\end{proof}
\newpage

\section{Omitted Proofs from \texorpdfstring{\cref{sec: position predictions}}{Section \getrefnumber{sec: position predictions}}}
\label{sec: omitted proofs position predictions}

\subsection{Anonymous Reduction and Position Prediction LPs}

\LemAnonymous*
\begin{proof}
 Let $\alg$ be an arbitrary $\alpha$-consistent and $\beta$-robust
algorithm. For a permutation $\sigma \in \Pi$ of the candidate
identities and a ranking $r \in \R$, let $\sigma r$ denote the ranking
obtained by relabeling every candidate according to $\sigma$, i.e.,  $(\sigma r)(k) = \sigma(r(k))$ for every $k\in[n].$ Similarly, for an arrival order $\pi\in\Pi$, let $\sigma\pi$ denote the
arrival order $(\sigma\pi)(t)=\sigma(\pi(t))$
    for every $t\in[n].$

For every $\sigma\in\Pi$, define the relabeled algorithm
$\alg^\sigma$ as follows. Whenever a candidate with identity $i$
arrives, $\alg^\sigma$ presents the identity $\sigma(i)$ to $\alg$,
while preserving all observed relative-rank information, and uses the
same position prediction $\hat t$. If the simulated copy of $\alg$
accepts $\sigma(i)$, then $\alg^\sigma$ accepts $i$.
Equivalently, for every ranking $r$, arrival order $\pi$, and prediction
$\hat t$,
\[
    \alg^\sigma(\pi,\hat t,r)
    \stackrel{d}{=}
    \sigma^{-1}\!\left(
        \alg(\sigma\pi,\hat t,\sigma r)
    \right),
\]
where $\stackrel{d}{=}$ denotes equality in distribution. This defines a valid online algorithm because the relabeling can be performed online and preserves all observed relative-rank information.

Now define $\overline{\alg}$ by drawing $\sigma$ uniformly at random
from $\Pi$ before any candidate arrives and then running
$\alg^\sigma$. We first show that $\overline{\alg}$ is anonymous. Fix any relabeling
$\tau\in\Pi$. For every $r,\pi,\hat t$, we have
\begin{align*}
    \overline{\alg}(\tau\pi,\hat t,\tau r)
    &\stackrel{d}{=}
    \sigma^{-1}
    \left(
        \alg(\sigma\tau\pi,\hat t,\sigma\tau r)
    \right).
\end{align*}
Let $\sigma'=\sigma\tau$. Since $\sigma$ is uniform over $\Pi$, so is
$\sigma'$. Moreover, $\sigma=\sigma'\tau^{-1}$ and hence
$\sigma^{-1}=\tau(\sigma')^{-1}$. The anonymity of $\overline{\alg}$ then follows since
\begin{align*}
    \overline{\alg}(\tau\pi,\hat t,\tau r)
    \stackrel{d}{=}
    \tau(\sigma')^{-1}
    \left(
        \alg(\sigma'\pi,\hat t,\sigma' r)
    \right) 
    \stackrel{d}{=}
    \tau\!\left(
        \overline{\alg}(\pi,\hat t,r)
    \right).
\end{align*}

We next show that $\overline{\alg}$ is $\beta$-robust. Fix an arbitrary
ranking $r\in\R$ and an arbitrary prediction $\hat t\in[n]$. For a
fixed $\sigma\in\Pi$,
\begin{align*}
\Pr
    \left[
        \alg^\sigma(\pi,\hat t,r)=r(1)
    \right]  \stackrel{(1)}{=}
    \Pr
    \left[
        \alg(\sigma\pi,\hat t,\sigma r)
        =\sigma(r(1))
    \right] \stackrel{(2)}{=}
    \Pr
    \left[
        \alg(\pi,\hat t,\sigma r)
        =(\sigma r)(1)
    \right]  \stackrel{(3)}{\geq} \beta
\end{align*}
where (1) is by definition of $\alg^\sigma$, (2) 
is because $\pi$ is uniformly distributed over
$\Pi$, and therefore $\sigma\pi$ is also uniformly distributed over
$\Pi$, and (3) since $\alg$ is $\beta$-robust and $\sigma r$ is a 
ranking. Averaging over the
uniformly random choice of $\sigma$ gives    $\Pr
    \left[
        \overline{\alg}(\pi,\hat t,r)=r(1)
    \right]
    \geq \beta$. Since this holds for every $r\in\R$ and every $\hat t\in[n]$,
$\overline{\alg}$ is $\beta$-robust.

It remains to show that $\overline{\alg}$ is $\alpha$-consistent. Recall
that in the position-prediction model the correct prediction is $\rho(r,\pi)=\pi^{-1}(r(1)).$
Crucially, this prediction is invariant under relabeling. Indeed, for
every $\sigma\in\Pi$,
\begin{align*}
    \rho(\sigma r,\sigma\pi)
    =
    (\sigma\pi)^{-1}\bigl((\sigma r)(1)\bigr) 
    =
    (\sigma\pi)^{-1}\bigl(\sigma(r(1))\bigr) 
    =
    \pi^{-1}\sigma^{-1}\bigl(\sigma(r(1))\bigr) 
    =
    \pi^{-1}(r(1)) 
    =
    \rho(r,\pi).
\end{align*}
Thus, when $\alg^\sigma$ is given the correct prediction for
$(r,\pi)$, the simulated copy of $\alg$ is given the correct
prediction for the relabeled instance and arrival order
$(\sigma r,\sigma\pi)$. Consequently, for every fixed $\sigma\in\Pi$,
\begin{align*}
\Pr
    \left[
        \alg^\sigma
        \bigl(\pi,\rho(r,\pi),r\bigr)=r(1)
    \right] 
& =
    \Pr
    \left[
        \alg
        \bigl(
            \sigma\pi,
            \rho(r,\pi),
            \sigma r
        \bigr)
        =(\sigma r)(1)
    \right] \\
& =
    \Pr
    \left[
        \alg
        \bigl(
            \sigma\pi,
            \rho(\sigma r,\sigma\pi),
            \sigma r
        \bigr)
        =(\sigma r)(1)
    \right] \\
& \geq \alpha,
\end{align*}
where the final inequality follows from the $\alpha$-consistency of
$\alg$. By averaging over permutations $\sigma$, we have $\Pr
    \left[
        \overline{\alg}
        \bigl(\pi,\rho(r,\pi),r\bigr)=r(1)
    \right]
    \geq \alpha.$ Since this holds for every $r\in\R$, $\overline{\alg}$ is
$\alpha$-consistent.

We have therefore shown that every $\alpha$-consistent and
$\beta$-robust algorithm can be replaced by an anonymous algorithm
that is also $\alpha$-consistent and $\beta$-robust.
\end{proof}

\subsection{Technical Lemmas}

We start by stating the results of \cite{Buchbinder_LP_2010}, which give the closed formulas for $q_n(\tau), q_n^{\star}$ and $\tau_n^{\star}$.
\begin{lemma}[Lemma 3 of \cite{Buchbinder_LP_2010}]
\label{lem: closed forms buchbinder}
    For all $n \geq 2$ and $\tau \in \{1, \dots, n\}$, $q_n(\tau) = \frac{\tau}{n} \sum_{j = \tau+1}^{n} \frac{1}{j-1}$ and $\tau_n^{\star}$ is the unique $\tau \in \{1, \dots, n-1\}$ satisfying $\sum_{j=\tau+2}^{n} \frac{1}{j-1} < 1 \leq \sum_{j = \tau + 1}^{n} \frac{1}{j-1}$.
\end{lemma}

\noindent The following lemma is a harmonic sum property used to show that \textsc{PosPred} is well-defined.
\begin{lemma}
\label{lem: harmonic sums not one}
For any integers $1 \leq a < b$,
\[
    \sum_{j=a}^{b}\frac{1}{j} \neq 1.
\]
\end{lemma}
\begin{proof}
Let $2^k$ be the largest power of $2$ dividing some integer in $\{a,\ldots,b\}$. By definition $k \geq 1$ as $a < b$ implies that both $a$ and $a+1$ are contained in $\{a, \dots, b\}$, and one of $a$ and $a+1$ is even.

We claim that there is a unique $m \in \{a, \dots, b\}$ divisible by $2^k$. Suppose for the sake of contradiction that two such distinct integers exist. By the maximality of $k$, neither is divisible by $2^{k+1}$, so they can be written as $2^k(2r+1)$ and $2^k(2s+1)$ for some nonnegative integers $r < s$. It follows that
\begin{align*}
    2^k(2r+1) &< 2^k(2r+2) \\
    &= 2^{k+1}(r+1) \\
    &\leq 2^{k+1}(s) \\
    &= 2^k (2s) \\
    &< 2^k (2s+1)
\end{align*}
Thus, $2^{k+1}(r+1) \in \{2^k(2r+1), \dots, 2^k(2s+1)\} \subseteq \{a, \dots, b\}$
and $2^{k+1} \mid 2^{k+1}(r+1)$, contradicting the maximality of $k$. Thus, there is a unique $m \in \{a, \dots, b\}$ divisible by $2^k$.

Now, suppose for the sake of contradiction $\sum_{j=a}^{b}\frac{1}{j} = 1$. We have that
\[
    \lcm\{a, \dots, b\} \sum_{j=a}^{b}\frac{1}{j}
    = \frac{\lcm\{a, \dots, b\}}{m} + \sum_{\substack{j=a\\j\neq m}}^{b}\frac{\lcm\{a, \dots, b\}}{j}.
\]
The equality follows by splitting the summation into $j = m$ and $j \neq m$ terms. The left-hand side is even as the interval $\{a, \dots, b\}$ contains an even integer. However, the right-hand side is odd; the first term is odd as by the definition of $k$, the largest power of $2$ dividing both $\lcm\{a, \dots, b\}$ and $m$ is $2^k$, and the second term is even as for every $j \neq m$, the integer $j$ is not divisible by $2^k$ by the uniqueness of $m$, so $\lcm\{a, \dots, b\}/j$ is even. Thus, the parity of the left and right-hand sides do not match, contradicting the original statement.
\end{proof}

\noindent We now give some properties of $q_n$, which \textsc{PosPred} uses in its acceptance probabilities.
\begin{lemma}
\label{lem: properties of q}
    For any $n \geq 3$ and $\beta \in [0, q_n^{\star}]$,
\begin{enumerate}[(i)]
    \item $q_n(\tau)$ is strictly decreasing on $\tau \in \{\tau_n^{\star}, \dots, n\}$.
    \item for all $\tau \in \{1, \dots, n-1\}$,
    $q_n(\tau) - q_n(\tau + 1) \leq \frac{1}{n}$.
    \item $q_n^{\star} \geq q_n\left(\floor{\frac{n}{e}}\right)\geq \frac{1}{e}$.
\end{enumerate}
\end{lemma}
\begin{proof}
We have
\begin{align*}
    q_n(\tau) - q_n(\tau + 1) 
    &= \frac{\tau}{n} \sum_{j=\tau+1}^{n} \frac{1}{j-1} - \frac{\tau+1}{n} \sum_{j=\tau+2}^{n} \frac{1}{j-1} \\
    &= \frac{1}{n} - \frac{1}{n} \sum_{j=\tau+2}^{n} \frac{1}{j-1} \\
    &= \frac{1}{n} \left(1 - \sum_{j = \tau+1}^{n-1} \frac{1}{j}\right).
\end{align*}
By the definition of $\tau_n^{\star}$ and the fact that the harmonic sum is decreasing in $t$, the right-hand side is always positive for $t \geq \tau_n^{\star}$, so $q_n$ is decreasing on $t \in \{\tau_n^{\star}, \dots, n\}$, proving (i).

The above result also gives us a simple bound for all $\tau \in \{1, \dots, n-1\}$:
\begin{align*}
    q_n(\tau) - q_n(\tau + 1) 
    &= \frac{1}{n} \left(1 - \sum_{j = \tau+1}^{n-1} \frac{1}{j}\right) \leq \frac{1}{n}
\end{align*}
where the second inequality follows as the harmonic sum is always nonnegative. This proves (ii).

For (iii), we have
\begin{align*}
q_n^{\star} &\geq q_n\left(\floor{\frac{n}{e}}\right) \\
&= \frac{\floor{\frac{n}{e}}}{n} \left( \frac{1}{\floor{\frac{n}{e}}} + \sum_{j=\floor{\frac{n}{e}}+1}^{n-1} \frac{1}{j} \right) \\
&\geq \frac{\floor{\frac{n}{e}}}{n} \left( \frac{1}{\floor{\frac{n}{e}}} + \int_{\floor{\frac{n}{e}}+1}^{n} \frac{1}{x} dx \right) \\
&= \frac{\floor{\frac{n}{e}}}{n} \left( \frac{1}{\floor{\frac{n}{e}}} + \int_{\frac{n}{e}}^{n} \frac{1}{x} dx
-\int_{\frac{n}{e}}^{\floor{\frac{n}{e}}+1} \frac{1}{x} dx
\right) \\
&= \frac{\floor{\frac{n}{e}}}{n} \left( \frac{1}{\floor{\frac{n}{e}}} + 1 - \int_{\frac{n}{e}}^{\floor{\frac{n}{e}}+1} \frac{1}{x} dx
\right) \\
&\geq \frac{\floor{\frac{n}{e}}}{n}
\left( \frac{1}{\floor{\frac{n}{e}}} + 1
- \frac{\floor{\frac{n}{e}} + 1 - \frac{n}{e}}{\floor{\frac{n}{e}}} \right) \\
&= \frac{\floor{\frac{n}{e}}}{n} \cdot \frac{\frac{n}{e}}{\floor{\frac{n}{e}}} \\
&= \frac{1}{e}.
\end{align*}
The first line follows from the optimality of $q_n^{\star}$. The second line follows from the definition of $q_n$ and separating the first term from the summation. The third line follows from $1/j$ being decreasing in $j$ and replacing the summation with an integral bound. The fourth line follows from splitting the integral at $n/e$. The fifth line follows from evaluating the second integral. The sixth line follows as $x \geq n/e \geq \floor{n/e}$ on the interval of integration and so $-1/x \geq -1/\floor{n/e}$. The sixth and seventh lines follow from simplification.
\end{proof}

With the above lemmas, we are ready to show that $\pospred$ is well-defined.

\begin{lemma}\label{lem:posPredWellDefined}
For any $n \geq 3$ and $\beta \in [0, q_n^{\star}]$, $\pospred$ is well-defined.
\end{lemma}

\begin{proof}
We verify that the two randomized acceptance probabilities in \textsc{PosPred} are well-defined. First, suppose $\hat t \leq \tau_n^{\star}$. We have $q_n^{\star} - \beta \geq 0$ as $\beta \in [0, q_n^{\star}]$ and
\begin{align*}
    \frac{q_n^{\star}}{\hat t} - \frac{1}{n} &\geq \frac{q_n^{\star}}{\tau_n^{\star}} - \frac{1}{n} \\
    &= \frac{1}{n} \sum_{j=\tau_n^{\star} + 1}^n \frac{1}{j-1} - \frac{1}{n} \\
    &= \frac{1}{n} \left( \sum_{j=\tau_n^{\star} + 1}^n \frac{1}{j-1} - 1 \right) \\
    &> 0
\end{align*}
where the first line follows as $\hat t \leq \tau_n^{\star}$, the second line follows from the definition of $q_n^{\star}$, and the final line as $\tau_n^{\star} \leq n-2$ (for $n \geq 3$, if $\tau_n^{\star} = n-1$, then $\sum_{j=\tau_n^{\star} +1}^n \frac{1}{j-1} = \frac{1}{n - 1} < 1$, contradicting the definition of $\tau_n^{\star}$), which implies $1 < \sum_{j = \tau_n^{\star} + 1}^{n} \frac{1}{j-1}$ by \Cref{lem: harmonic sums not one} and the definition of $\tau_n^{\star}$. Thus, the probability is well-defined. 

For the randomized probability in line $14$, the definition of $\beta$ implies $q_n(\tau_{\beta} + 1) \leq \beta \leq q_n(\tau_{\beta})$, or $\beta - q_n(\tau_{\beta} + 1) \leq q_n(\tau_{\beta}) - q_n(\tau_{\beta} + 1)$ Furthermore, $\tau_{\beta} \geq \tau_n^{\star}$ by definition, so \Cref{lem: properties of q}(i) implies $q_n(\tau_{\beta}) - q_n(\tau_{\beta} + 1) > 0$. Combined, these imply that the probability is well-defined:
\begin{align*}
    0 \leq \frac{\beta-q_n(\tau_{\beta} + 1)}{q_n(\tau_{\beta})-q_n(\tau_{\beta} + 1)} \leq 1.
\end{align*}
Thus, \textsc{PosPred} is well-defined.
\end{proof}

\subsection{Consistency and Robustness Guarantees of \texorpdfstring{\textnormal{\pospred}}{PosPred}}
\label{subsec: position predictions omitted proofs robustness}

For every arrival order $\pi$, position prediction
$\hat t \in [n]$, and $\beta\in[0,q_n^\star]$, we let $\pospred(\beta,\pi,\hat t)$ denote the candidate that is accepted by $\pospred$ with parameter $\beta$. The probabilities in this section are taken over the arrival order $\pi$ and the internal randomness of $\pospred$.

We first prove the robustness guarantees. In \cref{lem:posPredRobustness}, we show that $\pospred$ with parameter $\beta$ accepts $r(1)$ with probability at least $\beta$ for any prediction $\hat{t} \in [n]$.
\begin{restatable}{lemma}{LemPositionRobustness}
\label{lem:posPredRobustness} 
    For all $\beta \in [0, q_n^{\star}]$, $\pospred$ with parameter $\beta$ is $\beta$-robust.
\end{restatable}

We split the proof in three cases over $\hat{t}$: (i) $\hat{t} \leq \tau_n^{\star}$, (ii) $\tau_n^{\star} < \hat{t} \leq \tau_{\beta} + 1$, (iii) $\hat{t} > \tau_{\beta} + 1$. We handle each case separately in \cref{lem: position predictions robustness low prediction}, \cref{lem: position predictions robustness medium prediction} and  \cref{lem: position predictions robustness high prediction} respectively.

Let $A \sim \mathrm{Bernoulli}\left( \min\left\{1,\,\frac{q^{\star}_n - \beta}{q^{\star}_n / \hat t - 1/n}\right\} \right)$ for $\hat t \leq \tau_n^{\star}$ and $B \sim \mathrm{Bernoulli}\left( \frac{\beta - q_n(\tau_{\beta} + 1)}{q_n(\tau_{\beta}) - q_n(\tau_{\beta} + 1)} \right)$ for $\hat t \geq \tau_{\beta} + 2$. $A$ indicates whether the random decision in line~\ref{line:pospred-early-accept} results in an acceptance and $B$ indicates whether the random decision in line~\ref{line:pospred-late-accept} results in an acceptance. Note that it is equivalent for $\pospred$ to sample $A$ and $B$ before any arrivals, since lines~\ref{line:pospred-early-accept} and~\ref{line:pospred-late-accept} are only reached at most once by $\pospred$.

\begin{restatable}{lemma}{LemPositionRobustnessLowPred}
\label{lem: position predictions robustness low prediction}
    For all $\beta \in [0, q_n^{\star}]$ and $\hat{t} \leq \tau_n^{\star}$, we have that $\Pr\left[ \pospred(\beta, \pi, \hat{t}) = r(1) \right] \geq \beta$.
\end{restatable}
\begin{proof}
    Let $E_{t} = \mathbf{1}\{r^{-1}(\pi(t)) < \min_{t' < t} r^{-1}(\pi(t'))\}$ be an indicator for whether the $t$-th arrival is best-so-far, with $E_1 = 1$ as a boundary definition.
    We have that:
    \begin{align*}
        &\Pr\left[\pospred(\beta, \pi, \hat{t}) = r(1) \right] \\
        =\ &\Pr\left[\pospred(\beta, \pi, \hat{t}) = r(1), \pi^{-1}(r(1)) = \hat{t} \right] + \Pr\left[\pospred(\beta, \pi, \hat{t}) = r(1), \pi^{-1}(r(1)) > \tau_n^{\star} \right] \\
        =\ &\Pr[A = 1, \pi^{-1}(r(1)) = \hat t] + q_n^{\star}\left( 1 - \Pr[E_{\hat t} = 1, A = 1]\right) \\
        =\ &\Pr[A = 1] \Pr[\pi^{-1}(r(1)) = \hat t] + q_n^{\star}\left( 1 - \Pr[E_{\hat t} = 1] \Pr[A = 1]\right) \\
        =\ &\frac{1}{n}\Pr[A = 1] + q_n^{\star}\left( 1 - \frac{1}{\hat t} \Pr[A = 1]\right) \\
        =\ &q_n^{\star} - \left(\frac{q_n^{\star}}{\hat t} - \frac{1}{n} \right) \Pr[A = 1]\\        
        =\ &q_n^{\star} - \left(\frac{q_n^{\star}}{\hat t} - \frac{1}{n} \right)\min\left\{1,\, \frac{q_n^{\star}-\beta}{q_n^{\star}/\hat t-1/n}\right\} \\
        \geq\ &q_n^{\star} - \left(\frac{q_n^{\star}}{\hat t} - \frac{1}{n} \right)\cdot \frac{q_n^{\star}-\beta}{q_n^{\star}/\hat t-1/n} \\
        =\ &\beta.
    \end{align*}
    The first line follows by the law of total probability since the algorithm can only accept at $t = \hat t$ and $t > \tau_n^{\star}$. The first term in the second line follows as if $\pi^{-1}(r(1)) = \hat t$, $\hat t$ is the best-so-far, so the algorithm accepts only when $A = 1$. The second term in the second line follows as if the algorithm does not accept at $\hat t$, it accepts the first best-so-far arrival after $\tau_n^{\star}$ and accepts $r(1)$ with probability $q_n^{\star}$. In particular, this acceptance depends only on $E_{\tau_n^{\star} + 1}, \dots, E_n$, which are all independent of the acceptance at $\hat t$, which depends only on $E_{\hat t}$ and $A$. The third line follows from the independence of $A$ and the arrival order $\pi$, as well as $E_{\hat t}$ and $A$. The fourth line follows as $r(1)$ arrives at $\hat t$ with probability $1/n$, and as $\hat t$ is best-so-far with probability $1/\hat t$. The fifth line follows from rearranging. The sixth line from the definition of $A$. The seventh follows from upper-bounding $\min\left\{1,\, \frac{q_n^{\star}-\beta}{q_n^{\star}/\hat t-1/n}\right\} \leq \frac{q_n^{\star}-\beta}{q_n^{\star}/\hat t-1/n}$.
\end{proof}

\begin{restatable}{lemma}{LemPositionRobustnessMediumPred}
\label{lem: position predictions robustness medium prediction}
    For all $\beta \in [0, q_n^{\star}]$ and $\tau_n^{\star} < \hat{t} \leq \tau_{\beta} + 1$, we have that $\Pr\left[ \pospred(\beta, \pi, \hat{t}) = r(1) \right] \geq \beta$.
\end{restatable}
\begin{proof}
    We have that:
    \begin{align*}
        \Pr\left[\pospred(\beta, \pi, \hat{t}) = r(1) \right]
        = q_n(\hat{t} - 1)
        \geq q_n(\tau_{\beta})
        \geq \beta,
    \end{align*}
    where the equality follows because the algorithm accepts any best-so-far arrival after $\hat{t} - 1$, therefore the probability of accepting $r(1)$ is $q_n(\hat{t} - 1)$, the first inequality is because $\hat{t} - 1 \leq \tau_{\beta}$ and $q_n$ is decreasing for all $t \geq \tau_n^{\star}$ and the second inequality is by definition of $\tau_{\beta}$.
\end{proof}

\begin{restatable}{lemma}{LemPositionRobustnessHighPred}
\label{lem: position predictions robustness high prediction}
    For all $\beta \in [0, q_n^{\star}]$ and $\hat{t} > \tau_{\beta} + 1$, we have that $\Pr\left[ \pospred(\beta, \pi, \hat{t}) = r(1) \right] \geq \beta$.
\end{restatable}
\begin{proof}
    We have that:
    \begin{align*}
        \Pr\left[\pospred(\beta, \pi, \hat{t}) = r(1) \right]
        &= \Pr\left[\pospred(\beta, \pi, \hat{t}) = r(1) \mid B = 1 \right] \cdot \Pr[B=1] \\ 
        &+ \Pr\left[\pospred(\beta, \pi, \hat{t}) = r(1) \mid B = 0\right] \cdot \Pr[B = 0] \\
        &= q_n(\tau_{\beta}) \cdot \frac{\beta - q_n(\tau_{\beta} + 1)}{q_n(\tau_{\beta}) - q_n(\tau_{\beta} + 1)} \\
        &\quad + q_n(\tau_{\beta} + 1) \cdot \left(1 -\frac{\beta - q_n(\tau_{\beta} + 1)}{q_n(\tau_{\beta}) - q_n(\tau_{\beta} + 1)} \right) \\
        &= \beta,
    \end{align*}
    where the first line follows by the law of total probability, the second line follows because when $B=1$ the algorithm accepts any best-so-far arrival after $\tau_{\beta}$ and when $B=0$ it accepts any best-so-far arrival after $\tau_{\beta} + 1$, so the probability of accepting $r(1)$ is $q_n(\tau_{\beta})$ and $q_n(\tau_{\beta} + 1)$ respectively.
\end{proof}

\begin{proof}[Proof of \cref{lem:posPredRobustness}]
    By \cref{lem: position predictions robustness low prediction,lem: position predictions robustness medium prediction,lem: position predictions robustness high prediction} we have that for all $\hat{t} \in [n]$, the probability of $\pospred$ accepting $r(1)$ is $\Pr\left[ \pospred(\beta, \pi, \hat{t}) = r(1) \right] \geq \beta$. This immediately implies the statement.
\end{proof}

For every $\hat t \in [n]$ and $\beta \in [0, q_n^{\star}]$, we define the consistency contribution of prediction $\hat t$ to be
\[
    c_{n, \hat t}(\beta) := \Pr[\pospred(\beta, \pi, \hat{t}) = r(1)\mid \pi^{-1}(r(1)) = \hat t].
\]

We first derive an exact expression for each consistency contribution.
\begin{lemma}
\label{lem: fixed prediction consistency for pospred}
    For any $\hat t \in [n]$ and $\beta \in [0, q_n^{\star}]$, 
    \begin{align*}
        c_{n, \hat t}(\beta)
        = \begin{cases}
            \min\left\{1,\,\frac{q^{\star}_n - \beta}{q^{\star}_n / \hat t - 1/n}\right\} & \hat t \leq \tau_n^{\star} \\
            1 & \tau_n^{\star} + 1 \leq \hat t \leq \tau_{\beta} + 1 \\
            \frac{1}{\hat t - 1}\left(\tau_{\beta} + 1 - \frac{\beta - q_n(\tau_{\beta} + 1)}{q_n(\tau_{\beta}) - q_n(\tau_{\beta} + 1)}\right) & \hat t \geq \tau_{\beta} + 2
        \end{cases}.  
    \end{align*}
\end{lemma}
\begin{proof} 
    The first branch follows as when $\hat{t} \leq \tau_n^{\star}$, the earliest $t$ for which the algorithm can accept a best-so-far arrival is $\hat{t}$. The second branch follows as when $\hat{t} \in [\tau_n^{\star} + 1, \tau_{\beta} + 1]$, the algorithm deterministically accepts a best-so-far arrival on $\hat{t}$. The third branch follows as when $\hat{t} > \tau_{\beta} + 1$, with probability $\frac{\beta - q_n(\tau_{\beta} + 1)}{q_n(\tau_{\beta}) - q_n(\tau_{\beta} + 1)}$ we accept any best-so-far arrival starting from $\tau_{\beta} + 1$ and with probability $1 - \frac{\beta - q_n(\tau_{\beta} + 1)}{q_n(\tau_{\beta}) - q_n(\tau_{\beta} + 1)}$ we accept any best-so-far arrival starting from $\tau_{\beta} + 2$. This also uses the fact that conditional on the best candidate arriving at time $\hat t > \tau$, a $\tau$-threshold policy accepts the best candidate when the best among the first $\hat t -1$ candidates arrives among the first $\tau$, with probability $\frac{\tau}{\hat t - 1}$.
\end{proof}

We define $\alpha_n(\beta)$ to be the exact consistency of \textsc{PosPred} with input $\beta$:
\begin{align*}
    \alpha_n(\beta) := \frac{1}{n} \sum_{\hat t = 1}^n c_{n, \hat t}(\beta).
\end{align*}
where the uniform average is due to the randomness over arrival orders $\pi$.

\begin{lemma}\label{lem: properties of fixed prediction consistency for pospred}
    For each $\hat t \in [n]$, the function $c_{n, \hat t}$ is continuous, piecewise affine, and nonincreasing on the interval $[0, q_n^{\star}]$. 
\end{lemma}
\begin{proof} 
    From \cref{lem: fixed prediction consistency for pospred} we have that: 
    \begin{equation}\label{consistency-contributions}
        c_{n, \hat t}(\beta)
        = \begin{cases}
            \min\left\{1,\,\frac{q^{\star}_n - \beta}{q^{\star}_n / \hat t - 1/n}\right\}, & \hat t \leq \tau_n^{\star} \\
            1, & \tau_n^{\star} + 1 \leq \hat t \leq \tau_{\beta} + 1 \\
            \frac{1}{\hat t - 1}\left(\tau_{\beta} + 1 - \frac{\beta - q_n(\tau_{\beta} + 1)}{q_n(\tau_{\beta}) - q_n(\tau_{\beta} + 1)}\right), & \hat t \geq \tau_{\beta} + 2
        \end{cases}. \tag{1}     
    \end{equation}
    Fix $\hat t \in [n]$. If $\hat t \leq \tau_n^\star$, then the first branch of \Cref{consistency-contributions} is the minimum of a constant and an affine decreasing function of $\beta$. Thus, $c_{n, \hat t}$ is continuous, piecewise affine, and nonincreasing for $\hat t \leq \tau_n^{\star}$.

    Now suppose that $\hat t \geq \tau_n^{\star}+1$. On every interval
    $q_n(\tau+1) \leq \beta \leq q_n(\tau)$, the applicable branch of
    \Cref{consistency-contributions} is either constant or affine and
    decreasing. Moreover, at the common endpoint $\beta = q_n(\tau+1)$ of two consecutive intervals, the two descriptions agree: both equal $1$ when $\hat t \leq \tau+2$ and $(\tau+1)/(\hat{t} - 1)$ otherwise. Thus, the affine pieces are continuous. In conclusion, every $c_{n,\hat t}$ is continuous, piecewise affine, and nonincreasing on the interval $[0, q_n^{\star}]$.
\end{proof}

\begin{lemma}\label{lem: properties of consistency for pospred}
    The function $\alpha_n$ is continuous, piecewise affine, and nonincreasing on $[0, q_n^{\star}]$. It satisfies $\alpha_n(\beta) = 1$ for $\beta \in [0, 1/n]$ and is strictly decreasing on $[1/n, q_n^{\star}]$, with $\alpha_n(q_n^{\star}) = q_n^{\star}$.
\end{lemma}
\begin{proof}
    Since $\alpha_n$ is the average of the functions $c_{n,\hat t}$, which by \Cref{lem: properties of fixed prediction consistency for pospred} are continuous, piecewise affine over all $\beta \in [0, q_n^{\star}]$, and nonincreasing, it inherits these properties. Moreover, for $\beta \in [1/n, q_n^{\star}]$,
    \[
        c_{n,1}(\beta) = \frac{q_n^\star-\beta}{q_n^\star-1/n}
    \]
    is strictly decreasing. Since every other
    $c_{n,\hat t}$ is nonincreasing, their average $\alpha_n$ is strictly decreasing on this interval.
    
    Finally, the endpoints follow because for $\beta = 1/n$, $\tau_{1/n} = n - 1$, so $c_{n, \hat t}(1/n)=1$ for every $\hat t\in[n]$, and $\alpha_n(1/n)=1$. Since $\alpha_n$ is nonincreasing on $[0, 1/n]$ and upper-bounded by $1$ by definition, $\alpha_n(\beta) = 1$ for $\beta \in [0, 1/n]$. Furthermore, for $\beta = q_n^{\star}$ we have that:
    \begin{align*}
        \alpha_n(q_n^{\star}) 
        &= \frac{1}{n} \left( \sum_{\hat{t} = 1}^{\tau_n^{\star}} 0 + \sum_{\hat{t} = \tau_n^{\star} + 1}^{\tau_{n}^{\star} + 1} 1 + \sum_{\hat{t} = \tau_{n}^{\star} + 2}^{n} \frac{1}{\hat t - 1}\left(\tau_{n}^{\star} + 1 - \frac{q_n^{\star} - q_n(\tau_n^{\star} + 1)}{q_n(\tau_n^{\star}) - q_n(\tau_n^{\star} + 1)}\right) \right) \\
        &= \frac{1}{n} \left( 1 + \tau_{n}^{\star}  \sum_{\hat{t} = \tau_{n}^{\star} + 2}^{n} \frac{1}{\hat t - 1} \right) \\
        &= \frac{\tau_n^{\star}}{n} \left( \frac{1}{\tau_n^{\star}} + \sum_{\hat{t} = \tau_{n}^{\star} + 2}^{n} \frac{1}{\hat t - 1} \right) \\
        &= \frac{\tau_n^{\star}}{n} \sum_{\hat{t} = \tau_{n}^{\star} + 1}^{n} \frac{1}{\hat t - 1} \\
        &= q_n(\tau_n^{\star}) \\
        &= q_n^{\star},
    \end{align*}
    where the first line is by \cref{lem: fixed prediction consistency for pospred} and the definition of $\alpha_n$ and noticing that $\tau_{q_n^{\star}} = \tau_n^{\star}$, the second line is because $q_n(\tau_n^{\star}) = q_n^{\star}$ by definition so $\frac{q_n^{\star} - q_n(\tau_n^{\star} + 1)}{q_n(\tau_n^{\star}) - q_n(\tau_n^{\star} + 1)} = 1$, the third line is by factoring with $\tau_n^{\star}$, the fourth line is by including $\frac{1}{\tau_n^{\star}}$ in the sum, the fifth line is by definition of $q_n$ and the sixth line follows by definition of $q_n^{\star}$.
\end{proof}

\subsection{Upper and Lower Bounds for Consistency of \texorpdfstring{\textnormal{\pospred}}{PosPred}}\label{subsec: upper and lower bounds for consistency}

\begin{lemma}\label{lem: tau-beta lower bound}
For all $n \geq 3$ and $\beta \in \left[0, \frac{1}{e} - \frac{1}{n}\right]$, $\tau_{\beta} \geq \frac{n}{e}$.
\end{lemma}
\begin{proof}
We have
\begin{align*}
    q_n\left(\floor{\frac{n}{e}} + 1 \right) &\geq q_n\left(\floor{\frac{n}{e}}\right) - \frac{1}{n} \\
    &\geq \frac{1}{e} - \frac{1}{n} \\
    &\geq \beta
\end{align*}
The first and second lines follow from \Cref{lem: properties of q}. The final line follows as $\beta \leq \frac{1}{e} - \frac{1}{n}$.

Since $\beta \leq q_n\left(\floor{\frac{n}{e}} + 1 \right)$, the definition of $\tau_{\beta}$ implies 
\begin{align*}
    \tau_{\beta} &\geq \max\left\{\tau_n^{\star}, \floor{\frac{n}{e}} + 1\right\} \\
    &\geq \floor{\frac{n}{e}} + 1 \\
    &\geq \frac{n}{e}
\end{align*}
which implies the desired result.
\end{proof}

\begin{definition}\label{def: lambert function}
    The Lambert function $W_0: \left[-\frac{1}{e}, + \infty\right) \rightarrow [-1, \infty)$ is defined such that $W_0(x)$ is the unique $y \geq -1$ satisfying $x = y e^{y}.$
\end{definition}

\begin{lemma}
\label{lem: technical lemma for tau_beta}
    For all $n \geq 3$, the following hold:
    \begin{enumerate}[(i)]
        \item For all $\beta \in \left[0, \frac{1}{e} - \frac{1}{n}\right]$, $\frac{\tau_{\beta}}{n} \geq e^{W_0\left( -\beta - \frac{1}{n} \right)}$.
        \item For all $\beta \in \left[0, \frac{1}{e}\right]$, $\frac{\tau_{\beta}}{n} \leq e^{W_0\left(-\beta + \frac{2}{n}\right)}$.
    \end{enumerate}
\end{lemma}
\begin{proof}
    We start by upper and lower bounding $q_n(\tau)$ for $\tau > 1$. By \cref{lem: closed forms buchbinder} we have that $q_n(\tau) = \frac{\tau}{n} \sum_{j = \tau+1}^{n} \frac{1}{j-1}$. 
    We use integrals to bound the sum, and since $\frac{1}{j-1}$ is decreasing in $j$ we have that:
    \begin{align*}
        -\frac{\tau}{n} \log\left( \frac{\tau}{n} \right) 
        = \frac{\tau}{n} \int_{\tau+1}^{n+1} \frac{1}{x-1} dx 
        \leq q_n(\tau) 
        \leq \frac{\tau}{n} \int_{\tau}^{n} \frac{1}{x-1} dx 
        = - \frac{\tau}{n} \log\left( \frac{\tau-1}{n-1} \right). \tag{1}
    \end{align*}
    We also have
    \begin{align*}
        q_n(\tau_{\beta}) - \frac{1}{n} 
        \leq \beta 
        \leq q_n(\tau_{\beta}), \tag{2}
    \end{align*}
    where the upper bound is by definition of $\tau_{\beta}$ and the lower bound follows from $\beta \geq q_n(\tau_{\beta}+1) = q_n(\tau_{\beta}) - (q_n(\tau_{\beta}) - q_n(\tau_{\beta} + 1))\geq q_n(\tau_{\beta}) - \frac{1}{n}$ where the final inequality follows by \Cref{lem: properties of q}.
    Thus, when $\tau_{\beta} \geq 2$, we can upper and lower bound $q_n(\tau_{\beta})$ in (2) using (1) to get
    \begin{align*}
        - \frac{\tau_{\beta}}{n} \log\left( \frac{\tau_{\beta}}{n} \right) - \frac{1}{n} \leq \beta \leq - \frac{\tau_{\beta}}{n} \log\left( \frac{\tau_{\beta} - 1}{n-1} \right). \tag{3}
    \end{align*}
    We proceed to show the lower bound of the statement: for $\beta \in \left[0, \frac{1}{e} - \frac{1}{n}\right]$,
    \begin{align*}
        \frac{\tau_{\beta}}{n} 
        = e^{W_0\left( \frac{\tau_{\beta}}{n} \log\left( \frac{\tau_{\beta}}{n} \right) \right)}
        \geq e^{W_0\left( -\beta - \frac{1}{n} \right)},
    \end{align*}
    where the equality is because $\frac{\tau_{\beta}}{n} \geq \frac{1}{e}$ from \Cref{lem: tau-beta lower bound}  and the fact that $e^{W_0(x \log(x))} = x$ for all $x \geq \frac{1}{e}$ by the definition of $W_0$. The inequality follows as \Cref{lem: tau-beta lower bound} implies $\tau_{\beta} \geq 2$. Then, applying (3) gives $\frac{\tau_{\beta}}{n} \log\left( \frac{\tau_{\beta}}{n} \right) \geq -\beta - \frac{1}{n}$ and the result follows as $W_0$ and the exponential function are increasing.
    
    We now show the upper-bound of the statement, for $\beta \in \left[0, \frac{1}{e}\right]$. First, note that if $\tau_{\beta}/n \leq \frac{1}{e}$, then the upper bound holds:
    \begin{align*}
        \frac{\tau_{\beta}}{n} \leq \frac{1}{e} \leq e^{W_0\left(-\beta + \frac{2}{n}\right)}
    \end{align*}
    where the second inequality follows as $-\beta + \frac{2}{n} \geq - \frac{1}{e}+\frac{2}{n} > -\frac{1}{e}$ and the definition of $W_0$. 

    Now, suppose that $\frac{\tau_{\beta}}{n} > \frac{1}{e}$. We have that
    \begin{align*}
        \frac{\tau_{\beta}}{n} \log \left(\frac{\tau_{\beta}}{n}\right)
        &= \frac{\tau_{\beta}}{n} \log\left(\frac{\tau_{\beta}-1}{n-1} \cdot  \frac{\tau_{\beta}(n-1)}{(\tau_{\beta}-1)n} \right) \\
        &= \frac{\tau_{\beta}}{n} \log\left(\frac{\tau_{\beta}-1}{n-1}\right)
        + \frac{\tau_{\beta}}{n} \log \left( \frac{\tau_{\beta}(n-1)}{(\tau_{\beta}-1)n} \right) \\
        &\leq -\beta + \frac{\tau_{\beta}}{n} \log \left( 1 + \frac{n-\tau_{\beta}}{n(\tau_{\beta}-1)} \right) \\
        &\leq -\beta + \frac{\tau_{\beta}}{n} \cdot \frac{n-\tau_{\beta}}{n(\tau_{\beta}-1)} \\
        &= -\beta + \frac{1}{n} \cdot \frac{\tau_{\beta}}{\tau_{\beta}-1} \cdot \frac{n-\tau_{\beta}}{n} \\
        &\leq -\beta + \frac{2}{n}. \tag{4}\label{upper-bound-4}
    \end{align*}
    The third line follows as $\tau_{\beta} > n/e$ implies $\tau_{\beta} \geq 2$; this allows us to apply (3) to the first term and rewrite $\frac{\tau_{\beta}(n-1)}{(\tau_{\beta}-1)n} = 1+\frac{n-\tau_{\beta}}{n(\tau_{\beta}-1)}$. The fourth line follows as $n \geq \tau_{\beta}$ and $\log(1+x) \leq x$. The fifth line follows by rearranging. The final line follows as $\frac{\tau_{\beta}}{\tau_{\beta} - 1} \leq 2$ and $\frac{n-\tau_{\beta}}{n} \leq 1$. Thus,
    \begin{align*}
        \frac{\tau_{\beta}}{n} = e^{W_0\left( \frac{\tau_{\beta}}{n} \log\left( \frac{\tau_{\beta}}{n} \right) \right)} \leq e^{W_0 \left( -\beta + \frac{2}{n} \right)}.
    \end{align*}
    where the equality follows as $\frac{\tau_{\beta}}{n} > \frac{1}{e}$ and the fact that $e^{W_0(x \log(x))} = x$ for all $x \geq \frac{1}{e}$ by the definition of $W_0$. The inequality follows by (4) and the fact that $W_0$ and the exponential function are increasing.
\end{proof}

\ThmPositionRobustnessConsistency*

We give two lower bounds on the consistency of $\pospred$ for different values of $\beta$.
\begin{restatable}{lemma}{LemPositionConsistencyFirst}
\label{lem: position predictions consistency first}
    For all $\beta \in \left[0, \frac{1}{e} - \frac{1}{\log{n}}\right]$, $\pospred$ with parameter $\beta$ achieves $\left(\frac{\tau_{\beta}}{n} + \beta - \frac{\log{n}}{n}\right)$-consistency.
\end{restatable}
\begin{proof}
    We have that:
    \begin{align*}
        \alpha_n(\beta) 
        &= \frac{1}{n} \left( \sum_{\hat{t} = 1}^{\tau_n^{\star}} \min\left\{ 1, \frac{q_n^{\star} - \beta}{q_n^{\star}/\hat{t} - 1/n} \right\} + \sum_{\hat{t} = \tau_n^{\star} + 1}^{\tau_{\beta} + 1} 1 + \sum_{\hat{t} = \tau_{\beta} + 2}^{n} \frac{1}{\hat t - 1}\left(\tau_{\beta} + 1 - \frac{\beta - q_n(\tau_{\beta} + 1)}{q_n(\tau_{\beta}) - q_n(\tau_{\beta} + 1)}\right) \right) \\
        &\geq \frac{1}{n} \left( \sum_{\hat{t} = 1}^{\tau_n^{\star}} 1 - \log{n} + \sum_{\hat{t} = \tau_n^{\star} + 1}^{\tau_{\beta} + 1} 1 + \sum_{\hat{t} = \tau_{\beta} + 2}^{n} \frac{1}{\hat t - 1}\left(\tau_{\beta} + 1 - \frac{\beta - q_n(\tau_{\beta} + 1)}{q_n(\tau_{\beta}) - q_n(\tau_{\beta} + 1)}\right) \right) \\
        &\geq \frac{1}{n} \left( \sum_{\hat{t} = 1}^{\tau_n^{\star}} 1 - \log{n} + \sum_{\hat{t} = \tau_n^{\star} + 1}^{\tau_{\beta} + 1} 1 + \tau_{\beta} \cdot \sum_{\hat{t} = \tau_{\beta} + 2}^{n} \frac{1}{\hat t - 1} \right) \\
        &= \frac{1}{n} \left( \tau_{\beta} + 1 + \tau_{\beta} \cdot \sum_{\hat{t} = \tau_{\beta} + 2}^{n} \frac{1}{\hat t - 1} \right) - \frac{\log{n}}{n} \\
        &= \frac{\tau_{\beta}}{n} + \frac{\tau_{\beta}}{n} \cdot \sum_{\hat{t} = \tau_{\beta} + 1}^{n} \frac{1}{\hat t - 1}  - \frac{\log{n}}{n} \\
        &= \frac{\tau_{\beta}}{n} + q_n(\tau_{\beta}) - \frac{\log{n}}{n} \\
        &\geq \frac{\tau_{\beta}}{n} + \beta - \frac{\log{n}}{n},
    \end{align*}
    where the first line is by \cref{lem: fixed prediction consistency for pospred} and the definition of $\alpha_n$, the second line follows because at most $\log{n}$ summands of the left-most sum are less than $1$.
    To see that, notice that $q_n^{\star} - \beta \geq \frac{1}{e} - \beta \geq \frac{1}{\log{n}}$ by assumption, so only the $\hat{t}$ that satisfy $q_n^{\star} / \hat{t} - 1/n > \frac{1}{\log{n}}$ can give $\frac{q_n^{\star} - \beta}{q_n^{\star}/\hat{t} - 1/n} < 1$.
    Solving the inequality we obtain $\hat{t} < q_n^{\star} / \left( \frac{1}{\log{n}} + \frac{1}{n} \right) \leq 1 / \left( \frac{1}{\log{n}} \right) = \log{n}$.
    The third line follows by upper bounding the probability $\frac{\beta - q_n(\tau_{\beta} + 1)}{q_n(\tau_{\beta}) - q_n(\tau_{\beta} + 1)} \leq 1$, the fourth line follows by summing the $1$ terms, the fifth line follows by pulling $1$ into the terms of the sum, the sixth line follows by definition of $q_n$, the seventh line follows by definition of $\tau_{\beta}$.
\end{proof}

\begin{restatable}{lemma}{LemPositionConsistencySecond}
\label{lem: position predictions consistency second}
    For all $\beta \in \left(\frac{1}{e} - \frac{1}{\log{n}}, q_n^{\star}\right]$, $\pospred$ with parameter $\beta$ achieves $q_n^{\star}$-consistency.
\end{restatable}
\begin{proof}
    We have that:
    \begin{align*}
        \alpha_n(\beta) \geq \alpha_n(q_n^{\star}) = q_n^{\star} \geq \frac{1}{e},
    \end{align*}
    where the first inequality is due to $\alpha_n(\beta)$ being nonincreasing on $\beta \in [0, q_n^{\star}]$ by \cref{lem: properties of consistency for pospred}, the equality is due to \cref{lem: properties of consistency for pospred} and second inequality is due to the fact that $q_n^{\star} \geq \frac{1}{e}$ from \Cref{lem: properties of q}. 
\end{proof}

Finally, we use a technical lemma that lower bounds the consistency achieved in each case and obtains the statement of \cref{thm: position predictions consistency lower bound}.
\begin{restatable}{lemma}{LemPositionConsistencyTechnical}
\label{lem: position predictions consistency technical}
    For all $n \geq 3$, (i) $\frac{\tau_{\beta}}{n} \geq e^{W_0(-\beta - \frac{1}{n})}$ for all $\beta \in \left[0, \frac{1}{e} - \frac{1}{\log{n}}\right]$ and (ii) $q_n^{\star} \geq \frac{1}{e}$.
\end{restatable}
\begin{proof}
    The first part follows from part (i) of \cref{lem: technical lemma for tau_beta} and the fact that for $n \geq 3$, $\frac{1}{\log n} \geq \frac{1}{n}$. The second part follows from part (iii) of \cref{lem: properties of q}.
\end{proof}

We are now ready to prove \cref{thm: position predictions consistency lower bound}.
\begin{proof}[Proof of \cref{thm: position predictions consistency lower bound}]
    By \cref{lem:posPredRobustness}, we have that $\pospred$ with parameter $\beta$ is $\beta$-robust.
    
    For $\beta \in \left[0, \frac{1}{e} - \frac{1}{\log{n}}\right]$, the consistency of $\pospred$ with parameter $\beta$ is at least $\frac{\tau_{\beta}}{n} + \beta - \frac{\log{n}}{n} \geq e^{W_0\left( -\beta - \frac{1}{n} \right)} + \beta - \frac{\log{n}}{n}$ by \cref{lem: position predictions consistency first} and part (i) of \cref{lem: position predictions consistency technical}.

    For $\beta \in \left(\frac{1}{e} - \frac{1}{\log{n}}, q_n^{\star} \right]$, the consistency of $\pospred$ with parameter $\beta$ is at least $q_n^{\star} \geq \frac{1}{e}$ by \cref{lem: position predictions consistency second} and part (ii) of \cref{lem: position predictions consistency technical}.
\end{proof}

We now give a closed-form upper bound for the consistency achieved by $\pospred$ with parameter $\beta$; these bounds match our lower bounds asymptotically for all $\beta \in \left[0, \frac{1}{e}\right)$.
\ThmPositionTightness*
\begin{proof}
    We upper bound the exact consistency $\alpha_n(\beta)$ of algorithm $\pospred$ with parameter $\beta$. 
    By \Cref{thm: optimality of pospred}, \textsc{PosPred} with $\beta = \beta_n(\alpha)$ maximizes the robustness among all $\alpha$-consistent policies. By the strict monotonicity of $\alpha_n$ (\Cref{lem: properties of consistency for pospred}), it follows that the maximum consistency achievable by a $\beta$-robust policy is $\alpha_n(\beta)$.
    For $\beta \leq \frac{1}{n}$, this gives at most $1$-consistency. 
    
    For $\beta \in \left(\frac{1}{n}, \frac{1}{e}\right]$, we have
    \begin{align*}
        \alpha_n(\beta) 
        &= \frac{1}{n} \left( \sum_{\hat{t} = 1}^{\tau_n^{\star}} \min\left\{ 1, \frac{q_n^{\star} - \beta}{q_n^{\star}/\hat{t} - 1/n} \right\} + \sum_{\hat{t} = \tau_n^{\star} + 1}^{\tau_{\beta} + 1} 1 + \sum_{\hat{t} = \tau_{\beta} + 2}^{n} \frac{1}{\hat t - 1}\left(\tau_{\beta} + 1 - \frac{\beta - q_n(\tau_{\beta} + 1)}{q_n(\tau_{\beta}) - q_n(\tau_{\beta} + 1)}\right) \right) \\
        &\leq \frac{1}{n} \left( \sum_{\hat{t} = 1}^{\tau_n^{\star}} 1 + \sum_{\hat{t} = \tau_n^{\star} + 1}^{\tau_{\beta} + 1} 1 + \left(\tau_{\beta} + 1 \right) \sum_{\hat{t} = \tau_{\beta} + 2}^{n} \frac{1}{\hat t - 1} \right) \\
        &= \frac{\tau_{\beta} + 1}{n} + \frac{\tau_{\beta} + 1}{n} \sum_{\hat{t} = \tau_{\beta} + 2}^{n} \frac{1}{\hat{t} - 1} \\
        &= \frac{\tau_{\beta} + 1}{n} + q_n(\tau_{\beta} + 1) \\
        &\leq \frac{\tau_{\beta}}{n} + \beta + \frac{1}{n} \\
        &\leq e^{W_0\left(-\beta + \frac{2}{n}\right)} + \beta + \frac{1}{n},
    \end{align*}
    where the first line is by \cref{lem: fixed prediction consistency for pospred} and the definition of $\alpha_n$, the second line follows because $\min\left\{ 1, \frac{q_n^{\star} - \beta}{q_n^{\star}/\hat{t} - 1/n} \right\} \leq 1$ and $\frac{\beta - q_n(\tau_{\beta} + 1)}{q_n(\tau_{\beta}) - q_n(\tau_{\beta} + 1)} \geq 0$, the third line is by simplifying, the fourth line is by definition of $q_n$, the fifth line is because $q_n(\tau_{\beta} + 1) \leq \beta$ by the definition of $\tau_{\beta}$ and the sixth line is due to \cref{lem: technical lemma for tau_beta}. 

    By \Cref{lem: properties of consistency for pospred}, $\alpha_n$ is nonincreasing. Thus, for $\beta \in \left( \frac{1}{e}, q_n^{\star} \right)$, applying the preceding bound at $\beta = \frac{1}{e}$ gives 
    \begin{align*}
        \alpha_n(\beta) &\leq \alpha_n\left(\frac{1}{e}\right) \\
        &\leq e^{W_0\left(-\frac{1}{e} + \frac{2}{n}\right)} + \frac{1}{e} + \frac{1}{n}.
    \end{align*}
    Finally, at $\beta = q_n^{\star}$, \Cref{lem: properties of consistency for pospred} gives $\alpha_n(q_n^{\star}) = q_n^{\star}$.
\end{proof}

\subsection{Instantiation of Anonymous LP Framework for Position Prediction Model}
\label{sec:instantiation}

By \Cref{lem:position-anonymous}, it suffices to restrict our attention to anonymous algorithms which only observe the predicted position $\hat{t}$ and the sequence of relative ranks revealed through time $t$. These observations constitute the history $H(\pi,\hat t,t)$ used in the LP below.

Following the convention of the anonymous LP framework, we fix the identity ranking $r(i)=i$ for every $i \in [n]$. Thus, candidate $1$ is the best candidate, and the correct prediction under arrival order $\pi$ is $\pi^{-1}(1)$. Let $\H(\hat{t}) := \{h\in\H: \exists  \  \pi , t \text{ s.t. } H(\pi,\hat t,t)=h\}$. Furthermore, let $\Pi(h)=\{\pi\in\Pi: \exists  \ \hat t, t \text{ s.t. } H(\pi,\hat t,t)=h\}$ denote the set of arrival orders compatible with the history $h$ and $\Pi^\star(h)=\{\pi\in\Pi(h):\pi(t(h))=1\}$ denote the subset of these arrival orders in which the current candidate is the best overall. 

The position prediction instantiation of the anonymous primal and dual LPs is as follows:

\begin{table}[H]
    \centering
    \caption{Full Anonymous Position-Prediction Primal and Dual LPs}
    \label{tab:full_primal_dual}
    \small
    \begin{tabular}{p{0.45\textwidth} p{0.45\textwidth}}
        \toprule
        \textbf{Primal LP} & \textbf{Dual LP} \\
        \midrule
        $\begin{aligned}[t]
            \max\quad
            & \beta\\
            \text{s.t.}\quad
            & \frac{1}{n!}
              \sum_{\pi\in\Pi}
              x_{H(\pi,\pi^{-1}(1),\pi^{-1}(1))}
              \geq \alpha\\
            & \frac{1}{n!}
              \sum_{\pi\in\Pi}
              x_{H(\pi,\hat t,\pi^{-1}(1))}
              \geq \beta
              \\ & \quad \forall \hat t\in[n],\\
            & \sum_{t=1}^{n}
              x_{H(\pi,\hat t,t)}
              \leq 1
              \\ & \quad \forall \pi\in\Pi,\ \hat t\in[n],\\
            & \beta,x_h\geq 0
              \quad \forall h\in\mathcal H.
        \end{aligned}$
        &
        $\begin{aligned}[t]
            \min\quad
            & \sum_{\hat t=1}^{n}
              \sum_{\pi\in\Pi}
              y_{\pi,\hat t}
              -\alpha\gamma\\
            \text{s.t.}\quad
            & \sum_{\hat t=1}^{n}
              \lambda_{\hat t}
              \geq 1\\
            &             
            \begin{array}[t]{@{}l@{\quad}r@{}}
                \multicolumn{2}{r@{}}{
                    \displaystyle
                    \sum_{\pi\in\Pi(h)}
                    y_{\pi,\hat t}
                    \geq
                    \frac{|\Pi^\star(h)|}{n!}
                    \left(
                        \lambda_{\hat t}
                        +\gamma\mathbf{1}\{t(h)=\hat t\}
                    \right)
                }\\
                &
                \forall \hat t\in[n],\ h\in\H(\hat t),\\
                y_{\pi,\hat t},
                \lambda_{\hat t},
                \gamma\geq 0
                &
                \forall \pi\in\Pi,\ \hat t\in[n].
              \end{array}
        \end{aligned}$
        \\
        \bottomrule
    \end{tabular}
\end{table}

\subsection{Optimality of \texorpdfstring{\textnormal{\pospred}}{PosPred}}
\label{subsec: position predictions omitted proofs from optimality}
\begin{definition}\label{def: beta-n-alpha}
    For any $\alpha \in [0, 1]$ and $n \geq 3$, let 
    \[
        \beta_n(\alpha) := \begin{cases}
            q_n^{\star} & \alpha \in [0, q_n^{\star}] \\
            \alpha_n^{-1}(\alpha) & \alpha \in (q_n^{\star}, 1] \\
        \end{cases}
    \]
\end{definition}

By \Cref{lem: properties of consistency for pospred}, the function $\alpha_n$ is continuous and strictly decreasing on $[1/n,q_n^\star]$, with $\alpha_n(1/n)=1$ and $\alpha_n(q_n^\star) = q_n^\star$. Thus, $\alpha_n^{-1}: [q_n^{\star}, 1] \rightarrow [1/n, q_n^{\star}]$ is well defined as there is a unique $\beta \in [1/n,q_n^{\star}]$ satisfying $\alpha_n(\beta)=\alpha$.

\begin{lemma}
\label{lem: consistency-robustness of pospred}
    For any $\alpha \in [0, 1]$ and $n \geq 3$, \textsc{PosPred} with $\beta = \beta_n(\alpha)$ is $\alpha$-consistent and $\beta_n(\alpha)$-robust.
\end{lemma}
\begin{proof}
    If $\alpha \leq q_n^{\star}$, then $\beta_n(\alpha) = q_n^{\star}$, so the consistency of \textsc{PosPred} with $\beta = \beta_n(\alpha)$ is $\alpha_n(q_n^{\star}) = q_n^{\star} \geq \alpha$. If $\alpha > q_n^{\star}$, then \textsc{PosPred} with $\beta = \beta_n(\alpha)$ is $\alpha_n(\beta_n(\alpha)) = \alpha$ consistent.

    The robustness of \textsc{PosPred} with $\beta = \beta_n(\alpha)$ follows from \Cref{lem:posPredRobustness}.
\end{proof}

The following results show that no $\alpha$-consistent policy can achieve greater robustness than \textsc{PosPred} by constructing a feasible dual solution to the anonymous LP with dual objective $\beta_n(\alpha)$. 

To do so, we first present a useful harmonic sum identity.

\begin{lemma}\label{lem:harmonic-sum}
For every $t \in [n],$
\[
    \sum_{t' = t+1}^n \left(1 - \sum_{j = t'}^{n-1} \frac{1}{j} \right) = t\sum_{j=t}^{n-1} \frac{1}{j}
\]
\end{lemma}
\begin{proof}
When $t = n$, both sides are zero. Suppose that $t < n$. We have
\begin{align*}
    \sum_{t' = t+1}^n \left(1 - \sum_{j = t'}^{n-1} \frac{1}{j} \right) &= (n-t) - \sum_{t' = t+1}^n \sum_{j=t'}^{n-1} \frac{1}{j} \\
    &= (n-t) - \sum_{j = t+1}^{n-1}\sum_{t' = t+1}^{j} \frac{1}{j} \\
    &= (n-t) - \sum_{j = t+1}^{n-1} \frac{j-t}{j} \\
    &= (n-t) - \sum_{j = t+1}^{n-1} \left(1 - \frac{t}{j}\right) \\
    &= 1 + t \sum_{j=t+1}^{n-1} \frac{1}{j} \\
    &= t \sum_{j=t}^{n-1}\frac{1}{j}.
\end{align*}
The first line follows from expanding the sum. The second line follows from swapping the order of summation. The third line follows from noting that the inner sum has $j-t$ terms of $1/j$. The fourth and fifth lines follow from rearranging and simplifying. The final line follows from reconciling $1 = t \cdot \frac{1}{t}$ into the summation.
\end{proof}

\begin{lemma}\label{lem:auxiliary dual certificate}
    Fix $\alpha \in [0, 1]$. Suppose $\gamma \geq 0$, $\lambda_{\hat t} \geq 0$, and $a_{t, \hat t} \geq 0$ satisfy $\sum_{\hat{t}=1}^n \lambda_{\hat{t}} \geq 1$ and 
    \begin{equation}\label{auxiliary-constraint}
        a_{t,\hat t} +\frac{1}{t} \sum_{t'=t+1}^{n}a_{t',\hat t} \geq \frac{\lambda_{\hat t}}{n} +\frac{\mathbf{1}\{t=\hat t\}}{n}\gamma \tag{A}
    \end{equation}
    for every $t, \hat t \in [n]$.
    Define 
    \begin{equation}\label{arrival-order-def}
        y_{\pi,\hat t} := \frac{1}{n!} \sum_{\substack{t \in [n] \\ \pi(t) \text{ is best-so-far}}} t\,a_{t,\hat t}. \tag{Y}
    \end{equation} 
    Then $(y_{\pi, \hat t}, \lambda_{\hat{t}}, \gamma)$ is a feasible dual solution to the anonymous dual LP in \Cref{tab:full_primal_dual}, and yields dual objective
    \begin{align*}
            \sum_{\hat t=1}^n\sum_{\pi\in\Pi}y_{\pi,\hat t} -\alpha\gamma = \sum_{\hat t=1}^n\sum_{t=1}^n a_{t,\hat t} -\alpha\gamma.
    \end{align*}
\end{lemma}
\begin{proof}
First, the nonnegativity of $y_{\pi, \hat t}$ for all $\pi \in \Pi$ and $\hat t$ holds by definition:
\[
    y_{\pi,\hat t} := \frac{1}{n!} \sum_{\substack{t \in [n] \\ \pi(t) \text{ is best-so-far}}} t\,a_{t,\hat t} \geq 0
\]
as $a_{t, \hat t} \geq 0$ for all $t, \hat t \in [n]$. Moreover, the first dual constraint holds as $\sum_{\hat t=1}^n \lambda_{\hat t} \geq 1$.

It remains to verify the dual constraints associated with each history. If $h$ is not a best-so-far history, then $|\Pi^{\star}(h)| = 0$, so the dual constraint follows from the nonnegativity of the dual variables. For a best-so-far history $h$ at time $t$ under prediction $\hat t$, we have
\begin{align*}
    \sum_{\pi \in \Pi(h)} y_{\pi, \hat t} &= \sum_{\pi \in \Pi(h)} \left(\frac{1}{n!}
    \sum_{\substack{t' \in [n] \\ \pi(t') \text{ is best-so-far}}} t'\,a_{t',\hat t}\right) \\
    &\geq \sum_{\pi \in \Pi(h)} \left(\frac{1}{n!}
    \sum_{\substack{t' \geq t \\ \pi(t') \text{ is best-so-far}}} t'\,a_{t',\hat t}\right) \\
    &\geq \frac{1}{n!} \left(|\Pi(h)|t a_{t, \hat t} + \sum_{t' = t+1}^n \frac{|\Pi(h)|}{t'} t' a_{t', \hat t} \right)\\
    &= \frac{|\Pi(h)|}{n!}\left(ta_{t, \hat t} + \sum_{t' = t+1}^n a_{t', \hat t}\right) \\
    &= \frac{|\Pi(h)|t}{n!}\left(a_{t, \hat t} + \frac{1}{t} \sum_{t' = t+1}^n a_{t', \hat t}\right) \\
    &\geq \frac{|\Pi(h)|t}{n!} \left(\frac{\lambda_{\hat t}}{n} + \frac{\gamma}{n} \mathbf{1}\{t = \hat t\}\right) \\
    &= \frac{|\Pi^{\star}(h)|}{n!} \left(\lambda_{\hat t} + \gamma \mathbf{1}\{t = \hat t\}\right)
\end{align*}
The first line follows from the definition of $y_{\pi, \hat t}$. The second line follows from the nonnegativity of the auxiliary variables and ignoring terms from times before $t$. The third line follows as for each $t' > t$, exactly $|\Pi(h)|/t'$ arrival orders in $\Pi(h)$ have a best-so-far candidate at time $t'$. The fourth and fifth lines follow by simplifying. The sixth line follows from \Cref{auxiliary-constraint} and the final line follows from the fact that $|\Pi^{\star}(h)| = t/n |\Pi(h)|$. Thus, all the dual
constraints are satisfied.

Finally, for the dual objective, we have
\begin{align*}
    \sum_{\hat t = 1}^n \sum_{\pi \in \Pi} y_{\pi,\hat t} - \alpha \gamma 
    &= \sum_{\hat t = 1}^n  \left(\frac{1}{n!}\sum_{\pi \in \Pi} \sum_{\substack{t \in [n]:\\ \pi(t)\text{ is best-so-far}}} t\,a_{t,\hat t}\right) - \alpha \gamma \\
    &= \frac{1}{n!} \sum_{\hat t = 1}^n \left(\sum_{t=1}^n t\,a_{t,\hat t} 
    |\{\pi \in \Pi : \pi(t)\text{ is best-so-far}\}|\right) - \alpha \gamma \\
    &= \frac{1}{n!} \sum_{\hat t = 1}^n \sum_{t=1}^n t\,a_{t,\hat t} \cdot \frac{n!}{t} - \alpha \gamma \\
    &= \sum_{\hat t = 1}^n \sum_{t=1}^n a_{t,\hat t} - \alpha \gamma
\end{align*}
The first line follows from the definition of $y_{\pi, \hat t}$ from \Cref{arrival-order-def}. The second line follows from changing the order of summation. The third line follows as exactly $n!/t$ arrival orders have a best-so-far candidate at time $t$.     
\end{proof}

\begin{lemma}\label{lem: position predictions dual feasible}
    For every $\alpha \in [0, 1]$ and $n \geq 3$, there exists a dual feasible solution of \cref{tab:full_primal_dual} with objective value $\beta_n(\alpha)$.
\end{lemma}
\begin{proof}
By \Cref{lem:auxiliary dual certificate}, it suffices to construct nonnegative variables $\gamma$, $\lambda_{\hat t}$, and $a_{t, \hat t}$ for all $t, \hat t \in [n]$ satisfying \Cref{auxiliary-constraint} and $\sum_{\hat t = 1}^n \lambda_{\hat t} \geq 1$ to construct a dual feasible solution. We will provide separate constructions depending on whether $\alpha \leq q_n^{\star}$ or $\alpha > q_n^{\star}$.

First, suppose $\alpha \leq q_n^{\star}$. Set
\begin{equation}\label{easy-consistency-def}
    \gamma = 0, \quad \lambda_{\hat t } = \begin{cases}
        1 & \hat t = 1 \\
        0 & \hat t \neq 1
    \end{cases}, \quad a_{t, \hat t} = \begin{cases}
        \max\left\{0, \frac{1}{n}\left[1 - \sum_{j=t}^{n-1} \frac{1}{j}\right]\right\}& \hat t = 1 \\
        0 & \hat t \neq 1
    \end{cases} \tag{1}
\end{equation}
These variables are clearly nonnegative and satisfy $\sum_{\hat t = 1}^n \lambda_{\hat t} = 1$. For $\hat t \neq 1$, the right-hand side of \Cref{auxiliary-constraint} is $0$. For $\hat t = 1$, 
\begin{align*}
    a_{t, 1} + \frac{1}{t} \sum_{t'=t+1}^n a_{t', 1} &= 
    \begin{cases}
        \frac{1}{nt} \sum_{t' = \tau_n^{\star} + 1}^n \left(1 - \sum_{j=t'}^{n-1} \frac{1}{j}\right) & t \leq \tau_n^{\star} \\
        \frac{1}{n}
        \left(
            1-\sum_{j=t}^{n-1}\frac1j
        \right) + \frac{1}{nt} \sum_{t' = t + 1}^n \left(1 - \sum_{j=t'}^{n-1} \frac{1}{j}\right) & t > \tau_n^{\star}
    \end{cases} \\
    &= \begin{cases}
        \frac{q_n^{\star}}{t} & t \leq \tau_n^{\star} \\ 
        \frac{1}{n} \left(1-\sum_{j=t}^{n-1}\frac{1}{j}\right) + \frac{1}{nt} \left(t \sum_{j=t}^{n-1} \frac{1}{j}\right) & t > \tau_n^{\star}
    \end{cases}  \\
    &= \begin{cases}
        \frac{q_n^{\star}}{t} & t \leq \tau_n^{\star} \\ 
        \frac{1}{n} & t > \tau_n^{\star}
    \end{cases}  \\
    &\geq \frac{1}{n} \\
    &= \frac{\lambda_{1}}{n} + \frac{\gamma}{n}\mathbf{1}\{t=1\}.
\end{align*}
The first line follows by \Cref{easy-consistency-def}. For the second line, the first branch follows from definition of $q_n^{\star}$ and the second branch follows from applying \Cref{lem:harmonic-sum} to the second summation term. The third line follows from simplification. The fourth line follows as for $t \leq \tau_n^{\star}$, $nq_n^{\star} = \tau_n^\star \sum_{j=\tau_n^\star}^{n-1} \frac{1}{j} \geq \tau_n^\star \geq t$ where the first equality follows from the definition of $q_n^{\star}$ and the second inequality follows from the definition of $\tau_n^{\star}$. The final line follows as $\gamma = 0$ and $\lambda_{1} = 1$. Thus, \Cref{auxiliary-constraint} is always satisfied. 

By \Cref{lem:auxiliary dual certificate}, the dual objective is
\begin{align*}
    \sum_{\hat t = 1}^n \sum_{t =1}^n a_{t, \hat t} - \alpha \gamma &= \sum_{t=1}^n a_{t, 1} \\
    &= \frac{1}{n} \sum_{t = \tau_n^{\star} + 1}^n \left(1 - \sum_{j = t}^{n-1} \frac{1}{j} \right) \\
    &= \frac{\tau_n^{\star}}{n} \sum_{j=\tau_n^{\star}}^{n-1} \frac{1}{j}\\
    &= q_n^{\star} \\
    &= \beta_n(\alpha)
\end{align*}
The first line follows from the definition of the variables in \Cref{easy-consistency-def}: $\gamma = 0$ and $a_{t, \hat t}$ is only nonzero when $\hat t = 1$. The second line follows from the definition of $\tau_n^{\star}$ from \Cref{lem: closed forms buchbinder}. The third line follows by \Cref{lem:harmonic-sum}. The fourth line follows by the definition of $q_n^{\star}$. The final line follows from the definition of $\beta_n(\alpha)$ for $\alpha \leq q_n^{\star}$.

We now suppose $\alpha > q_n^{\star}$. Let $\beta$ be the unique solution in $[1/n, q_n^{\star})$ to $\alpha_n(\beta) = \alpha$. Since by \cref{lem: properties of fixed prediction consistency for pospred}, each $c_{n, \hat t}$ is piecewise affine, there exists an interval $[\underline{\beta}, \overline{\beta}] \subseteq [1/n, q_n^\star]$ containing $\beta$ such that each $c_{n, \hat t}$ is affine on this interval. If $\beta$ lies at the endpoint of one of these intervals, pick the interval so that $\beta = \underline{\beta}$ and pick $\overline{\beta} > \beta$ as the other endpoint. We now define the dual variables $\gamma$ and $\lambda_{\hat t}$ based on this interval:
\[
    \gamma = \frac{\overline{\beta} - \underline{\beta}}{\alpha_n(\underline{\beta}) - \alpha_n(\overline{\beta})}
    \quad \text{ and } \quad \lambda_{\hat t} = \frac{c_{n, \hat t}(\underline{\beta}) - c_{n, \hat t}(\overline{\beta})}{n(\alpha_n(\underline{\beta}) - \alpha_n(\overline{\beta}))}.
\]
Since $\overline{\beta} - \underline{\beta} > 0$ and $\alpha_n$ is strictly decreasing, $\gamma > 0$ by definition. Similarly, the per-prediction consistency contributions $c_{n, \hat t}$ are nonincreasing in $\beta$, so $\lambda_{\hat t}$ is nonnegative. Furthermore, we have
\begin{equation}\label{lambda-feasibility}
    \sum_{\hat t = 1}^n \lambda_{\hat t} = \frac{\sum_{\hat t = 1}^n \left( c_{n, \hat t}(\underline{\beta}) - c_{n, \hat t}(\overline{\beta})\right)}{n(\alpha_n(\underline{\beta}) - \alpha_n(\overline{\beta}))} = 1 \tag{2}
\end{equation}
by the definition of $\alpha_n$. We now define the $a_{t, \hat t}$ variables. The expression for $c_{n, \hat t}$ implies that on the interval $[\underline{\beta},\overline{\beta}]$, each prediction $\hat t \in [n]$ will fall into one of the following three cases. Here, we note that the case-specific expressions for $\lambda_{\hat t}$ follow by substituting the appropriate $c_{n, \hat t}$ values on the selected intervals: 

\textbf{Case 1.} If $c_{n, \hat t}$ is $1$ on the entire interval $[\underline{\beta}, \overline{\beta}]$, we set
\begin{equation}\label{case-1}
    \lambda_{\hat t} = 0 \quad \text{ and } \quad a_{t, \hat t} = \frac{\gamma}{n} \mathbf{1}\{t = \hat t\}. \tag{3}
\end{equation}

\textbf{Case 2.} If $\hat t \leq \tau_n^{\star}$ and $c_{n, \hat t}(\xi) = \frac{q^{\star}_n - \xi}{q^{\star}_n / \hat t - 1/n}$ for every $\xi \in [\underline{\beta}, \overline{\beta}]$, set 
\begin{equation}\label{case-2}
    \lambda_{\hat t} = \frac{\gamma}{n(q_n^{\star}/\hat t - 1/n)} 
    \quad \text{ and } \quad
    a_{t, \hat t} = \begin{cases} 0 & t \leq \tau_n^{\star} \\
    \frac{\lambda_{\hat t}}{n} \left(1 - \sum_{j=t}^{n-1} \frac{1}{j} \right) & t > \tau_n^{\star}
    \end{cases} \tag{4}
\end{equation}

\textbf{Case 3.} If $\hat t \geq \tau + 2$ where $\tau \in \{\tau_n^{\star}, \dots, \hat t - 2\}$ is chosen to satisfy
$q_n(\tau + 1) \leq \underline{\beta} < \overline{\beta} \leq q_n(\tau)$, we set
\begin{equation}\label{case-3}
    \lambda_{\hat t} = \frac{\gamma}{(\hat t - 1)\left( 1 - \sum_{j = \tau + 1}^{n-1} \frac{1}{j} \right)}
    \quad \text{ and } \quad
    a_{t, \hat t} = \begin{cases}
        0 & t \leq \tau \\
        \frac{\lambda_{\hat t}}{n} \left(1 - \sum_{j=t}^{n-1} \frac{1}{j} \right) - \frac{\gamma}{n(\hat t - 1)} & \tau + 1 \leq t < \hat t \\
        \frac{\lambda_{\hat t}}{n} \left(1 - \sum_{j=t}^{n-1} \frac{1}{j} \right) + \frac{\gamma}{n} & t = \hat t \\      
        \frac{\lambda_{\hat t}}{n} \left(1 - \sum_{j=t}^{n-1} \frac{1}{j} \right) & t > \hat t 
    \end{cases} \tag{5}
\end{equation}

These three cases cover every prediction $\hat t \in [n]$: for $\hat t \leq \tau_n^\star$, the first expression defining $c_{n, \hat t}$ is either equal to $1$ throughout the selected interval, covered by Case 1, or equal to its affine argument, covered by Case 2. For $\hat t \geq \tau_n^{\star} + 1$, we have $c_{n, \hat t} = 1$ when $\hat t \leq \tau+1$, which is covered by Case 1. Finally, the branch where $\hat t \geq \tau + 2$ is covered by Case 3. 

We verify \Cref{auxiliary-constraint} directly across each of these three cases. 

\textbf{Case 1.} The only nonzero variables are $\gamma$ and $a_{\hat t, \hat t} = \frac{\gamma}{n} \geq 0$ for each fixed prediction $\hat t \in [n]$, so nonnegativity holds. Furthermore, for each $t, \hat t \in [n]$, we have
\begin{align*}
    a_{t, \hat t} + \frac{1}{t} \sum_{t'=t+1}^n a_{t', \hat t} &= \begin{cases}
        \frac{\gamma}{nt} & t < \hat t \\
        \frac{\gamma}{n} & t = \hat t \\
        0 & t > \hat t
    \end{cases} \\
    &\geq \frac{\gamma}{n} \mathbf{1}\{t = \hat t\} \\
    &= \frac{\lambda_{\hat t}}{n} + \frac{\gamma}{n}\mathbf{1}\{t=\hat t\}.
\end{align*}
where the last line follows as $\lambda_{\hat t} = 0$; thus, \Cref{auxiliary-constraint} is satisfied.

\textbf{Case 2.} First, 
\begin{align*}
    a_{t, \hat t} &= 
    \begin{cases} 0 & t \leq \tau_n^{\star} \\
    \frac{\lambda_{\hat t}}{n} \left(1 - \sum_{j=t}^{n-1} \frac{1}{j} \right) & t > \tau_n^{\star}
    \end{cases} \\
    &\geq 0
\end{align*}
where the second line follows as $1 - \sum_{j=t}^{n-1} \frac{1}{j} \geq 0$ for all $t > \tau_n^{\star}$ by the definition of $\tau_n^{\star}$. Furthermore, for each $t, \hat t \in [n]$, we have
\begin{align*}
    a_{t, \hat t} + \frac{1}{t} \sum_{t'=t+1}^n a_{t', \hat t} &= 
    \begin{cases}
        \frac{\lambda_{\hat t}}{nt} \sum_{t'=\tau_n^{\star}+1}^n \left(1 - \sum_{j=t'}^{n-1} \frac{1}{j} \right) & t \leq \tau_n^{\star} \\
        \frac{\lambda_{\hat t}}{n} \left(1 - \sum_{j=t}^{n-1} \frac{1}{j} \right) + \frac{\lambda_{\hat t}}{nt} \sum_{t'=t+1}^n \left(1 - \sum_{j=t'}^{n-1} \frac{1}{j} \right) & t > \tau_n^{\star} 
    \end{cases} \\
    &= \begin{cases}
        \frac{\lambda_{\hat t}q_n^{\star}}{t} & t \leq \tau_n^{\star} \\
        \frac{\lambda_{\hat t}}{n} \left(1 - \sum_{j=t}^{n-1} \frac{1}{j} \right) + \frac{\lambda_{\hat t}}{nt} \left(t \sum_{j=t}^{n-1} \frac{1}{j} \right) & t > \tau_n^{\star} 
    \end{cases} \\
    &= \begin{cases}
        \frac{\lambda_{\hat t}q_n^{\star}}{t} & t \leq \tau_n^{\star}, \, t \neq \hat t \\
        \frac{\lambda_{\hat t}q_n^{\star}}{\hat t} & t = \hat t \\
        \frac{\lambda_{\hat t}}{n} & t > \tau_n^{\star} 
    \end{cases} \\
    &= \begin{cases}
        \frac{\lambda_{\hat t}q_n^{\star}}{t} & t \leq \tau_n^{\star}, \, t \neq \hat t \\
        \frac{\lambda_{\hat t}}{n} + \frac{\gamma}{n} & t = \hat t \\
        \frac{\lambda_{\hat t}}{n} & t > \tau_n^{\star} 
    \end{cases} \\ 
    &\geq \begin{cases}
        \frac{\lambda_{\hat t}}{n} & t \leq \tau_n^{\star}, \, t \neq \hat t \\
        \frac{\lambda_{\hat t}}{n} + \frac{\gamma}{n} & t = \hat t \\
        \frac{\lambda_{\hat t}}{n} & t > \tau_n^{\star} 
    \end{cases} \\       
    &= \begin{cases}
        \frac{\lambda_{\hat t}}{n} + \frac{\gamma}{n} & t = \hat t \\
        \frac{\lambda_{\hat t}}{n} & t \neq \hat t
    \end{cases} \\
    &= \frac{\lambda_{\hat t}}{n} + \frac{\gamma}{n} \mathbf{1}\{t = \hat t\}.
\end{align*}
The first line follows by the definition of the variables from \Cref{case-2}. For the second line, the first branch follows by the definition of $q_n^{\star}$. The second branch follows by applying \Cref{lem:harmonic-sum} to the second summation term. The third line follows from splitting the first branch based on whether $t = \hat t \leq \tau_n^{\star}$ and simplifying the second branch. The fourth line follows from simplifying the second branch by rearranging the definition of $\lambda_{\hat t}$ in \Cref{case-2} to get $\frac{\lambda_{\hat t}q_n^{\star}}{\hat t} = \frac{\lambda_{\hat t}}{n} + \frac{\gamma}{n}$.  
The fifth line follows as $\frac{\lambda_{\hat t}q_n^{\star}}{t} - \frac{\lambda_{\hat t}}{n} = \frac{\lambda_{\hat t}}{n} \left( \frac{nq_n^{\star}}{t} - 1\right) \geq 0$ on the first branch; the inequality follows from the chain $nq_n^{\star} = \tau_n^{\star} \sum_{j = \tau_n^{\star}}^{n-1} 1/j \geq \tau_n^{\star} \geq t$ where the first equality follows from the definition of $q_n^{\star}$, the second inequality follows from the definition of $\tau_n^{\star}$, and the final inequality follows as $t \leq \tau_n^{\star}$ on this branch. The sixth line follows from combining branches $1$ and $3$. The final line follows by definition of the indicator. Thus, \Cref{auxiliary-constraint} also holds in case $2$.

\textbf{Case 3.} We first verify nonnegativity of the $a_{t, \hat t}$ variables defined in \Cref{case-3}. Since $\gamma$ and $\lambda_{\hat t}$ are constant and the $1 - \sum_{j=t}^{n-1} \frac{1}{j}$ term is increasing in $t$, it is clear from the definition that it suffices to show nonnegativity of $a_{t, \hat t}$ on the interval $\tau + 1 \leq t < \hat t$. There, we have
\begin{align*}
    a_{t, \hat t} &= \frac{\lambda_{\hat t}}{n} \left(1 - \sum_{j=t}^{n-1} \frac{1}{j} \right) - \frac{\gamma}{n(\hat t - 1)} \\
    &= \frac{\lambda_{\hat t}}{n} \left(1 - \sum_{j=t}^{n-1} \frac{1}{j} \right) - \frac{\lambda_{\hat t}}{n}\left(1 - \sum_{j = \tau + 1}^{n-1} \frac{1}{j}\right) \\
    &= \frac{\lambda_{\hat t}}{n} \left(\sum_{j = \tau + 1}^{t-1} \frac{1}{j}\right) \geq 0,
\end{align*}
where the first line follows by definition, the second line follows from substituting the definition of $\lambda_{\hat t}$ from \Cref{case-3}, and the final line follows from simplification. Thus, $a_{t, \hat t} \geq 0$ for this interval. Furthermore, at $t = \tau + 1$, the sum is empty, so we have $a_{\tau + 1, \hat t} = 0$. 

We now show that \Cref{auxiliary-constraint} is satisfied. We will do so by showing this across the four branches defined by \Cref{case-3}: $t \leq \tau$, $\tau + 1 \leq t < \hat t$, $t = \hat t$, and $t > \hat t$. 

For $t \leq \tau$, we have
\begin{align*}
    a_{t, \hat t} + \frac{1}{t} \sum_{t' = t+1}^n a_{t', \hat t} 
    &= \frac{1}{t} \left[\sum_{t' = \tau+1}^n \left(\frac{\lambda_{\hat t}}{n} \left(1 - \sum_{j = t'}^{n-1} \frac{1}{j} \right) \right) - \frac{\gamma(\hat t - \tau - 1)}{n(\hat t - 1)} + \frac{\gamma}{n} \right] \\
    &= \frac{1}{t} \left[ \frac{\lambda_{\hat t}\tau}{n} \sum_{j=\tau}^{n-1} \frac{1}{j} + \frac{\gamma \tau}{n(\hat t-1)} \right] \\
    &= \frac{1}{t} \left[ \frac{\lambda_{\hat t}\tau}{n} \sum_{j=\tau}^{n-1} \frac{1}{j} + \frac{\lambda_{\hat t}\tau}{n} \left( 1-\sum_{j=\tau+1}^{n-1} \frac{1}{j} \right) \right]\\
    &= \frac{\lambda_{\hat t}(\tau+1)}{nt} \\
    &\geq \frac{\lambda_{\hat t}}{n}\\
    &= \frac{\lambda_{\hat t}}{n} + \frac{\gamma}{n}\mathbf{1}\{t=\hat t\}.
\end{align*}
The first equality follows from plugging in the definition of $a_{t, \hat t}$ from \Cref{case-3} and recognizing that there are $\hat t-\tau-1$ negative $\gamma/(n(\hat t-1))$ terms and one positive $\gamma/n$ term. The second equality follows from \Cref{lem:harmonic-sum} applied to the summation terms. The third equality follows from the definition of $\lambda_{\hat t}$ in \Cref{case-3}. The fourth equality follows by canceling the harmonic sum terms. The fifth line follows as $t \leq \tau + 1$ and $\lambda_{\hat t} \geq 0$. The final line follows as $t \leq \tau < \hat t$, so the indicator is $0$.

For $\tau + 1 \leq t < \hat t$, we have
\begin{align*}
    a_{t,\hat t} + \frac{1}{t}\sum_{t'=t+1}^{n} a_{t',\hat t}
    &= \frac{\lambda_{\hat t}}{n} \left( 1-\sum_{j=t}^{n-1}\frac{1}{j}\right) - \frac{\gamma}{n(\hat t-1)} \\
    & + \frac{1}{t} \left[ \frac{\lambda_{\hat t}}{n} \sum_{t'=t+1}^{n} \left( 1 - \sum_{j=t'}^{n-1} \frac{1}{j} \right) - \frac{\gamma(\hat t-t-1)}{n(\hat t-1)}
    + \frac{\gamma}{n}\right] \\
    &= \frac{\lambda_{\hat t}}{n} \left( 1 - \sum_{j=t}^{n-1} \frac{1}{j} \right) - \frac{\gamma}{n(\hat t-1)}\\
    &+ \frac{1}{t} \left[ \frac{\lambda_{\hat t}t}{n} \sum_{j=t}^{n-1} \frac{1}{j} + \frac{\gamma t}{n(\hat t-1)}\right] \\
    &= \frac{\lambda_{\hat t}}{n} \\
    &= \frac{\lambda_{\hat t}}{n} + \frac{\gamma}{n}\mathbf{1}\{t=\hat t\}.
\end{align*}
The first equality follows by plugging in the definition of $a_{t, \hat t}$ from \Cref{case-3} and recognizing that there are $\hat t-t-1$ negative $\gamma/(n(\hat t-1))$ terms after $t$ and one positive $\gamma/n$ term at $\hat t$. The second equality follows from \Cref{lem:harmonic-sum} applied to the summation terms and simplifying the $\gamma$ terms. The third equality follows from canceling the harmonic sum terms. The final line follows as $t < \hat t$, so the indicator is $0$.

For $t = \hat t$, we have 
\begin{align*}
    a_{\hat t,\hat t} + \frac{1}{\hat t} \sum_{t'=\hat t+1}^{n} a_{t',\hat t}
    &= \frac{\lambda_{\hat t}}{n} \left( 1 - \sum_{j=\hat t}^{n-1} \frac{1}{j} \right) + \frac{\gamma}{n} \\
    & +\frac{1}{\hat t}
    \left[ \frac{\lambda_{\hat t}}{n} \sum_{t'=\hat t+1}^{n} \left( 1 - \sum_{j=t'}^{n-1} \frac{1}{j} \right)\right]\\
    &= \frac{\lambda_{\hat t}}{n} \left( 1 - \sum_{j=\hat t}^{n-1} \frac{1}{j} \right)
    + \frac{\gamma}{n} + \frac{1}{\hat t} \left[ \frac{\lambda_{\hat t}\hat t}{n} \sum_{j=\hat t}^{n-1} \frac{1}{j} \right] \\
    &= \frac{\lambda_{\hat t}}{n} + \frac{\gamma}{n}\\
    &= \frac{\lambda_{\hat t}}{n} + \frac{\gamma}{n}\mathbf{1}\{t=\hat t\}.
\end{align*}
The first equality follows from plugging in the definition of $a_{t, \hat t}$ from \Cref{case-3}. The second equality follows from \Cref{lem:harmonic-sum} applied to the summation terms. The third equality follows from canceling the harmonic sum terms. The final equality follows as $t = \hat t$, so the indicator is $1$.

Finally, for $t > \hat t$, we have
\begin{align*}
    a_{t,\hat t} + \frac{1}{t}\sum_{t'=t+1}^{n}a_{t',\hat t}
    &= \frac{\lambda_{\hat t}}{n} \left( 1 - \sum_{j=t}^{n-1} \frac{1}{j}\right) + \frac{1}{t}
    \left[ \frac{\lambda_{\hat t}}{n} \sum_{t'=t+1}^{n} \left( 1 - \sum_{j=t'}^{n-1} \frac{1}{j} \right) \right] \\
    &= \frac{\lambda_{\hat t}}{n} \left( 1 - \sum_{j=t}^{n-1} \frac{1}{j} \right)
    + \frac{1}{t} \left[ \frac{\lambda_{\hat t}t}{n} \sum_{j=t}^{n-1} \frac{1}{j} \right] \\
    &= \frac{\lambda_{\hat t}}{n}\\
    &= \frac{\lambda_{\hat t}}{n} + \frac{\gamma}{n}\mathbf{1}\{t=\hat t\}.
\end{align*}
The first line follows from plugging in the definition of $a_{t, \hat t}$ from \Cref{case-3}. The second equality follows from \Cref{lem:harmonic-sum} applied to the summation terms. The third line follows by canceling the harmonic-sum terms. The final line follows as $t > \hat t$, so the indicator is $0$. 

Thus, \Cref{auxiliary-constraint} is satisfied across each branch. 

\textit{Dual objective value. } Recall that $\beta = \beta_n(\alpha)$ and $\alpha_n(\beta) = \alpha$ by definition. By \Cref{lem:auxiliary dual certificate}, the dual objective is
\begin{align*}
    \sum_{\hat t = 1}^n \sum_{t=1}^n a_{t, \hat t} - \alpha \gamma
    &= \sum_{\hat t = 1}^n \sum_{t=1}^n a_{t, \hat t} - \frac{\gamma}{n} \sum_{\hat t = 1}^n c_{n, \hat t}(\beta) \\
    &= \sum_{\hat t = 1}^n \left(\sum_{t = 1}^n a_{t, \hat t} - \frac{\gamma}{n} c_{n, \hat t}(\beta)\right).
\end{align*}
where the first line follows from the definition of $\alpha = \alpha_n(\beta) = \frac{1}{n}\sum_{\hat t = 1}^n c_{n, \hat t}(\beta)$ and the second line follows from regrouping summations. We now evaluate the expression in parentheses separately across our three cases:

\textbf{Case 1.} For a fixed $\hat t \in [n]$, we have
\begin{align*}
    \sum_{t=1}^n a_{t, \hat t} - \frac{\gamma}{n} c_{n, \hat t}(\beta) &= \frac{\gamma}{n} - \frac{\gamma}{n}(1) \\
    &= 0 \\
    &=\lambda_{\hat t}\beta
\end{align*}
where the first line follows by the definition of \Cref{case-1}: $a_{\hat t, \hat t} = \frac{\gamma}{n}$ is the only nonzero variable for a fixed $\hat t \in [n]$ and $c_{n, \hat t}(\beta) = 1$ and the final line follows as $\lambda_{\hat t} = 0$. 

\textbf{Case 2.} For a fixed $\hat t \in [n]$, we have
\begin{align*}
    \sum_{t = 1}^n a_{t, \hat t} &= \sum_{t = \tau_n^{\star} + 1}^n \frac{\lambda_{\hat t}}{n} \left(1 - \sum_{j=t}^{n-1} \frac{1}{j} \right) \\
    &= \lambda_{\hat t}q_n^{\star}
\end{align*}
where the second line follows from \Cref{lem:harmonic-sum} and the definition of $q_n^{\star}$. It follows that
\begin{align*}
    \sum_{t=1}^n a_{t,\hat t} - \frac{\gamma}{n}c_{n, \hat t}(\beta)
    &= \sum_{t = \tau_n^{\star} + 1}^n \frac{\lambda_{\hat t}}{n} \left(1 - \sum_{j=t}^{n-1} \frac{1}{j} \right) -\frac{\gamma}{n} \frac{q_n^{\star}-\beta}
    {q_n^{\star}/\hat t - 1/n}\\
    &= \lambda_{\hat t}q_n^{\star}-\lambda_{\hat t}(q_n^{\star}-\beta)\\
    &= \lambda_{\hat t}\beta.
\end{align*}
The first line follows from the definitions of $a_{t, \hat t}$ and $c_{n, \hat t}(\beta)$ in case 2. The second line follows from applying \Cref{lem:harmonic-sum} to the first term and plugging in the definition of $\lambda_{\hat t}$ from \Cref{case-2} to the second term. 

\textbf{Case 3.} For a fixed $\hat t \in [n]$, we have
\begin{align*}
    \sum_{t=1}^n a_{t,\hat t} -\frac{\gamma}{n}c_{n, \hat t}(\beta)
    &= \sum_{t = \tau+1}^n \left(\frac{\lambda_{\hat t}}{n} \left( 1 - \sum_{j = t}^{n-1} \frac{1}{j} \right) \right) - \frac{\gamma(\hat t-\tau-1)}{n(\hat t-1)}
    + \frac{\gamma}{n}\\
    &-\frac{\gamma}{n}\left(\frac{1}{\hat t - 1}\left(\tau + \frac{q_n(\tau) - \beta}{q_n(\tau) - q_n(\tau + 1)} \right)\right) \\
    &= \frac{\lambda_{\hat t} \tau}{n} \sum_{j=\tau}^{n-1} \frac{1}{j} + \frac{\gamma \tau}{n(\hat t - 1)} - \frac{\gamma}{n(\hat t - 1)}\left(\tau + \frac{q_n(\tau) - \beta}{q_n(\tau) - q_n(\tau + 1)} \right) \\
    &= \lambda_{\hat t}q_n(\tau) - \frac{\gamma}{n(\hat t - 1)}\left( \frac{q_n(\tau) - \beta}{q_n(\tau) - q_n(\tau + 1)} \right) \\
    &= \lambda_{\hat t}q_n(\tau) 
    - \lambda_{\hat t}\left(q_n(\tau)-q_n(\tau+1)\right) \cdot \left( \frac{q_n(\tau) - \beta}{q_n(\tau) - q_n(\tau + 1)} \right) \\
    &= \lambda_{\hat t}q_n(\tau) - \lambda_{\hat t}(q_n(\tau) - \beta) \\
    &= \lambda_{\hat t} \beta
\end{align*}
The first line follows from plugging in the definition of $a_{t, \hat t}$ from \Cref{case-3} and recognizing that there are $\hat t-\tau-1$ negative $\gamma/(n(\hat t-1))$ terms and one positive $\gamma/n$ term and the second line follows from substituting the definition of $c_{n, \hat t}(\beta)$ in \Cref{case-3}. The second equality follows from applying \Cref{lem:harmonic-sum} to the summation terms and from noting that $\frac{\gamma}{n} - \frac{\gamma(\hat t - \tau - 1)}{n(\hat t - 1)} = \frac{\gamma \tau}{n(\hat t - 1)}$. The third equality follows from substituting the definition of $q_n(\tau) = \frac{\tau}{n} \sum_{j=\tau}^{n-1} \frac{1}{j}$ and canceling terms. The fourth equality follows from rewriting $\frac{\gamma}{n(\hat t - 1)} = \lambda_{\hat t}(q_n(\tau) - q_n(\tau + 1))$ from the definition of $\lambda_{\hat t}$ in \Cref{case-3} and the identity $q_n(\tau)-q_n(\tau+1) =\frac{1}{n}\left(1-\sum_{j=\tau+1}^{n-1}\frac{1}{j}\right)$. 

Thus, in every case, we have 
\begin{equation*}\label{inner-summation-term}
    \sum_{t=1}^n a_{t, \hat t} - \frac{\gamma}{n} c_{n, \hat t}(\beta) = \lambda_{\hat t}\beta.
\end{equation*}

Summing over predictions $\hat t \in [n]$, we get that the dual objective is
\begin{align*}
\sum_{\hat t = 1}^n \sum_{t=1}^n a_{t, \hat t} - \alpha \gamma
&= \sum_{\hat t = 1}^n \left(\sum_{t = 1}^n a_{t, \hat t} - \frac{\gamma}{n} c_{n, \hat t}(\beta)\right) \\
&= \sum_{\hat t=1}^n\lambda_{\hat t}\beta\\
&=
\beta\sum_{\hat t=1}^n\lambda_{\hat t}\\
&= \beta \\
&= \beta_n(\alpha)
\end{align*}
where the second line follows from the above result, the fourth line from \Cref{lambda-feasibility}, and the final line from the definition $\beta = \beta_n(\alpha)$. 
\end{proof}

\ThmPositionOptimality*
\begin{proof}
    By \Cref{lem: consistency-robustness of pospred}, \textsc{PosPred} with $\beta = \beta_n(\alpha)$ is $\alpha$-consistent and $\beta_n(\alpha)$-robust. By \Cref{lem:feasible-to-alg}, \textsc{PosPred} with $\beta = \beta_n(\alpha)$ induces a feasible primal solution with objective value $\beta_n(\alpha)$. Thus, the optimal value of the primal LP is at least $\beta_n(\alpha)$.

    On the other hand, \Cref{lem: position predictions dual feasible} gives a dual feasible solution with objective value $\beta_n(\alpha)$. By weak duality, the objective value of every feasible primal solution is at most $\beta_n(\alpha)$. Thus, the optimal value of the primal LP is exactly $\beta_n(\alpha)$; since \textsc{PosPred} with $\beta = \beta_n(\alpha)$ achieves this objective value, it is optimal. This shows that \textsc{PosPred} achieves the maximum robustness among all $\alpha$-consistent anonymous algorithms. By \cref{lem:position-anonymous}, this optimality result extends to all algorithms. 
    We now return to show the original lemma statement. If $\beta \leq 1/n$, then $\alpha_n(\beta)=1$ by \cref{lem: properties of consistency for pospred}, so the statement holds. Suppose instead that $\beta > 1/n$. If some $\beta$-robust algorithm were $\alpha'$-consistent for $\alpha'>\alpha_n(\beta)$, then the fixed-consistency optimality proved above and \Cref{def: beta-n-alpha,lem: properties of consistency for pospred} gives
    \[
        \beta
        \leq \beta_n(\alpha')
        < \beta_n(\alpha_n(\beta))
        = \beta,
    \]
    a contradiction. Thus, no $\beta$-robust algorithm has consistency greater than $\alpha_n(\beta)$. By the definition of $\alpha_n$ and \Cref{lem:posPredRobustness}, this consistency is achieved by \textsc{PosPred} with parameter $\beta$.
\end{proof}

\end{document}